\documentclass[11pt,a4paper]{article}
\usepackage[margin=1.0in]{geometry}
\usepackage{aas_macros,amsmath,amssymb,booktabs,cite,etoolbox,hyperref,mathrsfs,wasysym}
\numberwithin{equation}{section}

\let\originalleft\left
\let\originalright\right
\renewcommand{\left}{\mathopen{}\mathclose\bgroup\originalleft}
\renewcommand{\right}{\aftergroup\egroup\originalright}

\newcommand{\ab}[1]{\left|#1\right|}
\newcommand{\br}[1]{\left[#1\right]}
\newcommand{\pa}[1]{\left(#1\right)}
\newcommand{\pd}{\mathop{}\!\partial}
\newcommand{\ed}{\mathop{}\!\mathrm{d}}

\DeclareMathOperator{\HeunC}{HeunC}
\DeclareMathOperator{\im}{Im}
\DeclareMathOperator{\re}{Re}
\newcommand{\mc}[1]{\mathcal{#1}}
\newcommand{\msc}[1]{\mathscr{#1}}
\newcommand{\ol}{\overline}
\newcommand{\tho}{\text{\thorn}}

\begin{document}

\title{\textbf{Electromagnetic Fields on Kerr Black Holes I:\\ Gauge Field Reconstruction}}
\author{Roman Berens\footnote{\href{mailto:roman.berens@vanderbilt.edu}{roman.berens@vanderbilt.edu}}, Mirko R. Landivar Gareca\footnote{\href{mailto:mirko.r.landivar.gareca@vanderbilt.edu}{mirko.r.landivar.gareca@vanderbilt.edu}}, and Alexandru Lupsasca\footnote{\href{mailto:alexandru.v.lupsasca@vanderbilt.edu}{alexandru.v.lupsasca@vanderbilt.edu}}}
\date{\textit{Department of Physics \& Astronomy, Vanderbilt University, Nashville, TN 37212, USA}}

\maketitle

\begin{abstract}
    This paper presents analytical methods for solving Maxwell's equations around a Kerr black hole.
    As shown by Teukolsky and Fackerell \& Ipser, these equations decouple when written in terms of the electromagnetic Newman--Penrose scalars (or ``Maxwell scalars'').
    However, solving the decoupled equations independently need not yield a full solution of Maxwell's equations.
    Gauge field reconstruction addresses this problem by recovering the gauge field $A_\mu$ from a single Maxwell scalar.
    This is the spin-1 analogue of the more familiar metric reconstruction studied in \cite{Berens2024}.
    Here we adapt those results to electromagnetism, where the Fackerell--Ipser equation adds to the two usual radiation-gauge channels a third channel with no analogue in gravity.
    We further extend these results to a generic current density $J^\mu$, for which no single channel suffices to reconstruct the full gauge field $A_\mu$.
    We overcome this obstruction by decomposing the current into three separately conserved pieces, each compatible with one reconstruction channel.
    Superposing the three reconstructed fields yields a gauge field $A_\mu$ sourced by the original current $J^\mu$.
    This provides, for the first time, an explicit method for solving Maxwell's equations with generic sources in Kerr.
\end{abstract}

\newpage
\setcounter{tocdepth}{2}
\tableofcontents

\parskip=1em
\newpage

\section{Introduction and summary}
\label{sec:Introduction}

One of the most striking predictions of general relativity is that an isolated astrophysical black hole, once it has settled down, is described by the Kerr geometry, irrespective of its formation history.
The Kerr metric depends only on the mass $M$ and angular momentum $J=Ma$ of the black hole.
In Boyer--Lindquist coordinates $(t,r,\theta,\phi)$, its line element takes the form
\begin{subequations}
    \label{eq:Kerr}
    \begin{gather}
        ds^2=\epsilon_g\pa{-\frac{\Delta}{\Sigma}\pa{\ed t-a\sin^2{\theta}\ed\phi}^2+\frac{\Sigma}{\Delta}\ed r^2+\Sigma\ed\theta^2+\frac{\sin^2{\theta}}{\Sigma}\br{\pa{r^2+a^2}\ed\phi-a\ed t}^2},\\
        \Delta=r^2-2Mr+a^2,\qquad
        \Sigma=r^2+a^2\cos^2{\theta}
        =\zeta\ol{\zeta},\qquad
        \zeta=r-ia\cos{\theta},
    \end{gather}
\end{subequations}
where $\epsilon_g=+1$ if the metric has signature $(-,+,+,+)$, or $\epsilon_g=-1$ if its signature is $(+,-,-,-)$.
We shall keep $\epsilon_g$ arbitrary throughout this work.
The outer and inner horizons $r=r_\pm$ lie at the two roots of $\Delta=(r-r_+)(r-r_-)$ and rotate with angular velocities $\Omega_\pm$, where
\begin{align}
    r_\pm=M\pm\sqrt{M^2-a^2},\qquad
    \Omega_\pm=\frac{a}{2Mr_\pm}
    =\frac{a}{r_\pm^2+a^2}.
\end{align}
The universality of the Kerr geometry has made the study of its perturbations central to black hole physics.
In this work, we consider electromagnetic perturbations in the test-field limit, neglecting their backreaction on the geometry.
The problem then reduces to solving Maxwell's equations on the Kerr background \eqref{eq:Kerr}:
\begin{align}
    \label{eq:Maxwell}
    \nabla_\mu F^{\mu\nu}=-\epsilon_gJ^\nu,\qquad
    \nabla_\mu F_{\nu\rho}+\nabla_\nu F_{\rho\mu}+\nabla_\rho F_{\mu\nu}=0.
\end{align}
The second equation above is the Bianchi identity $\ed F=0$.
It implies that the field-strength tensor $F_{\mu\nu}$ can be written locally in terms of an electromagnetic potential $A_\mu$:
\begin{align}
    F_{\mu\nu}=\nabla_\mu A_\nu-\nabla_\nu A_\mu
    =\pd_\mu A_\nu-\pd_\nu A_\mu,
\end{align}
or $F=\ed A$.
In terms of the gauge field $A_\mu$, the remaining Maxwell equation in Eq.~\eqref{eq:Maxwell} becomes
\begin{align}
    \label{eq:MaxwellGaugeField}
    \nabla^\mu\nabla_\mu A_\nu-\nabla^\mu\pa{\nabla_\nu A_\mu}=-\epsilon_gJ_\nu.
\end{align}
This is a system of four coupled second-order partial differential equations for the four components of $A_\mu$.
However, the electromagnetic field has only two propagating degrees of freedom.
The $\nu=t$ component of Eq.~\eqref{eq:Maxwell} contains no second time derivatives of $A_\mu$ and thus constrains the initial data.
A further degree of freedom is eliminated by the gauge symmetry
\begin{align}
    A_\mu\to A_\mu+\nabla_\mu\Lambda,
\end{align}
where $\Lambda$ is any smooth scalar field.
This transformation leaves the field-strength tensor $F_{\mu\nu}$ invariant.
Moreover, the identity $\nabla_\mu\nabla_\nu F^{\mu\nu}=0$, valid for any antisymmetric tensor, implies that the current must be conserved, $\nabla_\mu J^\mu=0$.
We show how to reconstruct $A_\mu$ by solving one scalar wave equation for vacuum radiation and three for a prescribed current $J^\mu$.

Directly solving Maxwell's equations \eqref{eq:Maxwell} in the Kerr geometry \eqref{eq:Kerr} is generally intractable.
On the Schwarzschild background, spherical symmetry allows one to decompose $A_\mu$ into vector spherical harmonics, which reduces the dynamics to two decoupled master variables of opposite parity, as shown by Zerilli \cite{Zerilli1974}.\footnote{This is analogous to the tensor-harmonic decomposition for spin-2 perturbations of Regge \& Wheeler \cite{Regge1957} and Zerilli \cite{Zerilli1970}.}
This direct route does not extend to Kerr: although stationarity and axisymmetry still permit a mode decomposition of the form $e^{-i\omega t+im\phi}$, the loss of spherical symmetry prevents Maxwell's equations from decoupling with this ansatz.

Fortunately, the problem simplifies when using variables better adapted to the Kerr geometry.
In a series of classic papers \cite{Teukolsky1973,Teukolsky1974}, Teukolsky employed the Newman--Penrose formalism \cite{Newman1962} to address the problem of scalar, spinor, electromagnetic, and gravitational perturbations within a unified framework.
The electromagnetic analogues of the Weyl scalars are the Maxwell scalars $\phi_0$, $\phi_1$, and $\phi_2$, defined by projecting the field-strength tensor onto a null tetrad $\{l,n,m,\ol{m}\}$:
\begin{subequations}
    \label{eq:MaxwellScalars}
    \begin{align}
        \phi_0&=-\epsilon_gF_{\mu\nu}l^\mu m^\nu,\\
        \phi_1&=-\epsilon_g\frac{1}{2}F_{\mu\nu}\pa{l^\mu n^\nu+\ol{m}^\mu m^\nu},\\
        \phi_2&=-\epsilon_gF_{\mu\nu}\ol{m}^{\mu}n^\nu.
    \end{align}
\end{subequations}
The tetrad $\{l,n,m,\ol{m}\}$ consists of a pair of real null vectors $\{l,n\}$ and a complex null vector $m$ obeying the conditions
\begin{subequations}
    \label{eq:Tetrad}
    \begin{gather}
        l^\mu l_\mu=n^\mu n_\mu
        =m^\mu m_\mu
        =\ol{m}^\mu\ol{m}_\mu
        =l^\mu m_\mu
        =l^\mu\ol{m}_\mu
        =n^\mu m_\mu
        =n^\mu\ol{m}_\mu
        =0,\\
        -l^\mu n_\mu=m^\mu\ol{m}_\mu
        =\epsilon_g,
    \end{gather}
\end{subequations}
so that the metric decomposes as
\begin{align}
    \label{eq:MetricDecomposition}
    g_{\mu\nu}=\epsilon_g\pa{-2l_{(\mu}n_{\nu)}+2m_{(\mu}\ol{m}_{\nu)}}.
\end{align}
The defining relations \eqref{eq:MaxwellScalars} can be inverted to give
\begin{align}
    \label{eq:FaradayTensorScalars}
    F_{\mu\nu}&=-2\epsilon_g\br{\phi_0\ol{m}_{[\mu}n_{\nu]}+\phi_1\pa{n_{[\mu}l_{\nu]}+m_{[\mu}\ol{m}_{\nu]}}+\phi_2l_{[\mu}m_{\nu]}}+\text{c.c.},
\end{align}
with an analogous formula for the Hodge dual $\star F$ given in Eq.~\eqref{eq:HodgeDual}.
Thus, the three complex Maxwell scalars encode the six independent real components of $F_{\mu\nu}$, and vice versa.
Throughout this work, we shall use the Kinnersley tetrad \cite{Kinnersley1969},
\begin{subequations}
    \label{eq:KinnersleyTetrad}
    \begin{align}
        l=l^\mu\pd_\mu
        &=\frac{r^2+a^2}{\Delta}\pd_t+\pd_r+\frac{a}{\Delta}\pd_\phi,\\
        n=n^\mu\pd_\mu
        &=\frac{1}{2\Sigma}\br{\pa{r^2+a^2}\pd_t-\Delta\pd_r+a\pd_\phi},\\
        m=m^\mu\pd_\mu
        &=\frac{1}{\sqrt{2}\,\ol{\zeta}}\pa{ia\sin{\theta}\pd_t+\pd_\theta+\frac{i}{\sin{\theta}}\pd_\phi}.
    \end{align}
\end{subequations}
For any vector field $V^\mu$, we denote its tetrad components by $V_a=a^\mu V_\mu$, with $a\in\{l,n,m,\ol m\}$.
In particular, since we only consider real gauge fields and currents, these components satisfy $\ol{A}_a=A_{\ol a}$ and $\ol{J}_a=J_{\ol a}$.

Plugging the field-strength tensor \eqref{eq:FaradayTensorScalars} into Maxwell's equations \eqref{eq:Maxwell} yields a system of four coupled first-order equations for the three complex Maxwell scalars $\phi_0$, $\phi_1$, and $\phi_2$:
\begin{subequations}
    \label{eq:NonVacuumMaxwell}
    \begin{align}
        \pa{l+\frac{2}{\zeta}}\phi_1-\frac{1}{\sqrt{2}\zeta}\pa{\mc{L}_1-\frac{ia\sin{\theta}}{\zeta}}\phi_0&=\frac{\epsilon_g}{2}J_l,\\
        \label{eq:NonVacuumMaxwell21b}
        \frac{1}{\sqrt{2}\,\ol\zeta}\pa{\ol{\mc{L}}_1+\frac{ia\sin{\theta}}{\zeta}}\phi_2-\pa{n-\frac{\Delta}{\zeta\Sigma}}\phi_1&=\frac{\epsilon_g}{2}J_n,\\
        \frac{1}{\sqrt{2}\,\ol\zeta}\pa{\ol{\mc{L}}_0+\frac{2ia\sin{\theta}}{\zeta}}\phi_1-\pa{\frac{\zeta}{\ol\zeta}\frac{\Sigma}{\Delta}n-\frac{1}{2\ol{\zeta}}}\frac{\Delta}{\zeta^2}\phi_0&=\frac{\epsilon_g}{2}J_m,\\
        \label{eq:NonVacuumMaxwell21d}
        \pa{l+\frac{1}{\zeta}}\phi_2-\frac{1}{\sqrt{2}\zeta}\pa{\mc{L}_0+\frac{2ia\sin{\theta}}{\zeta}}\phi_1&=\frac{\epsilon_g}{2}J_{\ol m},
    \end{align}
\end{subequations}
where we have introduced the operator
\begin{align}
    \mc{L}_k&=\sqrt{2}\zeta\ol{m}^\mu\pd_\mu+k\cot{\theta}
    =\pd_\theta-ia\sin{\theta}\pd_t-\frac{i}{\sin{\theta}}\pd_\phi+k\cot{\theta},\qquad k\in\mathbb{Z}.
\end{align}

Teukolsky's key observation was that the scalars $\Psi^{(+1)}=\phi_0$ and $\Psi^{(-1)}=\zeta^2\phi_2$ decouple and obey the same master equation,
\begin{align}
    \label{eq:TME}
    \bigg[&\pa{\frac{\pa{r^2+a^2}^2}{\Delta}-a^2\sin^2{\theta}}\pd_t^2+\frac{4aMr}{\Delta}\pd_t\pd_\phi+\pa{\frac{a^2}{\Delta}-\frac{1}{\sin^2{\theta}}}\pd_\phi^2\notag\\
    &\quad-\Delta^{-s}\pd_r\pa{\Delta^{s+1}\pd_r}-\frac{1}{\sin{\theta}}\pd_\theta(\sin{\theta}\pd_\theta)-2s\pa{\frac{a(r-M)}{\Delta}+\frac{i\cos{\theta}}{\sin^2{\theta}}}\pd_\phi\notag\\
    &\quad-2s\pa{\frac{M\pa{r^2-a^2}}{\Delta}-r-ia\cos{\theta}}\pd_t+\pa{\frac{s^2}{\tan^2{\theta}}-s}\bigg]\Psi^{(s)}=4\pi\Sigma T^{(s)},
\end{align}
where $T^{(\pm1)}$ are source terms given by
\begin{align}
    \label{eq:TMESources}
    T^{(s)}=\frac{\epsilon_g}{2\pi}
    \begin{cases}
        \mc{S}_0J,&\quad\text{for }s=+1,\\
        \zeta^2\mc{S}_2J,&\quad\text{for }s=-1,
    \end{cases}
\end{align}
with the first-order decoupling operators $\mc{S}_0$ and $\mc{S}_2$ defined below in Eqs.~\eqref{eq:DecouplingS0} and \eqref{eq:DecouplingS2}.\footnote{Teukolsky \cite{Teukolsky1973} uses Gaussian units and a mostly minus metric.
We use natural units and a general metric signature convention, so our source terms differ by a factor of $\frac{\epsilon_g}{2\pi}$.
Beyond $s=\pm1$, the Teukolsky master equation \eqref{eq:TME} also describes perturbations of the Kerr spacetime with arbitrary (half-)integer spin $s$.}
Thus, we will refer to $\phi_0$ and $\phi_2$ as the $s=\pm1$ Maxwell scalars.

The middle scalar $\phi_1$ also decouples, but it does not obey the Teukolsky master equation \eqref{eq:TME}; rather, $\Phi^{\rm FI}=\zeta\phi_1$ is governed by the Fackerell--Ipser equation \cite{Fackerell1972}:
\begin{align}
    \label{eq:FackerellIpser}
    \bigg[&\pa{\frac{\pa{r^2+a^2}^2}{\Delta}-a^2\sin^2{\theta}}\pd_t^2+\frac{4aMr}{\Delta}\pd_t\pd_\phi+\pa{\frac{a^2}{\Delta}-\frac{1}{\sin^2{\theta}}}\pd_\phi^2\notag\\
    &\quad-\pd_r(\Delta\pd_r)-\frac{1}{\sin{\theta}}\pd_\theta(\sin{\theta}\pd_\theta)-\frac{2M}{\zeta^3}\Sigma\bigg]\Phi^{\rm FI}=4\pi\Sigma T^{\rm FI},
\end{align}
where the source term is
\begin{align}
    \label{eq:FISource}
    T^{\rm FI}=\frac{\epsilon_g\zeta}{2\pi}\mc{S}_1J,
\end{align}
with the first-order decoupling operator $\mc{S}_1$ defined below in Eq.~\eqref{eq:DecouplingS1}.\footnote{Except for the potential term $\frac{2M}{\zeta^3}\Sigma$, the Fackerell--Ipser equation \eqref{eq:FackerellIpser} coincides with the $s=0$ Teukolsky equation \eqref{eq:TME}.
More precisely, the Fackerell--Ipser equation may also be written as
\begin{align}
    \label{eq:FackerellIpserEquationBox}
    \pa{\epsilon_g\nabla^\mu\nabla_\mu+\frac{2M}{\zeta^3}}\Phi^{\rm FI}=-4\pi T^{\rm FI}.
\end{align}}
As discussed in App.~\ref{app:PhysicalWeylAndMaxwell}, this additional scalar sector has no direct analogue in gravity.

Solving Eqs.~\eqref{eq:TME} and \eqref{eq:FackerellIpser} independently need not yield a triplet of Maxwell scalars that together satisfy Maxwell's equations~\eqref{eq:NonVacuumMaxwell}: the same is true in flat space, where $\mathbf{E}$ and $\mathbf{B}$ obey inhomogeneous wave equations, but generic solutions need not satisfy the full first-order system.

In the absence of sources, the Teukolsky master equation~\eqref{eq:TME} separates.
The stationarity and axisymmetry of the spacetime permit the decomposition of the Maxwell scalars $\Psi^{(+1)}=\phi_0$ and $\Psi^{(-1)}=\zeta^2\phi_2$ into modes behaving as $e^{-i\omega t+im\phi}$.
Moreover, the radial and polar dependence can be factorized in terms of radial and angular modes as follows:
\begin{subequations}
    \label{eq:ModeDecomposition}
    \begin{align}
        \Psi^{(s)}(t,r,\theta,\phi)&=\int\ed\omega\sum_{\ell=\ab{s}}^\infty\sum_{m=-\ell}^{+\ell}c_{\ell m}^{(s)}(\omega)\Psi_{\omega\ell m}^{(s)}(t,r,\theta,\phi),\\
        \label{eq:SingleMode}
        \Psi_{\omega\ell m}^{(s)}(t,r,\theta,\phi)&=e^{-i\omega t+im\phi}R_{\omega\ell m}^{(s)}(r)S_{\omega\ell m}^{(s)}(\theta).
    \end{align}
\end{subequations}
For vacuum perturbations, this ansatz separates the Teukolsky master equation \eqref{eq:TME} into two second-order ordinary differential equations (ODEs) for the radial and angular modes:
\begin{align}
    \label{eq:RadialODE}
    \br{\Delta^{-s}\frac{d}{dr}\pa{\Delta^{s+1}\frac{d}{dr}}+\frac{K^2-2is(r-M)K}{\Delta}+4is\omega r-\lambda_{\omega\ell m}^{(s)}}R_{\omega\ell m}^{(s)}(r)&=0,\\
    \label{eq:AngularODE}
    \br{\frac{1}{\sin{\theta}}\frac{d}{d\theta}\pa{\sin{\theta}\frac{d}{d\theta}}+a^2\omega^2\cos^2{\theta}-\frac{(m+s\cos{\theta})^2}{\sin^2{\theta}}-2sa\omega\cos{\theta}+s+A}S_{\omega\ell m}^{(s)}(\theta)&=0.
\end{align}
Here $\lambda_{\omega\ell m}^{(s)}$ is a separation constant, which in general must be determined numerically, while
\begin{align}
    \label{eq:Potentials}
    K=\pa{r^2+a^2}\omega-am,\qquad
    A=\lambda_{\omega\ell m}^{(s)}+2am\omega-(a\omega)^2.
\end{align}
We review these separated equations and their solutions in Sec.~\ref{subsec:RadialAndAngularModes} below.

By contrast, the Fackerell--Ipser equation \eqref{eq:FackerellIpser} is not completely separable on Kerr for $a\ne0$.
Nevertheless, stationarity and axisymmetry allow us to decompose the rescaled middle scalar $\Phi^{\rm FI}=\zeta\phi_1$ into Fourier modes
\begin{align}
    \label{eq:FackerellIpserMode}
    \Phi^{\rm FI}(t,r,\theta,\phi)=\int\ed\omega\sum_{m=-\infty}^\infty c_{m}^{\rm FI}(\omega)e^{-i\omega t+im\phi}F_{\omega m}^{\rm FI}(r,\theta).
\end{align}
In vacuum, inserting this decomposition into Eq.~\eqref{eq:FackerellIpser} yields
\begin{align}
    \label{eq:FackerellIpserSingleMode}
    \br{\pd_r\pa{\Delta\pd_r}+\frac{K^2}{\Delta}+\frac{1}{\sin{\theta}}\pd_\theta\pa{\sin{\theta}\pd_\theta}-Q^2+\frac{2M\Sigma}{\zeta^3}}F_{\omega m}^{\rm FI}(r,\theta)=0,
\end{align}
where $Q$ is defined in Eq.~\eqref{eq:Ln} below.
The function $F_{\omega m}^{\rm FI}(r,\theta)$ cannot be separated in radius and polar angle due to the presence of the potential term $\frac{2M\Sigma}{\zeta^3}$.
Nevertheless, as we will show in Sec.~\ref{subsec:MaxwellRelations}, one may obtain solutions to Eq.~\eqref{eq:FackerellIpserSingleMode} by acting with a certain differential operator on the complex conjugate of the separable modes \eqref{eq:SingleMode}.

The Maxwell scalars are remarkably useful for many applications, such as the computation of electromagnetic energy fluxes at infinity and at the horizon.
Specifically, the outgoing energy flux through a 2-sphere at infinity is
\begin{align}
    \frac{d^2E_{\rm out}}{dt\,d\Omega}=2\lim_{r\to\infty}r^2\ab{\phi_2}^2,
\end{align}
while the ingoing energy flux through a 2-sphere at infinity is
\begin{align}
    \frac{d^2E_{\rm in}}{dt\,d\Omega}=\frac{1}{2}\lim_{r\to\infty}r^2\ab{\phi_0}^2.
\end{align}
Similarly, for a single mode of electromagnetic radiation with real frequency $\omega\ne m\Omega_+$, the energy flux through the horizon is
\begin{align}
    \frac{d^2E_{\text{hole}}}{dt\,d\Omega}=\frac{\omega}{(\omega-m\Omega_+)}\frac{\Delta^2}{4Mr_+}\ab{\phi_0}^2\bigg|_{r=r_+}.
\end{align}
Thus, knowledge of the $s=\pm1$ Maxwell scalars suffices to compute the electromagnetic energy fluxes.
Many applications, however, require knowledge of the full electromagnetic field, including the middle scalar $\phi_1$.

Given a single Maxwell scalar---$\phi_0$, $\phi_1$, or $\phi_2$---describing vacuum radiation, can we reconstruct the full field-strength tensor $F_{\mu\nu}$ without directly solving the coupled first-order system \eqref{eq:NonVacuumMaxwell}?
Equivalently, can we reconstruct a gauge field $A_\mu$ that reproduces the prescribed Maxwell scalar?

\subsection{Gauge field reconstruction}

Several approaches have been developed to reconstruct the gauge field from solutions of the Teukolsky or Fackerell--Ipser equations.
In three classic works, Chrzanowski~\cite{Chrzanowski1975} and Cohen and Kegeles~\cite{Cohen1974,Kegeles1979} obtained explicit solutions $A_\mu$ of Maxwell's equations~\eqref{eq:Maxwell} in vacuum ($J^\mu=0$) in terms of solutions $\Psi^{(\pm1)}$ of the Teukolsky master equation~\eqref{eq:TME}.
Wald unified these constructions~\cite{Wald1978} in the form of a general theorem which we review in App.~\ref{app:GHPelectrodynamics}.

The main conclusion of these works is the existence of a pair of first-order differential operators ${\mc{S}}_{0\mu}^\dagger$ and ${\mc{S}}_{2\mu}^\dagger$, written explicitly in Eqs.~\eqref{eq:AdjointS0Kerr} and \eqref{eq:AdjointS2Kerr}, with the following properties.\footnote{The gravitational counterparts of these operators are second-order and carry two spacetime indices; see Eq.~(3.10) of \cite{Berens2024}.}
Given a vacuum solution $\Psi^{(-1)}$ of the Teukolsky equation \eqref{eq:TME}, the real vector field
\begin{align}
    \label{eq:GFReconstructionIRG}
    A_{\mu}^{\rm IRG}=2\re\pa{{\mc{S}}_{0\mu}^\dagger\Psi^{(-1)}}
\end{align}
solves Maxwell's equations \eqref{eq:Maxwell} in the ingoing radiation gauge, defined by
\begin{align}
    \label{eq:IRG}
    l^\mu A_\mu^{\rm IRG}=0.
\end{align}
Likewise, given a vacuum solution $\Psi^{(+1)}$ of the Teukolsky equation \eqref{eq:TME}, the real vector field
\begin{align}
    \label{eq:GFReconstructionORG}
    A_{\mu}^{\rm ORG}=2\re\pa{{\mc{S}}_{2\mu}^\dagger\zeta^2\Psi^{(+1)}}
\end{align}
solves Maxwell's equations \eqref{eq:Maxwell} in the outgoing radiation gauge, defined by
\begin{align}
    \label{eq:ORG}
    n^\mu A_{\mu}^{\rm ORG}=0.
\end{align}
These formulas, however, do not by themselves solve the full gauge field reconstruction problem because the reconstructed gauge fields do not in general reproduce the Maxwell scalars from which they were built.
If one starts from a given $\Psi^{(-1)}=\zeta^2\phi_2$ (or $\Psi^{(+1)}=\phi_0$), reconstructs the associated gauge field $A_{\mu}^{\rm IRG}$ (or $A_{\mu}^{\rm ORG}$), and then computes its Maxwell scalars, the resulting $\tilde{\phi}_2$ (or $\tilde{\phi}_0$) need not coincide with the original $\phi_2$ (or $\phi_0$).

This issue is resolved in much the same way as in the gravitational case treated in \cite{Berens2024}.
Rather than inserting a given Maxwell scalar directly into Eq.~\eqref{eq:GFReconstructionIRG} or Eq.~\eqref{eq:GFReconstructionORG}, we use auxiliary solutions of the Teukolsky master equation \eqref{eq:TME}, chosen so that the projections \eqref{eq:MaxwellScalars} reproduce the original Maxwell scalars.
As in the gravitational case, these auxiliary solutions are known as Hertz potentials.

We denote by $\Phi_{\rm H}$ the solution $\Psi^{(-1)}$ of the master equation \eqref{eq:TME} with $s=-1$ that provides a Hertz potential for $A_{\mu}^{\rm IRG}$.
Likewise, we denote by $\Phi_{\rm H}'=\zeta^2\Psi^{(+1)}$ the rescaled solution $\Psi^{(+1)}$ of the master equation \eqref{eq:TME} with $s=+1$ that provides a Hertz potential for $A_{\mu}^{\rm ORG}$.
In vacuum, the Maxwell scalars are related to the IRG Hertz potential $\Phi_{\rm H}$ by
\begin{subequations}
    \label{eq:IngoingPotential}
    \begin{align}
        \label{eq:IngoingPotential0}
        \phi_0&=-\frac{1}{2}l^2\ol{\Phi}_{\rm H},\\
        \label{eq:IngoingPotential1}
        \zeta\phi_1&=-\frac{1}{2\sqrt{2}}\br{\pa{l-\frac{1}{\zeta}}\mc{L}_1-\frac{ia\sin{\theta}}{\zeta}l}\ol{\Phi}_{\rm H},\\
        \label{eq:IngoingPotential2}
        \zeta^2\phi_2&=-\frac{1}{4}\mc{L}_{0}\mc{L}_1\ol{\Phi}_{\rm H}.
    \end{align}
\end{subequations}
Similarly, they are related to the ORG Hertz potential $\Phi_{\rm H}'$ by
\begin{subequations}
    \label{eq:OutgoingPotential}
    \begin{align}
        \label{eq:OutgoingPotential0}
        \phi_0&=-\frac{1}{4}\ol{\mc{L}}_0\ol{\mc{L}}_1\frac{\ol{\Phi}_{\rm H}'}{\ol{\zeta}^2},\\
        \label{eq:OutgoingPotential1}
        \zeta\phi_1&=-\frac{1}{2\sqrt{2}}\frac{\zeta\Sigma}{\Delta}\br{n\frac{1}{\zeta}\ol{\mc{L}}_1-\frac{ia\sin{\theta}}{\zeta^2}n}\frac{\Delta\ol{\Phi}_{\rm H}'}{\ol{\zeta}^2},\\
        \label{eq:OutgoingPotential2}
        \zeta^2\phi_2&=-\frac{1}{2}\Delta\pa{\frac{\Sigma}{\Delta}n}^2\Delta\frac{\ol{\Phi}_{\rm H}'}{\ol{\zeta}^2}.
    \end{align}
\end{subequations}
The relations above are substantially simpler than the analogous $s=\pm2$ relations in Eqs.~(1.22) and (1.23) of \cite{Berens2024}.
They involve only two derivatives and lack the additional $\pd_t$ terms that appear in several of the gravitational formulas.
This relative simplicity is reflected in the form of the $s=\pm1$ Teukolsky--Starobinsky constants, discussed in Sec.~\ref{subsec:TeukolskyStarobinskyConstants} below.

By eliminating the Hertz potentials in Eqs.~\eqref{eq:IngoingPotential} and \eqref{eq:OutgoingPotential}, we obtain the $s=\pm1$ Teukolsky--Starobinsky identities:
\begin{subequations}
    \label{eq:TeukolskyStarobinskyIdentities}
    \begin{align}
        l^2\zeta^2\phi_2&=\frac{1}{2}\mc{L}_0\mc{L}_1\phi_0,\\
        \Delta\pa{\frac{\Sigma}{\Delta}n}^2\Delta\phi_0&=\frac{1}{2}\ol{\mc{L}}_0\ol{\mc{L}}_1\zeta^2\phi_2,\\
        \frac{\Sigma}{\Delta}\pa{n\frac{1}{\ol{\zeta}}\mc{L}_1+\frac{ia\sin{\theta}}{\ol{\zeta}^2}n}\Delta\phi_0&=\pa{l\frac{1}{\ol{\zeta}}\ol{\mc{L}}_1+\frac{ia\sin{\theta}}{\ol{\zeta}^2}l}\zeta^2\phi_2.
    \end{align}
\end{subequations}
We also present the non-vacuum form of these identities in App.~\ref{subsec:GHPelectrodynamics_Kerr}.
The main advantage of these identities is that, unlike Maxwell's equations \eqref{eq:NonVacuumMaxwell}, they relate the $s=\pm1$ Maxwell scalars $\phi_0$ and $\phi_2$ without having to refer to the middle scalar.

Given the Maxwell scalar $\phi_0$ (or $\phi_2$), one may solve Eq.~\eqref{eq:IngoingPotential0} [or Eq.~\eqref{eq:IngoingPotential2}] for the corresponding IRG Hertz potential $\Phi_{\rm H}$.
From $\Phi_{\rm H}$, one then recovers the complementary scalars through Eqs.~\eqref{eq:IngoingPotential1} and~\eqref{eq:IngoingPotential2} [or~\eqref{eq:IngoingPotential0}], and reconstructs the gauge field $A_{\mu}^{\rm IRG}$ through Eq.~\eqref{eq:GFReconstructionIRG}.
Alternatively, one may solve Eq.~\eqref{eq:OutgoingPotential0} [or Eq.~\eqref{eq:OutgoingPotential2}] for the corresponding ORG Hertz potential $\Phi_{\rm H}'$.
From $\Phi_{\rm H}'$, one then recovers the complementary scalars through Eqs.~\eqref{eq:OutgoingPotential1} and~\eqref{eq:OutgoingPotential2} [or~\eqref{eq:OutgoingPotential0}], and reconstructs the gauge field $A_{\mu}^{\rm ORG}$ through Eq.~\eqref{eq:GFReconstructionORG}.
These steps completely specify gauge field reconstruction in either ingoing or outgoing radiation gauge from either of the Maxwell scalars $\phi_0$ or $\phi_2$.

To determine either Hertz potential $\Phi_{\rm H}$ or $\Phi_{\rm H}'$, one must invert either Eq.~\eqref{eq:IngoingPotential} or Eq.~\eqref{eq:OutgoingPotential}.
As in \cite{Berens2024}, we perform this inversion at the mode level, that is, by taking $\Psi^{(+1)}=\phi_0$ or $\Psi^{(-1)}=\zeta^2\phi_2$ to be a single mode of the form \eqref{eq:SingleMode}.

In summary, we reconstruct vacuum radiation on Kerr in three steps:
\begin{enumerate}
    \item Solve the $s=\pm1$ Teukolsky master equation \eqref{eq:TME} for either of the Maxwell scalars $\phi_0=\Psi^{(+1)}$ or $\phi_2=\zeta^{-2}\Psi^{(-1)}$, and decompose the result into modes of the form \eqref{eq:SingleMode}.
    \item Invert the mode relations summarized above to obtain one of the corresponding Hertz potentials: either $\Phi_{\rm H}$ or $\Phi_{\rm H}'$.
    \item Substitute this Hertz potential into Eq.~\eqref{eq:GFReconstructionIRG} or Eq.~\eqref{eq:GFReconstructionORG} to reconstruct the gauge field $A_\mu$ in ingoing radiation gauge \eqref{eq:IRG} or outgoing radiation gauge \eqref{eq:ORG}.
\end{enumerate}

\subsection{The middle-scalar reconstruction channel}

Maxwell's equations admit an additional channel for gauge field reconstruction through a third Hertz potential $\Phi_{\rm H}^{\rm FI}$ such that $\Phi_{\rm H}^{\rm FI}/\zeta$ satisfies the Fackerell--Ipser equation \eqref{eq:FackerellIpser} \cite{Kegeles1979}.
As discussed in App.~\ref{app:PhysicalWeylAndMaxwell}, this channel has no direct counterpart in linearized gravity: on the Kerr background, all three linearized Maxwell scalars are invariant under infinitesimal diffeomorphisms, $\mathsf{U}(1)$ gauge transformations, and class-I/II tetrad rotations, whereas among the five linearized Weyl scalars, only $\psi_0$ and $\psi_4$ are.

Associated with this potential are two first-order reconstruction operators, $\mc{S}_{1\mu}^\dagger$ and $\mc{S}_{1\mu}'^\dagger$, given in Eqs.~\eqref{eq:AdjointS1Kerr} and \eqref{eq:AdjointS1PrimeKerr} below, which produce gauge-equivalent solutions of Maxwell's equations.
The operator $\mc{S}_{1\mu}^\dagger$ reconstructs a gauge field in outgoing radiation gauge,
\begin{subequations}
    \label{eq:GFReconstructionFI}
    \begin{align}
        \label{eq:GFReconstructionFIORG}
        A_\mu^{\rm FI\text{-}ORG}=2\re\pa{\mc{S}_{1\mu}^\dagger\Phi_{\rm H}^{\rm FI}},\qquad
        n^\mu A_\mu^{\rm FI\text{-}ORG}=0.
    \end{align}
    Likewise, the operator $\mc{S}_{1\mu}'^\dagger$ (with a conventional minus sign) reconstructs a gauge field in ingoing radiation gauge,
    \begin{align}
        \label{eq:GFReconstructionFIIRG}
        A_\mu^{\rm FI\text{-}IRG}=-2\re\pa{\mc{S}_{1\mu}'^\dagger\Phi_{\rm H}^{\rm FI}},\qquad
        l^\mu A_\mu^{\rm FI\text{-}IRG}=0.
    \end{align}
\end{subequations}
The gauge equivalence of these fields can be made explicit:
\begin{align}
    \label{eq:ExplicitGaugeTransformationFIfields}
    A_\mu^{\rm FI\text{-}ORG}=A_\mu^{\rm FI\text{-}IRG}-\nabla_\mu\pa{\epsilon_g\re\Phi_{\rm H}^{\rm FI}}.
\end{align}
Therefore, in vacuum, the Maxwell scalars of $A_\mu^{\rm FI\text{-}IRG}$ and $A_\mu^{\rm FI\text{-}ORG}$ coincide and are given by
\begin{subequations}
    \label{eq:FackerellIpserPotential}
    \begin{align}
        \label{eq:FackerellIpserPotential0}
        \phi_0&=-\frac{1}{2\sqrt{2}}\frac{1}{\ol{\zeta}}\ol{\mc{L}}_0l\ol{\Phi}_{\rm H}^{\rm FI},\\
        \label{eq:FackerellIpserPotential1}
        \zeta\phi_1&=-\frac{1}{4}\zeta\br{\pa{\frac{\Sigma}{\Delta}n+\frac{ia\cos{\theta}}{\Sigma}}\frac{\Delta}{\Sigma}l+\frac{1}{2\Sigma}\pa{\ol{\mc{L}}_1-\frac{2ia\sin{\theta}}{\zeta}}\mc{L}_0}\ol{\Phi}_{\rm H}^{\rm FI},\\
        \label{eq:FackerellIpserPotential2}
        \zeta^2\phi_2&=-\frac{1}{2\sqrt{2}}\frac{\Delta}{\ol\zeta}\mc{L}_0\pa{\frac{\Sigma}{\Delta}n\ol{\Phi}_{\rm H}^{\rm FI}}.
    \end{align}
\end{subequations}

Since the Fackerell--Ipser equation \eqref{eq:FackerellIpser} is not completely separable, this third Hertz potential is less convenient for reconstructing vacuum radiation than the $s=\pm1$ Hertz potentials.
One can eliminate the Hertz potential from Eq.~\eqref{eq:FackerellIpserPotential} to obtain additional relations among the Maxwell scalars with no analogue in gravity, such as
\begin{subequations}
    \label{eq:TSIKerr102}
    \begin{align}
        l^2\pa{\zeta^2\phi_1}&=\frac{1}{\sqrt{2}}l\pa{\zeta\mc{L}_1-ia\sin{\theta}}\phi_0,\\
        \pa{\frac{\Sigma}{\Delta}n}^2\pa{\zeta^2\phi_1}&=\frac{1}{\sqrt{2}}\frac{\Sigma}{\Delta}n\pa{\zeta\ol{\mc{L}}_1-ia\sin{\theta}}\frac{\zeta^2\phi_2}{\Delta}.
    \end{align}
\end{subequations}
Although this channel does not produce independent radiative fields in vacuum, it becomes crucial in the presence of sources, as we discuss in Sec.~\ref{sec:ResultsNonVacuum}.

\subsection{Gauge field reconstruction in the presence of sources}
\label{subsec:NonVacuumGFR}

Without sources, the reconstruction problem consists of finding a gauge field $A_\mu$ that reproduces a prescribed radiative Maxwell scalar.
In the presence of sources, we instead begin with a prescribed conserved current $J^\mu$ and seek a gauge field $A_\mu$ satisfying Maxwell's equations \eqref{eq:MaxwellGaugeField}.

\looseness=-1
In vacuum, we can approach the reconstruction problem using either of the two radiation-gauge formulas \eqref{eq:GFReconstructionIRG}
and \eqref{eq:GFReconstructionORG}, or the Fackerell--Ipser formula
\eqref{eq:GFReconstructionFI}.
Any of the three formulas suffices for vacuum radiation.
The radiation-gauge channels are usually more convenient because the Teukolsky master equation separates, whereas the Fackerell--Ipser equation generally does not.
Under the assumptions described in Sec.~\ref{subsec:ObstructionsMonopoleMode}, only the FI channel recovers the Coulomb mode globally.
Each channel, however, imposes compatibility conditions on the current, so no single channel suffices for a general current (see Sec.~\ref{subsec:ObstructionsTetradComponents}).
In particular, the IRG and ORG reconstruction formulas \eqref{eq:GFReconstructionIRG} and \eqref{eq:GFReconstructionORG} can only capture the field sourced by currents satisfying
\begin{align}
    J^\mu l_\mu=0\qquad\text{or}\qquad
    J^\mu n_\mu=0,
\end{align}
respectively.
The Fackerell--Ipser channel is subject to more complicated compatibility conditions that we discuss in App.~\ref{app:ExistenceCondition}.

Our main result in Sec.~\ref{sec:ResultsNonVacuum} is an explicit decomposition of any smooth, conserved current $J^\mu$ of compact radial support into three separately conserved pieces, each compatible with one of the reconstruction channels.
Here, compact radial support means that the current is confined to a region $r_+<r_1<r<r_2$ in the black hole exterior.
By linearity, superposing the three reconstructed gauge fields yields a particular solution of Maxwell's equations sourced by $J^\mu$.
Crucially, neither the current nor the electromagnetic field is required to decay in time.

\subsection{Comparison with previous work}

We now compare our results with previous work on gauge field reconstruction.
We first discuss the inversion of the relations between Maxwell scalars and Hertz potentials in vacuum, before turning to the obstructions encountered in the presence of sources.
Finally, we compare different treatments of the Coulomb sector in the classical problem of a point charge held fixed on the symmetry axis of a Kerr black hole.

\subsubsection{Vacuum mode inversion}

Vacuum gauge field reconstruction requires inverting one of the second-order relations \eqref{eq:IngoingPotential}, \eqref{eq:OutgoingPotential}, or \eqref{eq:FackerellIpserPotential} to express one of the Hertz potentials $\Phi_{\rm H}$, $\Phi_{\rm H}'$, or $\Phi_{\rm H}^{\rm FI}$ in terms of a prescribed Maxwell scalar $\phi_0$, $\phi_1$, or $\phi_2$.
Although this inversion is generally intractable in closed form, it simplifies considerably for individual modes.
We therefore restrict attention to configurations in which the $s=\pm1$ scalars $\Psi^{(+1)}=\phi_0$ and $\Psi^{(-1)}=\zeta^2\phi_2$ are each given by a single mode of \eqref{eq:ModeDecomposition}, while the middle scalar $\zeta\phi_1$ is given by a single mode of \eqref{eq:FackerellIpserMode}.
Here we adapt the mode-inversion technique of \cite{Berens2024} to electromagnetic perturbations.
The second-order relations \eqref{eq:IngoingPotential} and \eqref{eq:OutgoingPotential} are simpler to invert than their fourth-order gravitational analogues.

To understand the freedom in choosing the input to the reconstruction problem, recall that each of the $s=\pm1$ Maxwell scalars encodes both radiative degrees of freedom.
Specifying a generic mode of either scalar therefore determines the corresponding mode of the other.
The middle scalar $\phi_1$ likewise encodes both radiative degrees of freedom and, in addition, contains the Coulomb mode.
Thus, any one of the three Maxwell scalars suffices to reconstruct the radiative field.

If one works with $\phi_0$, then inverting Eq.~\eqref{eq:IngoingPotential0} yields a gauge field in IRG, while inverting Eq.~\eqref{eq:OutgoingPotential0} yields one in ORG.
Equivalently, one may invert Eq.~\eqref{eq:FackerellIpserPotential0}, and then reconstruct the gauge field in IRG using Eq.~\eqref{eq:GFReconstructionFIIRG} or in ORG using Eq.~\eqref{eq:GFReconstructionFIORG}.
The same pattern applies to $\phi_2$, with Eqs.~\eqref{eq:IngoingPotential2}, \eqref{eq:OutgoingPotential2}, and \eqref{eq:FackerellIpserPotential2}, and to $\phi_1$, with Eqs.~\eqref{eq:IngoingPotential1}, \eqref{eq:OutgoingPotential1}, and \eqref{eq:FackerellIpserPotential1}.

Ori \cite{Ori2003} carried out this inversion in ingoing radiation gauge from the scalar $\phi_0$ at real frequency $\omega$.
In our notation, this amounts to inverting Eq.~\eqref{eq:IngoingPotential0}, which corresponds to his Eq.~(76).
Ori considered two bases of radial modes, normalized at infinity and at the horizon, respectively.
His horizon-adapted ``down'' and ``up'' modes correspond to our ``in'' and ``out'' modes, respectively.
As Ori noted in the gravitational case, the horizon-adapted basis requires special treatment at the marginally superradiant frequencies $\omega=m\Omega_+$.

Here we carry out the reconstruction at generic complex frequency, in either ingoing or outgoing radiation gauge and starting from any of the three Maxwell scalars.
We restrict attention to the horizon-adapted ``in'' and ``out'' radial modes, which are expressed in terms of the confluent Heun function $\HeunC(z)$; see App.~G.1 of \cite{Berens2024} and references therein.
These modes generically possess simple poles in the complex frequency plane \cite{Motohashi2026}.
In particular, the ingoing $s=+1$ and outgoing $s=-1$ modes generically have a pole at $\omega=m\Omega_+$.
We explain how to regularize these poles in Sec.~\ref{subsec:RadialAndAngularModes}.

Gauge field reconstruction has also been developed in Lorenz gauge.
Dolan \cite{Dolan2019hcw} introduced a tensorial Hertz potential whose divergence yields solutions of Maxwell's equations, but his mode-inversion formulas involve factors of $\omega^{-1}$ and therefore do not apply directly to stationary configurations.

Wardell and Kavanagh \cite{Wardell2021} subsequently derived Dolan's construction without recourse to a mode decomposition and introduced two additional Lorenz-gauge reconstructions whose inversion formulas avoid division by $\omega$.
Their Eq.~(94) determines the $s=+1$ and $s=-1$ Hertz potentials from $\phi_0$ and $\phi_2$, respectively.
A mutually compatible pair $(\phi_0,\phi_2)$ therefore yields a gauge field in Lorenz gauge.
However, these inversion formulas do not themselves relate the two Maxwell scalars and hence do not directly provide a reconstruction from a \textit{single} prescribed Maxwell scalar.

Beyond explicit gauge field reconstruction, other approaches to solving Maxwell's equations in vacuum on Kerr and related spacetimes have also been developed.
Lunin \cite{Lunin2017} introduced a separable ansatz on Kerr--(A)dS,
and Frolov et al.~\cite{Frolov2018} recast the same ansatz covariantly in terms of the principal tensor (the non-degenerate closed conformal Killing--Yano two-form) and extended it to the Pleba\'nski--Demia\'nski class of spacetimes.
For separated vacuum modes on Kerr, however, Dolan \cite{Dolan2019hcw} showed that this ansatz is gauge-equivalent to the gauge field reconstruction formulas \eqref{eq:GFReconstructionIRG} and \eqref{eq:GFReconstructionORG}.
The explicit gauge transformation is given in Sec.~III.A of that paper.

\subsubsection{Non-vacuum reconstruction}

As discussed in Sec.~\ref{subsec:NonVacuumGFR}, each reconstruction channel imposes compatibility conditions on the current.
Moreover, even when these conditions are satisfied, the $s=\pm1$ Hertz potentials cannot globally reconstruct the Coulomb mode of a charged configuration.
Several approaches have been developed to overcome these obstructions.

Hollands and Toomani \cite{Hollands2021} adapted the GHZ metric reconstruction procedure \cite{Green2020} (thus named after Green, Hollands, and Zimmerman) to electromagnetic perturbations.
This procedure supplements the IRG reconstruction formula \eqref{eq:GFReconstructionIRG} with a corrector potential of the form $xl_\mu$ to account for the current component $J_l$ that the IRG channel alone cannot capture.
Crucially, their construction assumes that $J$ has compact \textit{spacetime} support, which by charge conservation excludes configurations with nonzero total charge.

The same authors revisited this construction in Sec.~4.3 of their later work \cite{Hollands2026}, in which they relaxed the assumption of compact spacetime support and reformulated the procedure in terms of a backward integration scheme from final data prescribed at future null infinity.
Their backward integration scheme requires that, after subtraction of a suitable Coulomb mode, the asymptotic expansion coefficients of $A_\mu$ and $J^\mu$, together with their derivatives, vanish as $u\to-\infty$ along future null infinity.
It also requires decay of the asymptotic electric field as $\ab{u}\to\infty$.
These requirements, however, exclude an important class of astrophysically relevant configurations, namely, spatially confined sources that radiate eternally (e.g. a point charge on a circular geodesic, which is commonly considered in electromagnetic self-force calculations \cite{Torres2022}).\footnote{For spin~2, Hollands and Toomani \cite{Hollands2026} develop a forward integration scheme (see their Sec.~3.2).
They argue that this scheme should apply to retarded solutions sourced by bodies on bound orbits around Kerr.
For spin~1, they indicate that forward integration is also possible, but outline only the backward integration scheme.}

In Sec.~4.2 of the same work, they also presented another non-vacuum reconstruction theorem which they attribute to Green \cite{Green2021,Green2021notes}.
This remarkable result gives the gauge field $A_\mu$ in terms of the current and two $s=\pm1$ potentials obtained by integrating the physical Maxwell scalars $\phi_0$ and $\phi_2$ in time; see Eqs.~(137) and (140) therein.
This construction solves Maxwell's equations provided that the integration constants are chosen so that the equations hold on an initial hypersurface intersecting each orbit of the stationary Killing field.
To determine $\phi_0$ and $\phi_2$, one must evolve the $s=\pm1$ Teukolsky equations \eqref{eq:TME} from initial data satisfying Maxwell's equations \eqref{eq:NonVacuumMaxwell}.
These data also fix the initial value of $\phi_1$.
Once $\phi_0$ and $\phi_2$ are known, however, one may also integrate Eq.~\eqref{eq:NonVacuumMaxwell} to obtain $\phi_1$.
Together, the three Maxwell scalars fully determine the field-strength tensor $F_{\mu\nu}$ via Eq.~\eqref{eq:FaradayTensorScalars}.
Thus, applying their Eq.~(140) already entails much of the work of solving Maxwell's equations directly.

A related approach to non-vacuum metric reconstruction was developed in \cite{Wardell2025} using the AAB identity (after Aksteiner, Andersson and B\"ackdahl) \cite{Aksteiner2019new}.
This construction, although remarkable, yields the Lie derivative $\mc{L}_{\pd_t}h_{\alpha\beta}$ of the metric perturbation instead of $h_{\alpha\beta}$ directly, and consequently leaves its stationary sector undetermined.
The spin-1 analogue of the AAB identity, unfortunately, reduces to a gauge transformation between the IRG and ORG channels (see Remark~I.2 in \cite{Aksteiner2019new}), and thus it is not immediately useful for gauge field reconstruction.

A different approach, and the one closest in spirit to ours, was proposed by Kofro\v{n} \cite{Kofron2022} within the Debye-potential formalism on vacuum type-D backgrounds.
Exploiting the linearity of Maxwell's equations, he wrote down a formal decomposition of the current $J$ into three separately conserved components, each compatible with one of the three Debye potentials; see his Eq.~(59).
The central problem is to construct these three components explicitly from a prescribed current $J$.
To our knowledge, this problem has remained open.

Here we solve it on Kerr for any smooth, conserved current of compact radial support.
The FI-compatible current carries precisely the same charge as $J$ for every spherical Gaussian surface, while the IRG- and ORG-compatible currents are individually neutral and have vanishing $l$- and $n$-components, respectively.

The reconstruction problem thus reduces to three independent scalar problems.
In particular, no compatibility conditions need be imposed among the three Hertz potentials.
Superposing the reconstructed gauge fields yields a particular solution of Maxwell's equations sourced by $J$, to which one may add a homogeneous solution to satisfy the prescribed initial and boundary conditions.
We require no decay in time of either the current or the field.
This allows us to treat spatially confined sources that radiate eternally, as often assumed in radiation-reaction calculations.
The backward integration scheme of \cite{Hollands2026} excludes such sources.

\subsubsection{Point charge and the Coulomb sector}

A point charge held fixed on the symmetry axis of a Kerr black hole provides a nontrivial check of our construction and illustrates its applicability to distributional sources.

Cohen et al.~\cite{Cohen1974PointCharge} directly solved the inhomogeneous Teukolsky equation \eqref{eq:TME} for $\phi_2$ and then recovered $\phi_1$ from Eqs.~\eqref{eq:NonVacuumMaxwell21b} and \eqref{eq:NonVacuumMaxwell21d}.
Closed-form expressions for the Maxwell scalars and gauge field were subsequently obtained by L\'eaut\'e \cite{Leaute1977} and Misra \cite{Misra1977}.
Later, Linet \cite{Linet1979} solved the inhomogeneous Teukolsky equation for $\phi_0$ and constructed the corresponding Debye potential.
Because the $\ell=0$ mode is absent from $\phi_0$, the Coulomb contribution was supplied separately through a term in the Debye potential that is singular at the south pole $\theta=\pi$; see his Eq.~(28).
We refer to this separate step as the \emph{Coulomb completion}.\footnote{This is the electromagnetic analogue of the completion problem familiar from metric reconstruction, where perturbations of the black-hole mass and angular momentum must be supplied separately; see \cite{Merlin2016}.}
In Schwarzschild, Keidl et al.~\cite{Keidl2007} solved the Teukolsky equation for $\phi_2$ and reconstructed the gauge field in a radiation gauge.
Since $\phi_2$ likewise contains no $\ell=0$ mode, they supplied the Coulomb completion separately to recover the Copson--Linet solution for a point charge outside an uncharged black hole \cite{Copson1928,Linet1976}.\footnote{Copson's original solution \cite{Copson1928} has the wrong monopole content: its total charge does not coincide with that of the point particle.
Linet corrected the solution in \cite{Linet1976}; see App.~A of \cite{Wiseman2000} for a discussion.}
Kofro\v{n} \cite{Kofron2020} also computed Debye potentials for point particles sourcing fields of arbitrary spin.
In the electromagnetic specialization, the Coulomb sector is represented by an axis-singular Debye potential; see his Eq.~(84).

We emphasize that the use of axis-singular Hertz potentials requires care.
As we show in Sec.~\ref{subsec:ObstructionsMonopoleMode}, such potentials may reproduce the Coulomb field pointwise away from the axis.
Distributionally, however, the reconstruction operators generate additional Dirac delta functions supported on the axis.
These contributions cannot be gauged away and violate Maxwell's equations in vacuum.
This issue closely parallels the discussion in App.~A of \cite{vandeMeent2017}, where axis-singular $s=\pm2$ Hertz potentials are generally associated with additional stress-energy supported on the symmetry axis.

Our construction captures the Coulomb sector entirely through the FI channel.
The corresponding Hertz potential is regular on the entire two-sphere, eliminating the need for a separate, axis-singular Coulomb completion.

\subsection{Structure of the paper}

Although our derivation relies on the Geroch--Held--Penrose (GHP) formalism, the resulting reconstruction formulas can be verified directly using standard tensor calculus.
We therefore present our main results in Secs.~\ref{sec:ResultsVacuum} and \ref{sec:ResultsNonVacuum} before deriving them in Sec.~\ref{sec:Derivation}.

Section~\ref{sec:ResultsVacuum} presents our vacuum results.
After introducing our conventions, mode functions, and Teukolsky--Starobinsky identities in Secs.~\ref{subsec:Definitions}--\ref{subsec:TeukolskyStarobinskyIdentities}, we construct a compatible triplet of single-mode Maxwell scalars in Sec.~\ref{subsec:MaxwellRelations}.
We give explicit formulas for the reconstructed gauge field in both IRG and ORG in Sec.~\ref{subsec:GaugeFieldReconstruction} and verify them directly in Sec.~\ref{subsec:ConsistencyChecks}.

Section~\ref{sec:ResultsNonVacuum} addresses reconstruction in the presence of sources.
Following some preliminary definitions in Sec.~\ref{subsec:DefinitionsNonVacuum}, we identify the obstructions associated with the tetrad components of the current in Sec.~\ref{subsec:ObstructionsTetradComponents} and the Coulomb mode in Sec.~\ref{subsec:ObstructionsMonopoleMode}.
We overcome these obstructions with the three-channel current decomposition of Sec.~\ref{subsec:ThreeChannelDecomposition}, which we illustrate in Sec.~\ref{subsec:Example} for a point charge held fixed on the symmetry axis of a Kerr black hole.

Section~\ref{sec:Derivation} derives these results.
We begin in Sec.~\ref{subsec:GHPreview} by reviewing the GHP operators and identities specialized to Kerr.
In Sec.~\ref{subsec:DerivationVacuum}, we perform the vacuum mode inversion, reconstruct the gauge field in both radiation gauges, and show that its electric and magnetic charges vanish.
In Sec.~\ref{subsec:DerivationNonVacuum}, we establish necessary and sufficient conditions for IRG- and ORG-compatibility, derive the three-channel current decomposition, and complete the point-charge example.

Appendix~\ref{app:PhysicalWeylAndMaxwell} compares the transformation properties of the linearized Weyl and Maxwell scalars under infinitesimal diffeomorphisms, $\mathsf{U}(1)$ gauge transformations, and null-tetrad rotations.
Appendix~\ref{app:GHPelectrodynamics} reviews electromagnetic perturbations of Ricci-flat, non-accelerating Petrov type D spacetimes in the GHP formalism.
Appendix~\ref{app:IdentityPNMandCharge} derives an identity relating the principal null monopole of a current to its electric charge.
Appendix~\ref{app:ExistenceCondition} establishes necessary conditions for FI-compatibility.
Finally, Appendix~\ref{app:GreensFunctions} reviews the Green's function of the Teukolsky equation and derives a new Green's function for the stationary, axisymmetric Fackerell--Ipser equation.

\subsection{Present limitations and future directions}

Our analysis is restricted to subextremal Kerr black holes, $|a|<M$.
At extremality, $|a|=M$, the event and Cauchy horizons coalesce at $r_+=r_-=M$.
The two regular singular points of the radial ODE \eqref{eq:RadialODE} then merge into an irregular singular point, except at the marginally superradiant frequencies $\omega=m\Omega_+$.
The near-horizon geometry of extremal Kerr possesses an enhanced isometry group that underlies the conjectured Kerr/CFT correspondence \cite{Guica2009} (see Sec.~III of \cite{Kapec2020} for a review).
The methods recently developed for metric reconstruction in the extremal and near-extremal regimes \cite{Berens2026pending} should provide a natural starting point for obtaining gauge field reconstruction formulas that remain well behaved in the extremal limit.

Three further limitations arise in the presence of sources.
\begin{itemize}
    \item First, our decomposition assumes that the current has compact radial support, i.e., that it vanishes outside a region $r_1<r<r_2$, with $r_1>r_+$.
    In Sec.~\ref{subsec:NecessaryAndSufficientConditions}, we exploit the vanishing of the current near the horizon to construct smooth auxiliary sources for the $s=\pm1$ Hertz potentials.
    Extending our decomposition to currents that cross the event horizon remains an open problem.

    The assumption that the current vanishes for $r>r_2$ is natural for spatially confined sources.
    Together with its vanishing near the horizon, this ensures that the total charge $Q[J]$ is conserved and allows us to identify the Coulomb contribution to the field for $r>r_2$, as discussed in Sec.~\ref{subsec:ObstructionsMonopoleMode}.

    \item Second, we have established the three-channel decomposition only for smooth currents.
    We invoke smoothness in Sec.~\ref{subsec:ThreeChannelDecomposition_Radiation} to prove that the IRG- and ORG-compatible currents are individually neutral, as required for reconstruction via the $s=\pm1$ Hertz potentials.

    Nevertheless, our construction also applies to certain distributional currents.
    For instance, in Sec.~\ref{subsec:Example}, we reconstruct the gauge field of a point charge held fixed on the symmetry axis of the black hole.
    A generalization to arbitrary distributional currents lies beyond the scope of this work.

    \item Third, although our current decomposition is explicit, reconstructing the gauge field generally requires solving the sourced Fackerell--Ipser equation \eqref{eq:FackerellIpser}, which is not completely separable on Kerr for $a\ne0$.
    To our knowledge, no explicit expression for its full retarded Green's function is available.
    Alternatively, one could adapt the numerical methods developed by R\'acz and T\'oth \cite{Racz2024} for the homogeneous equation.

    The retarded Green's function for the Teukolsky equation \eqref{eq:TME} is well known (see Sec.~VI of \cite{Chrzanowski1975} or Sec.~4 of \cite{Pound2022}).
    In the stationary, axisymmetric sector, Linet \cite{Linet1979New} obtained a particularly simple representation as a single integral of elementary functions, which we review in App.~\ref{subsec:GreenTeukolsky}.
    In App.~\ref{subsec:FackerellIpserGreen}, we exploit the reconstruction map from the $s=-1$ Teukolsky equation to the Fackerell--Ipser equation and supply the missing monopole contribution to obtain an analytic expression for the corresponding Fackerell--Ipser Green's function.
    To our knowledge, this result is new.
    An interesting open problem is to extend this construction to time-dependent, nonaxisymmetric sources.
\end{itemize}

\section{Statement of results: vacuum}
\label{sec:ResultsVacuum}

In this section, we reconstruct the gauge field $A_\mu$ from a single radiative mode of any one of the three Maxwell scalars $\phi_0$, $\phi_1$, or $\phi_2$.
Our main results are Eqs.~\eqref{eq:GaugeFieldIRG} and \eqref{eq:GaugeFieldORG}, which give $A_\mu$ in IRG and ORG, respectively, without reference to the Hertz potentials.
We defer their derivation to Sec.~\ref{subsec:DerivationVacuum}.

We begin with a few preliminary definitions in Sec.~\ref{subsec:Definitions} and then introduce the angular and radial mode functions in Sec.~\ref{subsec:RadialAndAngularModes}.
We next present the Teukolsky--Starobinsky constants in Sec.~\ref{subsec:TeukolskyStarobinskyConstants} and the associated radial and angular Teukolsky--Starobinsky identities in Sec.~\ref{subsec:TeukolskyStarobinskyIdentities}.
In Sec.~\ref{subsec:MaxwellRelations}, we give a single-mode triplet of Maxwell scalars that specifies the input to the reconstruction procedure.
We then present the explicit gauge field reconstruction formulas in Sec.~\ref{subsec:GaugeFieldReconstruction} and conclude with a number of consistency checks in Sec.~\ref{subsec:ConsistencyChecks}.

\subsection{Preliminary definitions}
\label{subsec:Definitions}

The Kerr metric \eqref{eq:Kerr} has an outer event horizon $r=r_+$ and an inner Cauchy horizon $r=r_-$ at the two roots of $\Delta=(r-r_+)(r-r_-)$.
These horizons rotate with angular velocities $\Omega_\pm$, where
\begin{align}
    r_\pm=M\pm\sqrt{M^2-a^2},\qquad
    \Omega_\pm=\frac{a}{2Mr_\pm}
    =\frac{a}{r_\pm^2+a^2}.
\end{align}
The corresponding signed surface gravities are
\begin{align}
    \label{eq:SurfaceGravity}
    \kappa_{\pm}=\pm\frac{r_+-r_-}{4Mr_{\pm}}.
\end{align}
In the exterior $r>r_+$, we introduce the tortoise coordinate
\begin{align}
    \label{eq:TortoiseCoordinate}
    r_*=r+c_+\ln\pa{\frac{r-r_+}{2M}}-c_-\ln\pa{\frac{r-r_-}{2M}},\qquad
    c_\pm=\frac{2Mr_\pm}{r_+-r_-},
\end{align}
and the azimuthal shift
\begin{align}
    \label{eq:SharpCoordinate}
    r_\sharp=\frac{a}{r_+-r_-}\ln\pa{\frac{r-r_+}{r-r_-}}.
\end{align}
These functions enter the outgoing and ingoing Kerr coordinates of Sec.~\ref{subsec:DefinitionsNonVacuum} and satisfy
\begin{align}
    \label{eq:CoordinateDerivatives}
    \frac{dr_*}{dr}=\frac{r^2+a^2}{\Delta},\qquad
    \frac{dr_\sharp}{dr}=\frac{a}{\Delta}.
\end{align}
Although $\Omega_-$ is undefined at $a=0$, the combination $c_-\Omega_-=a/(r_+-r_-)$ that enters the radial modes has a smooth Schwarzschild limit.
Finally, the frequency of a mode $e^{-i\omega t+im\phi}$ with respect to the event horizon generator $\pd_t+\Omega_+\pd_\phi$ is
\begin{align}
    k=\omega-m\Omega_+.
\end{align}

\subsection{Angular and radial modes}
\label{subsec:RadialAndAngularModes}

Following Secs.~2.2 and 2.3 of \cite{Berens2024}, we express the angular and radial modes of arbitrary spin weight $s$ in terms of confluent Heun functions.

For fixed $s$, $\omega$, and $m$, regularity at both poles selects a discrete set of angular eigenvalues $\lambda_{\omega\ell m}^{(s)}$, with $\ell\geq\max\pa{\ab{s},\ab{m}}$.
The corresponding spin-weighted spheroidal eigenfunctions are
\begin{align}
    \label{eq:AngularModes}
    \hat{S}_{\omega\ell m}^{(s)}(\theta)=\pa{1-\cos{\theta}}^{\mu_1}\pa{1+\cos{\theta}}^{\mu_2}e^{a\omega\pa{1+\cos{\theta}}}\,H\pa{\frac{1+\cos{\theta}}{2}},
\end{align}
where the hat denotes the normalization fixed by $H(0)=1$.
Here
\begin{align}
    H(z)=\HeunC\pa{-p+\beta,2\beta,2\mu_2+1,2\mu_1+1,4a\omega;z}
\end{align}
is the confluent Heun function in the notation of \textsc{Mathematica}, with parameters
\begin{subequations}
    \begin{gather}
        \mu_1=\frac{|s+m|}{2},\qquad
        \mu_2=\frac{|s-m|}{2},\qquad
        \beta=2a\omega\pa{\mu_1+\mu_2+s+1},\\
        p=-\lambda_{\omega\ell m}^{(s)}-s(s+1)+2a\omega(\mu_1-\mu_2-m)+(\mu_1+\mu_2)^2+\mu_1+\mu_2.
    \end{gather}
\end{subequations}
The eigenmodes in Eq.~\eqref{eq:AngularModes} are orthogonal, though not orthonormal.
For real frequency $\omega$, they are complete over the interval $\theta\in[0,\pi]$.
Further properties of the eigenmodes and the eigenvalues are presented in Sec.~2.2 of \cite{Berens2024}.
A full derivation of the modes and a method for numerically determining the eigenvalues are given in App.~F of \cite{Berens2024}.

The following identities will prove useful:
\begin{align}
    \label{eq:AngularSymmetries}
    \lambda_{\omega\ell m}^{(-s)}=\lambda_{\omega\ell m}^{(s)}+2s,\qquad
    \ol{\lambda}_{\omega\ell m}^{(s)}=\lambda_{-\ol{\omega},\ell,-m}^{(s)},\qquad
    \ol{\hat{S}}_{\omega\ell m}^{(s)}=\hat{S}_{-\ol{\omega},\ell,-m}^{(-s)}.
\end{align}

For generic complex frequency $\omega$, the radial equation admits a basis of ``in'' and ``out'' modes, purely ingoing and outgoing at the event horizon, respectively.
We choose the normalization
\begin{subequations}
    \label{eq:RadialModes}
    \begin{align}
        \hat{R}_{\omega\ell m}^{(s)\,{\rm in}}(r)&=\pa{r_+-r_-}^{-\xi_2-s}\pa{r-r_+}^{-\xi_1-s}\pa{r-r_-}^{\xi_2}e^{i\omega(r-r_+)}H^{\rm in}\pa{-\frac{r-r_+}{r_+-r_-}},\\
        \hat{R}_{\omega\ell m}^{(s)\,{\rm out}}(r)&=\pa{r_+-r_-}^{-\xi_2}\pa{r-r_+}^{\xi_1}\pa{r-r_-}^{\xi_2}e^{i\omega(r-r_+)}H^{\rm out}\pa{-\frac{r-r_+}{r_+-r_-}},
    \end{align}
\end{subequations}
where
\begin{subequations}
    \label{eq:RadialHeun}
    \begin{align}
        H^{\rm in}(z)&=\HeunC\pa{q+(\epsilon-\delta)(1-\gamma),\alpha+\epsilon(1-\gamma),2-\gamma,\delta,\epsilon;z},\\
        H^{\rm out}(z)&=\HeunC\pa{q,\alpha,\gamma,\delta,\epsilon;z},
    \end{align}
\end{subequations}
with parameters
\begin{subequations}
    \begin{gather}
        \xi_1=ic_+\pa{\omega-m\Omega_+}
        =ic_+k,\qquad
        \xi_2=-ic_-\pa{\omega-m\Omega_-},\\
        \gamma=2\xi_1+s+1,\qquad
        \delta=2\xi_2+s+1,\qquad
        \epsilon=-2i\omega\pa{r_+-r_-},\\
        \alpha=-2i\omega(2s+1)\pa{r_+-r_-},\qquad
        q=-2i\omega r_+(2s+1)+\lambda_{\omega\ell m}^{(s)}.
    \end{gather}
\end{subequations}
These modes are derived in App.~G of \cite{Berens2024}.
They also admit MST expansions in hypergeometric functions---so-called after Mano, Suzuki, and Takasugi \cite{Mano1996}---which we give explicitly in Paper III of our metric reconstruction series \cite{Berens2026pending}.

The near-horizon behavior of these modes is conveniently expressed in terms of the tortoise coordinate \eqref{eq:TortoiseCoordinate}:
\begin{subequations}
    \label{eq:HorizonBehavior}
    \begin{align}
        \hat{R}_{\omega\ell m}^{(s)\,{\rm in}}(r)&\stackrel{r\to r_+}{\approx}\pa{r_+-r_-}^{-s}\pa{r-r_+}^{-ic_+k-s}\approx\br{e^{ikr_+}\frac{\pa{r_+-r_-}^{-ic_-k}}{\pa{r_++r_-}^{2ikM}}}\Delta^{-s}e^{-ikr_*},\\
        \hat{R}_{\omega\ell m}^{(s)\,{\rm out}}(r)&\stackrel{r\to r_+}{\approx}\pa{r-r_+}^{ic_+k}\approx\br{e^{-ikr_+}\frac{\pa{r_+-r_-}^{ic_-k}}{\pa{r_++r_-}^{-2ikM}}}e^{ikr_*}.
    \end{align}
\end{subequations}
A useful identity is
\begin{align}
    \label{eq:RadialSymmetries}
    \ol{\hat{R}}_{\omega\ell m}^{(s)\,{\rm in/out}}=\hat{R}_{-\ol{\omega},\ell,-m}^{(s)\,{\rm in/out}}
    =\Delta^{-s}\hat{R}_{\ol{\omega}\ell m}^{(-s)\,{\rm out/in}}.
\end{align}

As shown by Motohashi and Suichi \cite{Motohashi2026}, the radial modes \eqref{eq:RadialModes} generically have simple poles at the frequencies\footnote{Our normalization of the radial modes differs from that of Motohashi and Suichi by entire, nowhere vanishing functions of the frequency; compare our Eq.~\eqref{eq:HorizonBehavior} with their Eqs.~(6) and (10).
This does not alter the location and order of the poles, although the associated residues differ by the corresponding normalization factors.}
\begin{align}
    \label{eq:Poles}
    \omega_{mN}^{(s)\,\rm in}=m\Omega_+-i(1-s+N)\kappa_+,\qquad
    \omega_{mN}^{(s)\,\rm out}=m\Omega_++i(1+s+N)\kappa_+,
\end{align}
where $N$ is a nonnegative integer, and $\kappa_+$ is the surface gravity of the event horizon, defined in Eq.~\eqref{eq:SurfaceGravity}.
These poles arise when the third parameter of the confluent Heun function in Eq.~\eqref{eq:RadialHeun} is a nonpositive integer, i.e., when $2-\gamma=-N$ for the ingoing modes or $\gamma=-N$ for the outgoing modes.
Near any such simple pole, the rescaled mode
\begin{align}
    \widetilde{R}_{\omega\ell m}^{(s)\,\rm in/out}(r)=\pa{\omega-\omega_{mN}^{(s)\,\rm in/out}}\hat{R}_{\omega\ell m}^{(s)\,\rm in/out}(r)
\end{align}
admits an analytic continuation to the pole, where its value equals the residue of the original radial mode.
At $\omega=m\Omega_+$, the residue of the ingoing $s=+1$ mode is proportional to the outgoing mode.

\subsection{Teukolsky--Starobinsky constants}
\label{subsec:TeukolskyStarobinskyConstants}

For spin~1, the angular and radial Teukolsky--Starobinsky constants coincide \cite{Teukolsky1974,Starobinski1974,Casals2021},
\begin{align}
    \label{eq:TSconstants}
    \mc{D}_{\omega\ell m}=\mc{C}_{\omega\ell m}
    =\pa{\lambda_{\omega\ell m}^{(+1)}+2}^2-4a\omega(a\omega-m).
\end{align}
As in the gravitational case \cite{Berens2024}, the angular constant factorizes as
\begin{align}
    \mc{D}_{\omega\ell m}=\hat{D}_{\omega\ell m}\hat{D}_{\omega\ell m}',
\end{align}
where
\begin{align}
    \label{eq:AngularTSConstants}
    \hat{D}_{\omega\ell m}=
    \begin{cases}
        m(m-1),&m<0,\\
        -\lambda_{\omega\ell0}^{(+1)}+2(a\omega-1),&m=0,\\
        \frac{\mc{D}_{\omega\ell m}}{m(m+1)},&m>0,
    \end{cases}\qquad
    \hat{D}_{\omega\ell m}'=
    \begin{cases}
        \frac{\mc{D}_{\omega\ell m}}{m(m-1)},&m<0,\\
        -\lambda_{\omega\ell0}^{(+1)}-2(a\omega+1),&m=0,\\
        m(m+1),&m>0.
    \end{cases}
\end{align}
Similarly, the radial Teukolsky--Starobinsky constants satisfy
\begin{align}
    \mc{C}_{\omega\ell m}=\hat{\msc{C}}_{\omega\ell m}'^{\,\text{in}}\hat{\msc{C}}_{\omega\ell m}^{\text{in}}
    =\hat{\msc{C}}_{\omega\ell m}'^{\,\text{out}}\hat{\msc{C}}_{\omega\ell m}^{\text{out}}.
\end{align}

The individual radial factors are
\begin{subequations}
    \label{eq:RadialTSConstants1}
    \begin{align}
        \frac{1}{2}\hat{\msc{C}}_{\omega\ell m}^{\text{in}}&=8iMkr_+\br{2iMkr_+-(r_+-M)}
        =iw\br{iw-2(r_+-M)},\\
        2\hat{\msc{C}}_{\omega\ell m}'^{\,\text{out}}&=8iMkr_+\br{2iMkr_++(r_+-M)}
        =iw\br{iw+2(r_+-M)},
    \end{align}
\end{subequations}
where $w=4Mkr_+$, and
\begin{subequations}
    \label{eq:RadialTSConstants2}
    \begin{align}
        \hat{\msc{C}}_{\omega\ell m}'^{\,\text{in}}&=\frac{\mc{C}_{\omega\ell m}}{\hat{\msc{C}}_{\omega\ell m}^{\text{in}}}
        =\frac{\mc{C}_{\omega\ell m}}{2iw\br{iw-2(r_+-M)}},\\
        \hat{\msc{C}}_{\omega\ell m}^{\text{out}}&=\frac{\mc{C}_{\omega\ell m}}{\hat{\msc{C}}_{\omega\ell m}'^{\,\text{out}}}
        =\frac{2\mc{C}_{\omega\ell m}}{iw\br{iw+2(r_+-M)}}.
    \end{align}
\end{subequations}
The products $\mc{D}_{\omega\ell m}$ and $\mc{C}_{\omega\ell m}$ are independent of the mode normalizations.
The factors $\hat{D}_{\omega\ell m}$, $\hat{D}_{\omega\ell m}'$, $\hat{\msc{C}}_{\omega\ell m}^{\rm in}$, $\hat{\msc{C}}_{\omega\ell m}'^{\,\rm in}$, $\hat{\msc{C}}_{\omega\ell m}^{\rm out}$, and $\hat{\msc{C}}_{\omega\ell m}'^{\,\rm out}$ depend on the relative normalization of the $s=+1$ and $s=-1$ modes.
The expressions above correspond to the choices in Eqs.~\eqref{eq:AngularModes} and \eqref{eq:RadialModes}.

The symmetries of $\lambda_{\omega\ell m}^{(s)}$ given in Eq.~\eqref{eq:AngularSymmetries} yield the following identities
\begin{subequations}
    \begin{gather}
        \ol{\hat{D}}_{\ol{\omega}\ell m}=\hat{D}_{\omega\ell m},\qquad
        \ol{\hat{D}_{}'}_{\!\!\ol{\omega}\ell m}=\hat{D}_{\omega\ell m}',\qquad
        \hat{D}_{-\omega,\ell,-m}=\hat{D}_{\omega\ell m}',\\
        \ol{\hat{\msc{C}}}_{\omega\ell m}^{\rm in/out}=\hat{\msc{C}}_{-\ol{\omega},\ell,-m}^{\rm in/out},\qquad
        \ol{\hat{\msc{C}}_{}'}_{\!\!\!\omega\ell m}^{\rm in/out}=\hat{\msc{C}}_{-\ol{\omega},\ell,-m}'^{\rm\,in/out},
    \end{gather}
\end{subequations}
which are the same symmetry relations as those obeyed by the Teukolsky--Starobinsky constants of the spin-2 radial and angular modes---see Eq.~(2.30) in \cite{Berens2024}.

We now discuss the analytic structure of the radial Teukolsky--Starobinsky constants.
By Eq.~\eqref{eq:RadialTSConstants1}, $\hat{\msc{C}}_{\omega\ell m}^{\rm in}$ has simple zeros at
\begin{subequations}
    \begin{align}
        \label{eq:ZerosofRadialConstantsIn}
        \omega_{m0}^{(+1)\,\rm in}=m\Omega_+,\qquad
        \omega_{m1}^{(+1)\,\rm in}=m\Omega_+-i\kappa_+.
    \end{align}
    Similarly, $\hat{\msc{C}}_{\omega\ell m}'^{\rm out}$ has simple zeros at
    \begin{align}
        \label{eq:ZerosofRadialConstantsOut}
        \omega_{m0}^{(-1)\,\rm out}=m\Omega_+,\qquad
        \omega_{m1}^{(-1)\,\rm out}=m\Omega_++i\kappa_+.
    \end{align}
\end{subequations}
As we show below, $\mc{C}_{\omega\ell m}$ never vanishes for regular angular modes.
Therefore, Eq.~\eqref{eq:RadialTSConstants2} implies that $\hat{\msc{C}}_{\omega\ell m}'^{\,\rm in}$ and $\hat{\msc{C}}_{\omega\ell m}^{\rm out}$ have simple poles at the frequencies \eqref{eq:ZerosofRadialConstantsIn} and \eqref{eq:ZerosofRadialConstantsOut}, respectively.

Finally, we note an interesting point about algebraically special modes.
An algebraically special frequency is a zero of the radial Teukolsky--Starobinsky constant $\mc{C}_{\omega\ell m}$.
For real $\omega$, Eq.~\eqref{eq:TSconstants} and Lemma~2.11 of \cite{Casals2021} imply that $\mc{C}_{\omega\ell m}>0$.
Regularity of the angular mode excludes zeros even for complex $\omega$.
Indeed, a zero would require
\begin{align}
    \lambda_{\omega\ell m}^{(+1)}=-2\pm\sqrt{4a\omega(a\omega-m)}.
\end{align}
Borissov and Fiziev \cite{Borissov2009} explicitly constructed angular solutions corresponding to both of these values of the separation constant and showed that each is regular at one pole and singular at the other.
Since regularity at either pole uniquely determines the angular solution up to normalization (see the discussion following Eqs.~(F.10) and (F.11) of \cite{Berens2024}), neither value can correspond to a regular angular mode.
Thus, by Eq.~\eqref{eq:TSconstants}, there are no algebraically special electromagnetic modes with regular angular dependence.\footnote{A related statement concerning the absence of total-transmission modes with regular angular dependence was made by Staicova and Fiziev in \cite{Staicova2015}, although no proof was given there.}

Linearized gravitational perturbations evade this argument because the spin-2 Teukolsky--Starobinsky constants differ by $144M^2\omega^2$; see Eq.~(2.23) of \cite{Berens2024}.
This additional term allows the radial constant to vanish even when the angular constant does not.

\subsection{Radial and angular Teukolsky--Starobinsky identities}
\label{subsec:TeukolskyStarobinskyIdentities}

We define radial operators
\begin{align}
    \label{eq:Dn}
    \msc{D}_n=\pd_r-\frac{iK}{\Delta}+2n\frac{r-M}{\Delta},\qquad
    \msc{D}_n^\dagger=\pd_r+\frac{iK}{\Delta}+2n\frac{r-M}{\Delta},
\end{align}
where $K$ is defined in Eq.~\eqref{eq:Potentials}.
We also introduce the angular operators
\begin{align}
    \label{eq:Ln}
    \msc{L}_n=\pd_\theta+Q+n\cot{\theta},\qquad
    \msc{L}_n^\dagger=\pd_\theta-Q+n\cot{\theta},\qquad
    Q=-a\omega\sin{\theta}+\frac{m}{\sin{\theta}}.
\end{align}

These operators are the ``mode versions'' of the directional derivatives $l^\mu\pd_\mu$, $n^\mu\pd_\mu$, $m^\mu\pd_\mu$, and $\ol{m}^\mu\pd_\mu$.
That is, their action on a single-mode scalar field $f(r,\theta)e^{-i\omega t+im\phi}$ is given by
\begin{subequations}
    \begin{align}
        l\br{f(r,\theta)e^{-i\omega t+im\phi}}&=\msc{D}_0f(r,\theta)e^{-i\omega t+im\phi},\\
        \frac{\Sigma}{\Delta}n\br{f(r,\theta)e^{-i\omega t+im\phi}}&=-\frac{1}{2}\msc{D}_0^\dagger f(r,\theta)e^{-i\omega t+im\phi},\\
        \mc{L}_n\br{f(r,\theta)e^{-i\omega t+im\phi}}&=\msc{L}_nf(r,\theta)e^{-i\omega t+im\phi},\\
        \ol{\mc{L}}_n\br{f(r,\theta)e^{-i\omega t+im\phi}}&=\msc{L}_n^\dagger f(r,\theta)e^{-i\omega t+im\phi}.
    \end{align}
\end{subequations}

In terms of these operators, the radial and angular ODEs~\eqref{eq:RadialODE} and \eqref{eq:AngularODE} can be written as
\begin{subequations}
    \label{eq:RadialAndAngularEquations}
    \begin{align}
        \pa{\Delta\msc{D}_1\msc{D}_1^\dagger+2i\omega r-\lambda_{\omega\ell m}^{(-1)}}R_{\omega\ell m}^{(+1)}(r)&=0,
        &\pa{\msc{L}_0^\dagger\msc{L}_1-2a\omega\cos{\theta}+\lambda_{\omega\ell m}^{(-1)}}S_{\omega\ell m}^{(+1)}(\theta)&=0,\\
        \pa{\Delta\msc{D}_0^\dagger\msc{D}_0-2i\omega r-\lambda_{\omega\ell m}^{(-1)}}R_{\omega\ell m}^{(-1)}(r)&=0,
        &\pa{\msc{L}_0\msc{L}_1^\dagger+2a\omega\cos{\theta}+\lambda_{\omega\ell m}^{(-1)}}S_{\omega\ell m}^{(-1)}(\theta)&=0.
    \end{align}
\end{subequations}

In terms of the same operators, the Fackerell--Ipser equation~\eqref{eq:FackerellIpserSingleMode} for a Fourier mode of $\zeta\phi_1$ reads
\begin{align}
    \label{eq:FImodelevel}
    \pa{\msc{D}_0\frac{\Delta}{\zeta^2}\msc{D}_0^\dagger+\msc{L}_1^\dagger\frac{1}{\zeta^2}\msc{L}_0}\zeta F_{\omega m}^{\rm FI}(r,\theta)=0.
\end{align}

A direct calculation shows that the angular Teukolsky--Starobinsky identities relate solutions of Eq.~\eqref{eq:AngularODE} with opposite spin weights.
The proportionality constants depend on the normalization of the modes.
For the choice~\eqref{eq:AngularModes}, we obtain
\begin{subequations}
    \label{eq:AngularTSI}
    \begin{align}
        \msc{L}_0\msc{L}_1\hat{S}_{\omega\ell m}^{(+1)}(\theta)&=\hat{D}_{\omega\ell m}\hat{S}_{\omega\ell m}^{(-1)}(\theta),\\
        \msc{L}_0^\dagger\msc{L}_1^\dagger\hat{S}_{\omega\ell m}^{(-1)}(\theta)&=\hat{D}_{\omega\ell m}'\hat{S}_{\omega\ell m}^{(+1)}(\theta),
    \end{align}
\end{subequations}
where
$\hat{D}_{\omega\ell m}$ and
$\hat{D}_{\omega\ell m}'$
are the angular Teukolsky--Starobinsky constants given in Eq.~\eqref{eq:AngularTSConstants}.

The radial identities likewise reverse the spin weight while preserving the choice of ``in'' or ``out'' mode.
With the normalization~\eqref{eq:RadialModes}, we obtain
\begin{subequations}
    \label{eq:RadialTSI}
    \begin{align}
        \msc{D}_0^2\hat{R}_{\omega\ell m}^{(-1)\,\rm in/out}(r)&=\frac{1}{2}\hat{\msc{C}}_{\omega\ell m}^{\rm in/out}\hat{R}_{\omega\ell m}^{(+1)\,\rm in/out}(r),\\
        \msc{D}_0^{\dagger2}\Delta\hat{R}_{\omega\ell m}^{(+1)\,\rm in/out}(r)&=2\hat{\msc{C}}_{\omega\ell m}'^{\,\rm in/out}\Delta^{-1}\hat{R}_{\omega\ell m}^{(-1)\,\rm in/out}(r).
    \end{align}
\end{subequations}

The radial Teukolsky--Starobinsky constants $\hat{\msc{C}}_{\omega\ell m}^{\rm in/out}$ and $\hat{\msc{C}}_{\omega\ell m}'^{\,\rm in/out}$ are given in Eqs.~\eqref{eq:RadialTSConstants1} and \eqref{eq:RadialTSConstants2}.
The derivation of these constants is analogous to that of their gravitational counterparts presented in App.~G of \cite{Berens2024}.
We refer to Eqs.~\eqref{eq:AngularTSI} and \eqref{eq:RadialTSI} as the angular and radial Teukolsky--Starobinsky identities in first form, respectively.

For fixed $\omega$, $\ell$, and $m$, we can construct a Fackerell--Ipser mode from radial and angular modes of opposite spin weights and their first derivatives.
In particular,
\begin{subequations}
    \begin{align}
        \br{\pa{\msc{D}_0-\frac{1}{\zeta}}\msc{L}_1-\frac{ia\sin{\theta}}{\zeta}\msc{D}_0}\hat{R}_{\omega\ell m}^{(-1)}(r)\hat{S}_{\omega\ell m}^{(+1)}(\theta)
    \end{align}
    solves Eq.~\eqref{eq:FImodelevel}, as does
    \begin{align}
        \br{\pa{\msc{D}_0^\dagger-\frac{1}{\zeta}}\msc{L}_1^\dagger-\frac{ia\sin{\theta}}{\zeta}\msc{D}_0^\dagger}\Delta\hat{R}_{\omega\ell m}^{(+1)}(r)\hat{S}_{\omega\ell m}^{(-1)}(\theta).
    \end{align}
\end{subequations}
The two expressions are proportional provided both radial modes are ingoing or both are outgoing.
With the normalization of our angular and radial modes given in Eqs.~\eqref{eq:AngularModes} and \eqref{eq:RadialModes}, their relation is
\begin{align}
    \label{eq:MixedTSI}
    -\frac{1}{2}\bigg[\pa{\msc{D}_0^\dagger-\frac{1}{\zeta}}\msc{L}_1^\dagger-&\frac{ia\sin{\theta}}{\zeta}\msc{D}_0^\dagger\bigg]\Delta\hat{R}_{\omega\ell m}^{(+1)\,\rm in/out}(r)\hat{S}_{\omega\ell m}^{(-1)}(\theta)\notag\\
    &=\pa{\frac{\hat{D}_{\omega\ell m}'}{\hat{\msc{C}}_{\omega\ell m}^{\rm in/out}}}\br{\pa{\msc{D}_0-\frac{1}{\zeta}}\msc{L}_1-\frac{ia\sin{\theta}}{\zeta}\msc{D}_0}\hat{R}_{\omega\ell m}^{(-1)\,\rm in/out}(r)\hat{S}_{\omega\ell m}^{(+1)}(\theta).
\end{align}
We shall call this the mixed Teukolsky--Starobinsky identity.

Composing the two angular identities~\eqref{eq:AngularTSI} in either order gives a fourth-order identity that preserves the spin weight,
\begin{subequations}
    \label{eq:AngularTSISecondForm}
    \begin{align}
        \msc{L}_0^\dagger\msc{L}_1^\dagger\msc{L}_0\msc{L}_1\hat{S}_{\omega\ell m}^{(+1)}(\theta)&=\mc{D}_{\omega\ell m}\hat{S}_{\omega\ell m}^{(+1)}(\theta),\\
        \msc{L}_0\msc{L}_1\msc{L}_0^\dagger\msc{L}_1^\dagger\hat{S}_{\omega\ell m}^{(-1)}(\theta)&=\mc{D}_{\omega\ell m}\hat{S}_{\omega\ell m}^{(-1)}(\theta),
    \end{align}
\end{subequations}
where $\mc{D}_{\omega\ell m}$ is the Teukolsky--Starobinsky constant given in Eq.~\eqref{eq:TSconstants}.

Similarly, composing the radial identities~\eqref{eq:RadialTSI} gives
\begin{subequations}
    \label{eq:RadialTSISecondForm}
    \begin{align}
        \Delta\msc{D}_0^{\dagger2}\Delta\msc{D}_0^2\hat{R}_{\omega\ell m}^{(-1)\,\rm in/out}(r)&=\mc{C}_{\omega\ell m}\hat{R}_{\omega\ell m}^{(-1)\,\rm in/out}(r),\\
        \msc{D}_0^2\Delta\msc{D}_0^{\dagger2}\Delta\hat{R}_{\omega\ell m}^{(+1)\,\rm in/out}(r)&=\mc{C}_{\omega\ell m}\hat{R}_{\omega\ell m}^{(+1)\,\rm in/out}(r),
    \end{align}
\end{subequations}
where $\mc{C}_{\omega\ell m}$ is the Teukolsky--Starobinsky constant given in Eq.~\eqref{eq:TSconstants}.

We will refer to Eqs.~\eqref{eq:AngularTSISecondForm} and \eqref{eq:RadialTSISecondForm} as the angular and radial Teukolsky--Starobinsky identities in second form.
These identities can be viewed as properties of the angular and radial ODEs, Eqs.~\eqref{eq:AngularODE} and \eqref{eq:RadialODE}, respectively.
As such, they are independent of the specific normalization of the angular or radial modes, and they hold for arbitrary linear combinations of these modes.

For a superposition of ``in'' and ``out'' modes, we apply the reconstruction formulas to each mode separately, using its own radial constants, and add the resulting fields.
We henceforth suppress the labels ``in'' and ``out'' on $\hat{\msc{C}}_{\omega\ell m}^{\rm in/out}$, $\hat{\msc{C}}_{\omega\ell m}'^{\,\rm in/out}$, and $\hat{R}_{\omega\ell m}^{(s)\,\rm in/out}(r)$.

\subsection{Relation between modes of the Maxwell scalars}
\label{subsec:MaxwellRelations}

Given a single mode of $\phi_0$, we can eliminate the Hertz potentials in Eqs.~\eqref{eq:IngoingPotential}, \eqref{eq:OutgoingPotential}, and \eqref{eq:FackerellIpserPotential} through mode inversion to obtain the Maxwell scalars $\phi_1$ and $\phi_2$.
We perform this calculation in detail in Sec.~\ref{subsec:DerivationVacuum}.
The results are
\begin{subequations}
    \label{eq:SingleModeMaxwellscalars}
    \begin{align}
        \label{eq:SingleModePhi0}
        \phi_0&=e^{-i\omega t+im\phi}\hat{R}_{\omega\ell m}^{(+1)}(r)\hat{S}_{\omega\ell m}^{(+1)}(\theta),\\
        \zeta\phi_1&=e^{-i\omega t+im\phi}\hat{f}_{\omega\ell m}^{\rm FI}(r,\theta),\\
        \zeta^2\phi_2&=\pa{\frac{\hat{D}_{\omega\ell m}}{\hat{\msc{C}}_{\omega\ell m}}}e^{-i\omega t+im\phi}\hat{R}_{\omega\ell m}^{(-1)}(r)\hat{S}_{\omega\ell m}^{(-1)}(\theta).
    \end{align}
\end{subequations}
The function $\hat{f}_{\omega\ell m}^{\rm FI}$ inherits the label $\ell$ from the Teukolsky modes.
The mixed identity~\eqref{eq:MixedTSI} gives two equivalent expressions for this function,
\begin{subequations}
    \label{eq:FIModeFunction}
    \begin{align}
        \hat{f}_{\omega\ell m}^{\rm FI}(r,\theta)&=\pa{\frac{\sqrt{2}}{\hat{\msc{C}}_{\omega\ell m}}}\br{\pa{\msc{D}_0-\frac{1}{\zeta}}\msc{L}_1-\frac{ia\sin{\theta}}{\zeta}\msc{D}_0}\hat{R}_{\omega\ell m}^{(-1)}(r)\hat{S}_{\omega\ell m}^{(+1)}(\theta)\\
        &=-\frac{1}{\sqrt{2}\hat{D}_{\omega\ell m}'}\br{\pa{\msc{D}_0^\dagger-\frac{1}{\zeta}}\msc{L}_1^\dagger-\frac{ia\sin{\theta}}{\zeta}\msc{D}_0^\dagger}\Delta\hat{R}_{\omega\ell m}^{(+1)}(r)\hat{S}_{\omega\ell m}^{(-1)}(\theta).
    \end{align}
\end{subequations}

The normalization of the triplet \eqref{eq:SingleModeMaxwellscalars} corresponds to a unit-amplitude mode of $\phi_0$.
We can set any other overall normalization by rescaling the triplet:
\begin{align}
    \label{eq:Rescaling}
    \pa{\phi_0,\zeta\phi_1,\zeta^2\phi_2}\to\pa{\lambda\phi_0,\lambda\zeta\phi_1,\lambda\zeta^2\phi_2},\qquad\lambda\in\mathbb{C}.
\end{align}
To start from a prescribed radiative mode of $\zeta\phi_1$ or $\zeta^2\phi_2$, choose $\lambda$ in Eq.~\eqref{eq:Rescaling} so that the corresponding member of the triplet~\eqref{eq:SingleModeMaxwellscalars} matches it.

The rescaling~\eqref{eq:Rescaling} also allows us to remove the frequency poles of the triplet.
Dividing $\hat{R}_{\omega\ell m}^{(-1)}$ by $\hat{\msc{C}}_{\omega\ell m}$ introduces the two poles~\eqref{eq:ZerosofRadialConstantsIn} for ingoing modes and cancels the two poles~\eqref{eq:ZerosofRadialConstantsOut} for outgoing modes.
Thus all three members of the triplet generically have simple poles at $\omega=\omega_{mN}^{(+1)\,\rm in/out}$.
Near any such pole, we may choose
\begin{align}
    \label{eq:RescalingPoles}
    \lambda=\omega-\omega_{mN}^{(+1)\,\rm in/out},
\end{align}
so that the rescaled triplet extends analytically to the pole, where it equals the residue of the original triplet.

Thus a single radiative mode of any one Maxwell scalar determines a single mode of each of the other two.
In gravity, by contrast, a single mode of either $\psi_0$ or $\psi_4$ generically corresponds to \textit{two} modes of the other Weyl scalar (see Sec.~2.6 of \cite{Berens2024}).

\subsection{Gauge field reconstruction}
\label{subsec:GaugeFieldReconstruction}

We now reconstruct the real gauge field $A_\mu$ from the mode of $\phi_0$ in Eq.~\eqref{eq:SingleModePhi0}.
In each radiation gauge, the Teukolsky and Fackerell--Ipser channels yield the same potential.

In IRG, eliminating $\Phi_{\rm H}$ from Eq.~\eqref{eq:GFReconstructionIRG} gives
\begin{align}
    \label{eq:GaugeFieldIRG}
    A_\mu^{\rm IRG}=-4\re\br{\frac{e^{-i\omega t+im\phi}}{\hat{\msc{C}}_{\omega\ell m}}\ol{\zeta}\pa{\ol{m}_\mu\msc{D}_0-\frac{l_\mu}{\sqrt{2}\zeta}\msc{L}_1}\frac{1}{\ol\zeta}\hat{R}_{\omega\ell m}^{(-1)}(r)\hat{S}_{\omega\ell m}^{(+1)}(\theta)}.
\end{align}

Eliminating $\Phi_{\rm H}^{\rm FI}$ from Eq.~\eqref{eq:GFReconstructionFIIRG} yields the same result,
\begin{align}
    A_\mu^{\rm FI\text{-}IRG}=A_\mu^{\rm IRG}.
\end{align}

In ORG, eliminating $\Phi_{\rm H}'$ from Eq.~\eqref{eq:GFReconstructionORG} gives
\begin{align}
    \label{eq:GaugeFieldORG}
    A_\mu^{\rm ORG}=-4\re\br{\frac{e^{-i\omega t+im\phi}}{\hat{D}_{\omega\ell m}'}\ol{\zeta}^2\pa{\frac{m_\mu}{2\zeta}\msc{D}_0^\dagger+\frac{n_\mu}{\sqrt{2}\Delta}\msc{L}_1^\dagger}\frac{\Delta}{\ol{\zeta}}\hat{R}_{\omega\ell m}^{(+1)}(r)\hat{S}_{\omega\ell m}^{(-1)}(\theta)}.
\end{align}

Eliminating $\Phi_{\rm H}^{\rm FI}$ from Eq.~\eqref{eq:GFReconstructionFIORG} again yields the same result,
\begin{align}
    A_\mu^{\rm FI\text{-}ORG}=A_\mu^{\rm ORG}.
\end{align}

The differential operators in Eqs.~\eqref{eq:GaugeFieldIRG} and \eqref{eq:GaugeFieldORG} act on the entire product to their right, including the factors $1/\ol{\zeta}$ and $\Delta/\ol{\zeta}$, respectively.

By Eq.~\eqref{eq:ExplicitGaugeTransformationFIfields}, the FI Hertz potential also generates the gauge transformation from IRG to ORG, with $\Lambda=-\epsilon_g\re\Phi_{\rm H}^{\rm FI}$.

The complex expressions inside the brackets in Eqs.~\eqref{eq:GaugeFieldIRG} and \eqref{eq:GaugeFieldORG} generically have the same simple poles as the triplet~\eqref{eq:SingleModeMaxwellscalars}.
To implement the rescaling~\eqref{eq:Rescaling}, multiply each expression by $\lambda$ \emph{before} taking the real part.
At a simple pole, the prescription~\eqref{eq:RescalingPoles} thus amounts to replacing each complex expression by its residue.

\subsection{Consistency checks}
\label{subsec:ConsistencyChecks}

Our derivation uses the GHP reformulation \cite{Geroch1973} of the Newman--Penrose formalism \cite{Newman1962}, which we review for Kerr in Sec.~\ref{subsec:GHPreview}.
The following checks require only standard tensor calculus.

The radiation gauge conditions~\eqref{eq:IRG} and \eqref{eq:ORG} follow immediately from the tetrad inner products~\eqref{eq:Tetrad}.
A more stringent check is to compute $F_{\mu\nu}=\pd_\mu A_\nu-\pd_\nu A_\mu$ directly from Eqs.~\eqref{eq:GaugeFieldIRG} and \eqref{eq:GaugeFieldORG}.
To simplify the result, use Eq.~\eqref{eq:RadialAndAngularEquations} to eliminate second derivatives of the mode functions and Eqs.~\eqref{eq:AngularTSI} and \eqref{eq:RadialTSI} to relate modes of opposite spin weights.
Both potentials yield the same field-strength tensor, which satisfies Maxwell's equations~\eqref{eq:Maxwell} in vacuum.
Projecting this tensor onto the tetrad according to Eq.~\eqref{eq:MaxwellScalars} recovers the triplet~\eqref{eq:SingleModeMaxwellscalars}, including the original mode of $\phi_0$.

One may also check directly that $\phi_0$ and $\zeta^2\phi_2$ satisfy the $s=+1$ and $s=-1$ Teukolsky equations~\eqref{eq:TME}, respectively.
The middle scalar $\zeta\phi_1$ satisfies the Fackerell--Ipser equation~\eqref{eq:FackerellIpser}.
Equivalently, its mode function $\hat{f}_{\omega\ell m}^{\rm FI}$ satisfies Eq.~\eqref{eq:FImodelevel}.

As we show in Sec.~\ref{subsec:Charge}, the reconstructed field carries neither electric nor magnetic charge.
Adding the Coulomb mode~\eqref{eq:CoulombMode} of charge $Q$ shifts $\phi_1$ by $-Q/(8\pi\zeta^2)$ while leaving $\phi_0$ and $\phi_2$ unchanged.
However, as we discuss in Sec.~\ref{subsec:ObstructionsMonopoleMode}, the Coulomb mode cannot be reconstructed globally from an $s=\pm1$ Hertz potential.

Finally, the complex rescaling~\eqref{eq:Rescaling} has a simple physical interpretation.
By Eqs.~\eqref{eq:FaradayTensorScalars} and \eqref{eq:HodgeDual}, multiplying the triplet by $\lambda=\rho e^{i\alpha}$ sends $F\longmapsto\rho\pa{F\cos{\alpha}+\star F\sin{\alpha}}$.
Thus the modulus of $\lambda$ sets the amplitude, while its phase generates an electromagnetic duality rotation.

\section{Statement of results: non-vacuum}
\label{sec:ResultsNonVacuum}

In vacuum, any one of the three reconstruction channels suffices to recover the radiative field.
In the presence of sources, no single channel can accommodate a generic conserved current $J$.
The IRG and ORG channels require $J_l=0$ and $J_n=0$, respectively, and neither can reconstruct the Coulomb mode globally.
The FI channel can reconstruct this mode but imposes its own differential constraints on $J$.

Our main result is the explicit decomposition~\eqref{eq:ThreeChannelDecomposition} of any smooth, conserved current $J$ of compact radial support into three separately conserved pieces, each compatible with one of the reconstruction channels.
At every radius, the FI piece reproduces the enclosed charge of $J$, while the IRG and ORG pieces each contribute zero.
We use the Fackerell--Ipser equation for the FI piece and the separable $s=-1$ and $s=+1$ Teukolsky equations for the IRG and ORG pieces, respectively.
Superposing the three reconstructed gauge fields yields a particular solution of Maxwell's equations sourced by $J$.

In Sec.~\ref{subsec:DefinitionsNonVacuum}, we define the enclosed charge and introduce outgoing and ingoing Kerr coordinates.
We discuss the restrictions on the tetrad components of the current in Sec.~\ref{subsec:ObstructionsTetradComponents} and the obstruction to reconstructing the Coulomb mode in Sec.~\ref{subsec:ObstructionsMonopoleMode}.
We present the current decomposition in Sec.~\ref{subsec:ThreeChannelDecomposition} and apply it in Sec.~\ref{subsec:Example} to a point charge held fixed on the symmetry axis of the black hole.
We defer the derivation to Sec.~\ref{subsec:DerivationNonVacuum}.

\subsection{Preliminary definitions}
\label{subsec:DefinitionsNonVacuum}

On a slice of constant Boyer--Lindquist time $t$, the electric charge carried by $J$ in the region $r_+<r<R$ is
\begin{align}
    q[J](t,R)=\int_{r_+}^R\ed r\int_{S^2}\ed\Omega\,\Sigma J^t,
\end{align}
where $\ed\Omega=\sin{\theta}\ed\theta\,\ed\phi$.
The charge per unit radius is $\pd_R q[J](t,R)$, and the total charge in the exterior is $Q[J]=q[J](t,\infty)$.

For a conserved current of compact radial support in the exterior, no charge crosses the event horizon or escapes to infinity.
Hence $dQ[J]/dt=0$, although $q[J](t,R)$ can vary in time as charge flows across the surface $r=R$.

We also introduce the outgoing Kerr coordinates $(u,r,\theta,\phi_-)$, with
\begin{align}
    \label{eq:OutgoingKerr}
    u=t-r_*,\qquad
    \phi_-=\phi-r_\sharp,
\end{align}
and the ingoing Kerr coordinates $(v,r,\theta,\phi_+)$, with
\begin{align}
    \label{eq:IngoingKerr}
    v=t+r_*,\qquad
    \phi_+=\phi+r_\sharp,
\end{align}
where $r_*$ and $r_\sharp$ are defined in Eqs.~\eqref{eq:TortoiseCoordinate} and \eqref{eq:SharpCoordinate}, respectively.

These coordinates are adapted to the principal null directions of Kerr.
Indeed, by Eqs.~\eqref{eq:KinnersleyTetrad} and~\eqref{eq:CoordinateDerivatives}, $l=\pd_r$ in outgoing coordinates, while $n=-\Delta\pd_r/(2\Sigma)$ in ingoing coordinates.
In Sec.~\ref{subsec:NecessaryAndSufficientConditions}, we use these identities to obtain the IRG and ORG auxiliary sources by radial integration.

\subsection{Compatibility conditions on the current}
\label{subsec:ObstructionsTetradComponents}

\begin{table}[t]
    \centering
    \renewcommand{\arraystretch}{1.6}
    \begin{tabular}{llll}
        \toprule
        Channel
        & Scalar equation
        & Field variable
        & Source term $4\pi\Sigma T$ \\
        \midrule
        IRG
        & $s=-1$ Teukolsky \eqref{eq:TME}
        & $\Psi^{(-1)}=\Phi_{\rm H}$
        & $\displaystyle 2\epsilon_g\Sigma\eta^{\rm IRG}$ \\

        ORG
        & $s=+1$ Teukolsky \eqref{eq:TME}
        & $\Psi^{(+1)}=\Phi_{\rm H}'/\zeta^{2}$
        & $\displaystyle 2\epsilon_g\Sigma\eta^{\rm ORG}/\zeta^2$ \\

        FI
        & Fackerell--Ipser \eqref{eq:FackerellIpser}
        & $\Phi^{\rm FI}=\Phi_{\rm H}^{\rm FI}/\zeta$
        & $\displaystyle 2\epsilon_g\Sigma\eta^{\rm FI}/\zeta$ \\
        \bottomrule
    \end{tabular}
    \caption{Sourced scalar equations for the Hertz potentials.
    The last two columns give the field variable and right-hand side to use in the indicated equation.}
    \label{tab:SourceTermsHertzPotentials}
\end{table}

The reconstruction formulas \eqref{eq:GFReconstructionIRG}, \eqref{eq:GFReconstructionORG}, and \eqref{eq:GFReconstructionFI} remain valid in the presence of sources.
Crucially, unlike the Maxwell scalars, the Hertz potentials $\Phi_{\rm H}$, $\Phi_{\rm H}'$, and $\Phi_{\rm H}^{\rm FI}$ are not directly sourced by the current $J$.
Instead, their sources are auxiliary complex functions $\eta^{\rm IRG}$, $\eta^{\rm ORG}$, and $\eta^{\rm FI}$ that reproduce the physical current $J$ through \cite{Hollands2021,Wardell2025}
\begin{align}
    \label{eq:TdaggerEtaKerr}
    2\re\pa{\mc{T}_{0\mu}^\dagger\eta^{\rm IRG}}=-J_\mu,\qquad
    2\re\pa{\mc{T}_{1\mu}^\dagger\eta^{\rm FI}}=-J_\mu,\qquad
    2\re\pa{\mc{T}_{2\mu}^\dagger\eta^{\rm ORG}}=-J_\mu.
\end{align}
The adjoint projection operators are given in Eq.~\eqref{eq:AdjointProjectionOperators}.
We call $J$ \emph{compatible} with a channel if the corresponding first-order system in Eq.~\eqref{eq:TdaggerEtaKerr} admits a solution for its auxiliary source (see App.~\ref{app:GHPelectrodynamics}).
Every current obtained in this way is automatically conserved, since
\begin{align}
    \label{eq:DivergenceOfMathcalTdagger}
    \nabla^\mu\pa{\mathcal{T}_{I\mu}^\dagger f}=\nabla^\mu\pa{\ol{\mathcal{T}}_{I\mu}^\dagger f}
    =0,\quad\text{for any function }f,
\end{align}
where $I=0,1,2$.

Current conservation alone does not guarantee compatibility, however.
For the IRG and ORG channels, the respective necessary conditions are
\begin{align}
    \label{eq:RadiationGaugeCurrentConstraints}
    l^\mu J_\mu=0,\qquad\text{or}\qquad
    n^\mu J_\mu=0.
\end{align}
These restrictions follow directly from the identities $l^\mu\mc{T}_{0\mu}^\dagger=0$ and $n^\mu\mc{T}_{2\mu}^\dagger=0$; see Eqs.~\eqref{eq:T0dagger} and \eqref{eq:T2dagger}.\footnote{Analogous obstructions arise in gravity for the energy-momentum tensor $T_{\mu\nu}$; see Sec.~IV of \cite{Green2020}.}
In Sec.~\ref{subsec:NecessaryAndSufficientConditions}, we show that the conditions \eqref{eq:RadiationGaugeCurrentConstraints} are in fact not only necessary but also sufficient for the existence of the respective auxiliary source.
Heuristically, these conditions arise because each auxiliary source, being a complex scalar function, has only two real degrees of freedom, whereas a generic conserved current has three.
The existence of the source $\eta^{\rm FI}$ is subject to more complicated differential conditions which we discuss in App.~\ref{app:ExistenceCondition}.

\subsection{The Coulomb mode and the Fackerell--Ipser channel}
\label{subsec:ObstructionsMonopoleMode}

Even when the relevant condition in Eq.~\eqref{eq:RadiationGaugeCurrentConstraints} holds, a further obstruction arises if the current carries a net charge.

Let $J$ be a conserved current supported in $r_1<r<r_2$, with $r_1>r_+$.
As shown in Sec.~\ref{subsec:DefinitionsNonVacuum}, its total charge $Q[J]$ is constant.
For $r>r_2$, the Coulomb field associated with this charge is
\begin{align}
    F^{\rm C}=\frac{1}{2}F_{\mu\nu}^{\rm C}\ed x^\mu\wedge\ed x^\nu
    =\frac{\epsilon_gQ[J]}{8\pi\zeta^2}\pa{n_{[\mu}l_{\nu]}+m_{[\mu}\ol{m}_{\nu]}}\ed x^\mu\wedge\ed x^\nu+\text{c.c.}
\end{align}

Projecting this field onto the null tetrad according to Eq.~\eqref{eq:MaxwellScalars} yields \cite{Fackerell1972}
\begin{align}
    \label{eq:CoulombMode}
    \zeta\phi_1=-\frac{Q[J]}{8\pi\zeta},\qquad
    \phi_0=\phi_2
    =0,
\end{align}
and the gauge field associated with the Coulomb mode is
\begin{align}
    \label{eq:CoulombModeGaugeField}
    A^{\rm C}=-\frac{\epsilon_gQ[J]}{4\pi}\frac{r}{\Sigma}\pa{\ed t-a\sin^2{\theta}\,\ed\phi},\qquad
    F^{\rm C}=\ed A^{\rm C}.
\end{align}

This field solves Maxwell's equations in vacuum and carries the electric flux due to $J$,
\begin{align}
    \int_{S^2}\star F^{\rm C}=\int_{S^2}\star\ed A^{\rm C}
    =\epsilon_gQ[J].
\end{align}

We require the Hertz potentials to be regular on the entire two-sphere and to admit a smooth Schwarzschild limit at fixed nonzero charge $Q[J]$.
Under these assumptions, neither of the $s=\pm1$ channels can reconstruct the Coulomb mode.

To see why, suppose that a stationary, axisymmetric IRG Hertz potential $\Phi_{\rm H}(r,\theta)$ reproduces the Coulomb mode~\eqref{eq:CoulombMode}.\footnote{The symmetry assumptions can be dropped by taking $a=0$ directly.
The angular derivatives in Eqs.~\eqref{eq:IRGPotentialNonVacuum1} and \eqref{eq:ORGPotentialNonVacuum1} then integrate to zero over the sphere for any regular Hertz potential, whereas the Coulomb scalar $\phi_1=-Q[J]/(8\pi r^2)$ has nonzero mean.}
By Eq.~\eqref{eq:IngoingPotential1} and its non-vacuum extension~\eqref{eq:IRGPotentialNonVacuum1},
\begin{align}
    \zeta\phi_1=-\frac{Q[J]}{8\pi\zeta}
    =-\frac{1}{2\sqrt{2}\zeta}\br{\pa{r\pd_r-1}\mc{L}_1\ol{\Phi}_{\rm H}-ia\pa{\cos{\theta}\mc{L}_1+\sin{\theta}}\pd_r\ol{\Phi}_{\rm H}}.
\end{align}
Multiplying by $\zeta\sin{\theta}$ and integrating over $\theta$ from $0$ to $\pi$ yields
\begin{align}
    \frac{Q[J]}{\pi\sqrt{2}}&=\pa{r\pd_r-1}\int_0^\pi\ed\theta\,\sin{\theta}\,\mc{L}_1\ol{\Phi}_{\rm H}-ia\pd_r\int_0^\pi\ed\theta\sin{\theta}\,\pa{\cos{\theta}\,\mc{L}_1+\sin{\theta}}\,\ol{\Phi}_{\rm H}\notag\\
    &=\pa{r\pd_r-1}\int_0^\pi\ed\theta\,\pd_\theta\pa{\sin{\theta}\,\ol{\Phi}_{\rm H}}-2ia\pd_r\int_0^\pi\ed\theta\,\sin^2{\theta}\,\ol{\Phi}_{\rm H}.
\end{align}

Regularity at the poles makes the first term vanish.
The remaining integral is proportional to the $\ell=1$ component of $\ol{\Phi}_{\rm H}$.
At fixed $Q[J]\ne0$, its radial derivative must therefore diverge as $1/a$, precluding a smooth Schwarzschild limit.
The same argument applies to the ORG channel.

Can we evade this obstruction by allowing the Hertz potentials to be singular on the axis?
Consider the pair
\begin{align}
    \Phi_{\rm H,C}=\frac{Q[J]}{2\sqrt{2}\pi}\cot{\theta},\qquad
    \zeta^{-2}\Phi_{\rm H,C}'=-\frac{Q[J]}{\sqrt{2}\pi\Delta(r)}\cot{\theta}.
\end{align}
For $0<\theta<\pi$, these potentials solve the homogeneous $s=\pm1$ Teukolsky equations and reproduce $A^{\rm C}$ up to a gauge transformation,
\begin{subequations}
    \begin{align}
        A^{\rm IRG}=2\re\pa{\mc{S}_{0\mu}^\dagger\Phi_{\rm H,C}}\ed x^\mu
        &=A^{\rm C}+\frac{\epsilon_gQ[J]}{4\pi}\frac{r}{\Delta(r)}\ed r-\frac{\epsilon_gQ[J]}{4\pi}\cot{\theta}\ed\theta,\\
        A^{\rm ORG}=2\re\pa{\mc{S}_{2\mu}^\dagger\Phi_{\rm H,C}'}\ed x^\mu
        &=A^{\rm C}-\frac{\epsilon_gQ[J]}{4\pi}\frac{r}{\Delta(r)}\ed r+\frac{\epsilon_gQ[J]}{4\pi}\cot{\theta}\ed\theta.
    \end{align}
\end{subequations}

On the full sphere, however, the reconstruction operators also generate distributions supported at the poles.
For example, the IRG reconstruction contains the angular derivative
\begin{align}
    \pa{\pd_\theta+\cot{\theta}}\cot{\theta}=-1+2\pi\pa{\delta_N+\delta_S},
\end{align}
where $\delta_N$ and $\delta_S$ are unit Dirac masses at the north and south poles with respect to $\ed\Omega$.
The resulting terms in the gauge fields change the field strength and introduce spurious sources on the axis.
Thus neither potential reconstructs the Coulomb field globally.\footnote{A closely analogous obstruction arises in the context of linearized metric perturbations.
As shown in App.~A of \cite{vandeMeent2017}, axis-singular $s=\pm2$ Hertz potentials cannot reconstruct pure perturbations of the mass and angular momentum of the Kerr black hole because they generically give rise to spurious energy-momentum supported on the symmetry axis.}

\subsubsection{Coulomb reconstruction in the Fackerell--Ipser channel}

For $a\ne0$, the Coulomb scalar $\phi_1$ depends on $\theta$, but its spherical average is nonzero.
By Eq.~\eqref{eq:CoulombMode},
\begin{align}
    \frac{1}{4\pi}\int_{S^2}\phi_1\,\ed\Omega=-\frac{Q[J]}{8\pi\pa{r^2+a^2}}.
\end{align}

The FI channel recovers the full Coulomb field from the radial Hertz potential
\begin{align}
    \label{eq:FIHertzCoulomb}
    \Phi_{\rm H,C}^{\rm FI}=\frac{Q[J]}{4\pi}\br{\log\Delta(r)+\frac{M}{\sqrt{M^2-a^2}}\log\pa{\frac{r-r_+}{r-r_-}}}.
\end{align}
Since $\pd_r\Phi_{\rm H,C}^{\rm FI}=Q[J]r/(2\pi\Delta)$, Eq.~\eqref{eq:AdjointS1Kerr} gives
\begin{align}
    A^{\rm FI\text{-}ORG}=2\re\pa{\mc{S}_{1\mu}^\dagger\Phi_{\rm H,C}^{\rm FI}}\ed x^\mu
    =A^{\rm C}-\frac{\epsilon_gQ[J]}{4\pi}\frac{r}{\Delta(r)}\ed r,\qquad 0\leq\theta\leq\pi.
\end{align}

Remarkably, even in vacuum, the rescaled Hertz potential $\Phi_{\rm H,C}^{\rm FI}/\zeta$ satisfies the \emph{inhomogeneous} Fackerell--Ipser equation with auxiliary source
\begin{align}
    \label{eq:SourceForCoulombMode}
    \eta_{\rm C}^{\rm FI}=\frac{\epsilon_gQ[J]}{4\pi\zeta^2}.
\end{align}
Since $\zeta^2\eta_{\rm C}^{\rm FI}$ is constant, Eq.~\eqref{eq:T1dagger} gives
\begin{align}
    \label{eq:CoulombKernel}
    \mc{T}_{1\mu}^\dagger\eta_{\rm C}^{\rm FI}=0.
\end{align}
Thus the nonzero auxiliary source produces no physical current.

We use the Hertz potential~\eqref{eq:FIHertzCoulomb} only for $r>r_2$, where it is regular on the entire two-sphere.
Although the potential diverges logarithmically at $r=r_+$, the reconstructed gauge field extends smoothly across the future horizon.
Indeed, in ingoing Kerr coordinates~\eqref{eq:IngoingKerr},
\begin{align}
    A^{\rm FI\text{-}ORG}=-\frac{\epsilon_gQ[J]}{4\pi}\frac{r}{\Sigma}\pa{\ed v-a\sin^2{\theta}\,\ed\phi_+}.
\end{align}

\subsection{Three-channel current decomposition}
\label{subsec:ThreeChannelDecomposition}

The preceding two sections showed that the gauge field $A$ sourced by a generic current $J$ cannot be reconstructed by a single Hertz potential.
Nevertheless, our discussion also suggested that each reconstruction channel captures a different sector of the solution: the FI channel is the only channel among the three that can capture the Coulomb mode, while the IRG and ORG channels can reconstruct the field of a current with $J_l=0$ or $J_n=0$, respectively, as long as $q[J](t,r)=0$.

It is therefore natural to ask whether one can decompose a given current $J$ into three separately conserved pieces, each compatible with one of the reconstruction channels, so that by the linearity of Maxwell's equations, the full gauge field $A$ sourced by $J$ may be obtained by superposing the gauge fields sourced by each of the pieces.
If such a decomposition exists, then its components would need to have the following properties: (i) the charge of the FI-compatible piece should be equal to that of $J$ and (ii) the IRG- and ORG-compatible pieces should be neutral and have vanishing $l$- and $n$-components, respectively.

Our strategy consists of two steps.
\begin{enumerate}
    \item First, we construct an auxiliary source $\eta^{\rm FI}$ such that its current $J^{\rm FI}$, given by the middle relation in Eq.~\eqref{eq:TdaggerEtaKerr}, satisfies
    \begin{align}
        q\br{J^{\rm FI}}(t,r)=q[J](t,r).
    \end{align}
    The current $J^{\rm FI}$ is automatically conserved by the identity \eqref{eq:DivergenceOfMathcalTdagger}.

    \item Second, we consider the residual current $J^{\rm rad}=J-J^{\rm FI}$, which is conserved and satisfies
    \begin{align}
        q\br{J^{\rm rad}}(t,r)=0.
    \end{align}
    We emphasize that $J^{\rm FI}$ can itself source radiative modes.
    It remains to split $J^{\rm rad}$ into two pieces $J^{\rm IRG}$ and $J^{\rm ORG}$ satisfying
    \begin{subequations}
        \begin{gather}
            \nabla^\mu J_\mu^{\rm IRG}=\nabla^\mu J_\mu^{\rm ORG}
            =0,\\
            q\br{J^{\rm IRG}}(t,r)=q\br{J^{\rm ORG}}(t,r)
            =0,\qquad
            J_\mu^{\rm IRG} l^\mu=J_\mu^{\rm ORG} n^\mu
            =0.
        \end{gather}
    \end{subequations}
\end{enumerate}
We now present an explicit realization of this decomposition, deferring the details of the derivation to Sec.~\ref{subsec:DerivationNonVacuum}.
Let $J$ be a smooth, conserved current of compact radial support in the exterior of a Kerr black hole.
Then there exist auxiliary sources $\eta^{\rm FI}$, $\eta^{\rm IRG}$, and $\eta^{\rm ORG}$ such that
\begin{subequations}
    \label{eq:ThreeChannelDecomposition}
    \begin{gather}
        J=J^{\rm FI}+J^{\rm IRG}+J^{\rm ORG},\\
        q\br{J^{\rm FI}}(t,r)=q[J](t,r),\qquad
        q\br{J^{\rm IRG}}(t,r)=q\br{J^{\rm ORG}}(t,r)
        =0,
    \end{gather}
\end{subequations}
where
\begin{align}
    J^{\rm FI}=-2\re\pa{\mc{T}_1^\dagger\eta^{\rm FI}},\qquad
    J^{\rm IRG}=-2\re\pa{\mc{T}_0^\dagger\eta^{\rm IRG}},\qquad
    J^{\rm ORG}=-2\re\pa{\mc{T}_2^\dagger\eta^{\rm ORG}}.
\end{align}
The currents $J^{\rm FI}$, $J^{\rm IRG}$, and $J^{\rm ORG}$ are separately conserved by virtue of the identity in Eq.~\eqref{eq:DivergenceOfMathcalTdagger}.
This decomposition relies on two key results that we present in Secs.~\ref{subsec:RadiationGaugeSplitting} and \ref{subsec:ChargeAndPNMExtraction}.

\subsubsection{Radiation gauge splitting}
\label{subsec:RadiationGaugeSplitting}

The obstruction to our radiation gauge splitting is captured by a single function of $t$ and $r$.
For a smooth, conserved current $J$ of compact radial support, we define the ``principal null monopole''
\begin{align}
    \label{eq:PrincipalNullMonopole}
    P^{(0)}[J](t,r)\equiv\frac{1}{2\pi}\int_{S^2}\ed\Omega\,\br{l\pa{\Sigma J_n}-\frac{\Sigma}{\Delta}n\pa{\Delta J_l}}.
\end{align}
If $P^{(0)}[J](t,r)=0$, then $J$ admits the decomposition
\begin{align}
    \label{eq:DualRadiationSplitting}
    J=J^{\rm IRG}+J^{\rm ORG},\qquad
    J_\mu^{\rm IRG} l^\mu=J_\mu^{\rm ORG} n^\mu
    =0,
\end{align}
where
\begin{subequations}
    \label{eq:RadiationGaugeCurrents}
    \begin{align}
        J_\mu^{\rm IRG}&=-\epsilon_g\br{J_nl_\mu-\pa{\frac{J_{\ol m}}{2}+\frac{X}{\zeta}}m_\mu-\pa{\frac{J_{m}}{2}+\frac{\ol{X}}{\ol{\zeta}}}\ol{m}_\mu},\\
        J_\mu^{\rm ORG}&=-\epsilon_g\br{J_ln_\mu-\pa{\frac{J_{\ol m}}{2}-\frac{X}{\zeta}}m_\mu-\pa{\frac{J_m}{2}-\frac{\ol X}{\ol\zeta}}\ol{m}_\mu}
    \end{align}
\end{subequations}
are separately conserved currents of compact radial support for some scalar function $X$ constructed from $J$.
Furthermore, if $q[J](t,r)=0$, then
\begin{align}
    \label{eq:VanishingChargeIRGandORGcurrents}
    q\br{J^{\rm IRG}}(t,r)=q\br{J^{\rm ORG}}(t,r)
    =0.
\end{align}

We outline the three steps of the proof below and defer the details to Sec.~\ref{subsec:ThreeChannelDecomposition_Radiation}.
\begin{enumerate}
    \item First, the terms involving $X$ and its complex conjugate cancel upon addition.
    By completeness of the tetrad~\eqref{eq:MetricDecomposition},
    \begin{align}
        J_\mu^{\rm IRG}+J_\mu^{\rm ORG}=-\epsilon_g\pa{J_nl_\mu+J_ln_\mu-J_{\ol m}m_\mu-J_m\ol{m}_\mu}
        =J_\mu.
    \end{align}
    \item Second, we choose $X$ so that the two currents~\eqref{eq:RadiationGaugeCurrents} are separately conserved and have compact radial support.
    Setting $X=(\pd_\theta-i\csc{\theta}\pd_\phi)\psi$ for some real scalar $\psi$, we impose $\nabla^\mu J_\mu^{\rm IRG}=0$.\footnote{Since $\psi$ has spin weight zero, $X$ has spin weight $-1$, compensating the spin weight $+1$ of $m_\mu$ in Eq.~\eqref{eq:RadiationGaugeCurrents} (see Eq.~\eqref{eq:TetradRotation} in App.~\ref{subsec:GHPelectrodynamics_setup}).}
    Conservation of $J$ then guarantees that of $J^{\rm ORG}$.
    We obtain
    \begin{align}
        \label{eq:SphericalLaplacianEquation}
        \br{a\pd_t\pd_\phi+\frac{1}{\sin{\theta}}\pd_\theta\pa{\sin{\theta}\pd_\theta}+\frac{1}{\sin^2{\theta}}\pd_\phi^2}\psi=\frac{1}{2\sqrt{2}}\br{l(\Sigma J_n)-\frac{\Sigma}{\Delta}n\pa{\Delta J_l}}.
    \end{align}
    Integrating Eq.~\eqref{eq:SphericalLaplacianEquation} over the two-sphere immediately yields the necessary condition $P^{(0)}[J]=0$.
    In Sec.~\ref{subsec:ThreeChannelDecomposition_Radiation}, we show that this condition is also sufficient and that $\psi$ can be chosen to have compact radial support.
    By the results of Sec.~\ref{subsec:NecessaryAndSufficientConditions}, the currents~\eqref{eq:RadiationGaugeCurrents} therefore admit smooth auxiliary sources satisfying
    \begin{align}
        2\re\pa{\mc{T}_{0\mu}^\dagger\eta^{\rm IRG}}=-J_\mu^{\rm IRG},\qquad
        2\re\pa{\mc{T}_{2\mu}^\dagger\eta^{\rm ORG}}=-J_\mu^{\rm ORG}.
    \end{align}

    \item The last step is to show that if $q[J](t,r)=0$, then $q\br{J^{\rm IRG}}(t,r)=q\br{J^{\rm ORG}}(t,r)=0$.
    We carry out this step at the end of Sec.~\ref{subsec:ThreeChannelDecomposition_Radiation}.
\end{enumerate}

Appendix~\ref{app:IdentityPNMandCharge} establishes an identity relating the principal null monopole $P^{(0)}[J]$ to the enclosed charge $q[J]$.
In Schwarzschild, these two quantities vanish simultaneously.
In Kerr, however, a current can have vanishing enclosed charge and a nonzero principal null monopole.
For instance, a stationary azimuthal current $J=f(r)\pd_\phi$ has $q[J]=0$ but $P^{(0)}[J]=\frac{4\epsilon_g a}{3}\pd_r\br{\Delta f(r)}$.

\subsubsection{Charge and principal null monopole extraction}
\label{subsec:ChargeAndPNMExtraction}

Given a smooth, conserved current $J$ of compact radial support, we seek an auxiliary source $\eta^{\rm FI}$ whose associated current
\begin{align}
    \label{eq:CurrentMonopoleCarrier}
    J^{\rm FI}=-2\re\pa{\mc{T}_1^\dagger\eta^{\rm FI}}
\end{align}
has compact radial support and satisfies
\begin{align}
    \label{eq:FIDecomposition}
    q\br{J^{\rm FI}}(t,r)=q[J](t,r),\qquad
    P^{(0)}\br{J^{\rm FI}}(t,r)=P^{(0)}[J](t,r).
\end{align}

One such auxiliary source is
\begin{align}
    \label{eq:MonopoleCarrier}
    \eta^{\rm FI}=\frac{1}{4\pi}\br{\frac{\epsilon_gq[J](t,r)}{\zeta^2}+\frac{i\Sigma\cos{\theta}}{r^2+a^2}w[J](t,r)},
\end{align}
where
\begin{align}
    w[J](t,r)=\frac{3}{\sqrt{2}}\int_{S^2}\ed\Omega\sin{\theta}\im\pa{\ol\zeta J_m}.
\end{align}

We derive Eq.~\eqref{eq:MonopoleCarrier} in Sec.~\ref{subsec:ThreeChannelDecomposition_FI}.
The first term is obtained from the Coulomb source~\eqref{eq:SourceForCoulombMode} by replacing the total charge $Q[J]$ with the enclosed charge $q[J](t,r)$.
The second term preserves this charge while ensuring that $J^{\rm FI}$ also reproduces the principal null monopole of $J$.

Notice that although $J^{\rm FI}$ has compact radial support, its auxiliary source generally does not.
For $r>r_2$, it reduces to the Coulomb source~\eqref{eq:SourceForCoulombMode}, which produces no physical current by Eq.~\eqref{eq:CoulombKernel}.

\subsubsection{Three-channel gauge field reconstruction}

We can now establish the three-channel decomposition~\eqref{eq:ThreeChannelDecomposition}.
Given a smooth, conserved current $J$ of compact radial support, we first construct $J^{\rm FI}$ as in Sec.~\ref{subsec:ChargeAndPNMExtraction}.
By Eq.~\eqref{eq:FIDecomposition}, the residual current $J^{\rm rad}=J-J^{\rm FI}$ has vanishing enclosed charge and principal null monopole.
It therefore admits the splitting~\eqref{eq:DualRadiationSplitting} into two neutral currents $J^{\rm IRG}$ and $J^{\rm ORG}$.

Superposing the three reconstructed gauge fields, we obtain the general solution of Maxwell's equations,
\begin{align}
    \label{eq:FullGaugeField}
    A=2\re\pa{\mc{S}_{0\mu}^\dagger\Phi_{\rm H}+\mc{S}_{1\mu}^\dagger\Phi_{\rm H}^{\rm FI}+\mc{S}_{2\mu}^\dagger\Phi_{\rm H}'}\ed x^\mu+A^{\rm hom}.
\end{align}
Here the scalars $\Phi_{\rm H}$ and $\zeta^{-2}\Phi_{\rm H}'$ solve the $s=-1$ and $s=+1$ Teukolsky equations sourced by $\eta^{\rm IRG}$ and $\eta^{\rm ORG}$, respectively, while $\zeta^{-1}\Phi_{\rm H}^{\rm FI}$ solves the Fackerell--Ipser equation sourced by $\eta^{\rm FI}$, as summarized in Table~\ref{tab:SourceTermsHertzPotentials}.
The homogeneous completion $A^{\rm hom}$ is chosen to satisfy the prescribed initial and boundary conditions.
Its radiative part can be reconstructed using the results of Sec.~\ref{sec:ResultsVacuum}.

\subsection{Example: point charge on the symmetry axis of the black hole}
\label{subsec:Example}

We now illustrate the three-channel decomposition with the example of a distributional source consisting of a point charge $Q$ held fixed on the symmetry axis at $r=r_0>r_+$ and $\theta=0$.

The current density of this configuration is
\begin{align}
    \label{eq:CurrentExample}
    J=\frac{Q}{r_0^2+a^2}\delta(r-r_0)\delta_N\pd_t.
\end{align}
The electric charge enclosed in a sphere of radius $r$ is $q[J](t,r)=Q\,\Theta(r-r_0)$ and the tetrad components of this current are
\begin{align}
    J_l=\frac{2\Sigma}{\Delta}J_n
    =-\frac{\epsilon_gQ}{r_0^2+a^2}\delta(r-r_0)\delta_N,\qquad
    J_m=J_{\ol m}
    =0.
\end{align}
Since neither $J_l$ nor $J_n$ vanishes, neither radiation gauge channel alone suffices.
However, $J_m=0$ implies $w[J]=0$, so the FI auxiliary source~\eqref{eq:MonopoleCarrier} reduces to
\begin{align}
    \label{eq:MonopoleCarrierExample}
    \eta^{\rm FI}=\frac{\epsilon_gQ}{4\pi}\frac{\Theta(r-r_0)}{\zeta^2}.
\end{align}
The current associated with this auxiliary source is
\begin{align}
    J^{\rm FI}=\frac{Q}{4\pi}\frac{\delta(r-r_0)}{\Sigma}\re\pa{\frac{1}{\zeta^2}}\br{\pa{r^2+a^2}\pd_t+a\pd_\phi}.
\end{align}
Remarkably, $J^{\rm FI}$ describes a shell of total charge $Q$ rotating rigidly at radius $r_0$ with angular velocity $\Omega_0=a/(r_0^2+a^2)$.
Its four-velocity is that of a \textit{Carter observer} \cite{Carter1968Tetrad,Znajek1977}.\footnote{The four-velocity of a Carter observer lies in the intersection between the plane spanned by the repeated principal null directions $l$ and $n$ and the plane spanned by the two Killing vectors $\pd_t$ and $\pd_\phi$.}
The radiative current $J^{\rm rad}=J-J^{\rm FI}$ takes the form
\begin{align}
    \label{eq:Jrad}
    J^{\rm rad}=\frac{Q}{2\pi}\frac{\delta(r-r_0)}{\Sigma}\br{\frac{2\pi\delta_N}{r_0^2+a^2}-\frac{1}{2}\re\pa{\frac{1}{\zeta^2}}}\br{\pa{r^2+a^2}\pd_t+a\pd_\phi}.
\end{align}
The charge and principal null monopole of this current vanish:
\begin{align}
    q\br{J^{\rm rad}}(t,r)=0,\qquad
    P^{(0)}\br{J^{\rm rad}}(t,r)=0.
\end{align}
In Sec.~\ref{subsec:ExampleDerivation}, we explicitly split this distributional current into two neutral IRG- and ORG-compatible pieces.
The corresponding auxiliary sources are
\begin{align}
    \label{eq:IRGandORGSourcesExample}
    \zeta\eta^{\rm IRG}=-\frac{\epsilon_gQ}{8\pi\sqrt{2}}\frac{\Delta(r_0)\delta(r-r_0)}{r_0^2+a^2}\frac{r_0^2+a^2\cos{\theta}}{\Sigma(r_0,\theta)}\cot{\frac{\theta}{2}},\qquad
    \frac{\eta^{\rm ORG}}{\zeta}=-\frac{2}{\Delta(r)}\zeta\eta^{\rm IRG}.
\end{align}

Since all three auxiliary sources are stationary and axisymmetric, we can determine the Hertz potentials using the Teukolsky Green's function reviewed in App.~\ref{subsec:GreenTeukolsky} and the Fackerell--Ipser Green's function derived in App.~\ref{subsec:FackerellIpserGreen}.
We defer the calculation to Sec.~\ref{subsec:ExampleDerivation}.
The $s=-1$ Hertz potential is
\begin{align}
    \label{eq:TeukolskyHertzPotentialsExampleIRG}
    \Phi_{\rm H}=-\frac{Q\Delta(r)\Delta(r_0)\sin{\theta}}{8\pi^2\sqrt{2}\pa{r_0^2+a^2}}\int_0^\pi\ed\theta'\sin{\theta'}\,\frac{\Sigma(r_0,\theta')+\pa{r_0^2+a^2}\cos{\theta'}}{\zeta(r_0,\theta')}\int_0^\pi\frac{\ed\alpha\,\sin^2{\alpha}}{\br{\mc{R}(r,\theta,r_0,\theta';\alpha)}^3},
\end{align}
where
\begin{align}
    \mc{R}^2(r,\theta,r',\theta';\alpha)&=(r-M)^2+(r'-M)^2-2(r-M)(r'-M)\cos{\theta}\cos{\theta'}\notag\\
    &\qquad-\pa{M^2-a^2}\pa{\sin^2{\theta}+\sin^2{\theta'}}-2\sqrt{\Delta(r)\Delta(r')}\sin{\theta}\sin{\theta'}\cos{\alpha}.
\end{align}

The $s=+1$ Hertz potential is simply
\begin{align}
    \label{eq:TeukolskyHertzPotentialsExampleORG}
    \zeta^{-2}\Phi_{\rm H}'(r,\theta)&=-\frac{2}{\Delta(r)}\Phi_{\rm H}(r,\theta).
\end{align}

The FI Hertz potential takes the form
\begin{align}
    \label{eq:FackerellIpserPotentialExample}
    \zeta^{-1}\Phi_{\rm H}^{\rm FI}(r,\theta)={}&\frac{Q}{4\pi\zeta}\frac{\Theta(r-r_0)}{M}\br{\frac{\Delta(r_0)}{r_0^2+a^2}\pa{r_*-r_*(r_0)}-(r-r_0)}\notag\\
    &+\frac{Q}{4\pi}\br{\pa{\pd_r-\frac{1}{\zeta}}\pa{\pd_\theta+\cot{\theta}}-\frac{ia\sin{\theta}}{\zeta}\pd_r}\,\mc{I}(r,\theta),
\end{align}
where $r_*$ is the tortoise coordinate defined in Eq.~\eqref{eq:TortoiseCoordinate} and
\begin{align}
    \label{eq:IntegralIAlternativeForm}
    \mc{I}(r,\theta)=\frac{2iar_0}{r_0^2+a^2}\int_0^\pi\frac{\ed\tilde{\theta}\sin^2{\tilde{\theta}}}{r_0-ia\cos{\tilde{\theta}}}\int_{r_0}^\infty\ed\tilde{r}\,(\tilde{r}-r_0)\,G^{(-1)}(r,\theta,\tilde{r},\tilde{\theta}).
\end{align}
Here $G^{(-1)}(r,\theta,\tilde{r},\tilde{\theta})$ is the Green's function of the stationary and axisymmetric $s=-1$ Teukolsky equation, given in Eq.~\eqref{eq:StataxiTMEGreen}.
Despite the factor of $1/M$, the Hertz potential $\Phi_{\rm H}^{\rm FI}$ has a smooth flat-spacetime limit.\footnote{Indeed, as $M\to0$ at fixed $a/M$,
\begin{align*}
    \frac{1}{M}\br{\frac{\Delta(r_0)}{r_0^2+a^2}\pa{r_*-r_*(r_0)}-(r-r_0)}\longrightarrow 2\br{\log\frac{r}{r_0}-\frac{r-r_0}{r_0}}.
\end{align*}}

Combining the three contributions in Eq.~\eqref{eq:FullGaugeField} and dropping pure gauge terms, we obtain the closed-form gauge field
\begin{align}
    \label{eq:ExactGaugeField}
    A=A_t\ed t+A_\phi\ed\phi,
\end{align}
where
\begin{subequations}
    \begin{align}
        A_t=-\frac{\epsilon_gQ}{4\pi\pa{r_0^2+a^2}\Sigma}\bigg[\pa{r_0r+a^2\cos{\theta}}\pa{M+\frac{(r-M)(r_0-M)-\pa{M^2-a^2}\cos{\theta}}{L}}\notag\\
        +\frac{a^2(r-r_0\cos{\theta})\pa{r-M-(r_0-M)\cos{\theta}}}{L}\bigg],
    \end{align}
    and
    \begin{align}
        A_\phi=&-a\sin^2{\theta} A_t\notag\\
        &-\frac{\epsilon_gaQ(1-\cos{\theta})}{4\pi\pa{r_0^2+a^2}}\frac{(1+\cos{\theta})\Delta(r_0)+M\br{L-(r-M)+(r_0-M)\cos{\theta}}}{L},
    \end{align}
\end{subequations}
where
\begin{align}
    \label{eq:LGaugeField}
    L\equiv L(r,r_0,\theta)=\sqrt{\br{r-M-(r_0-M)\cos{\theta}}^2+\Delta(r_0)\sin^2{\theta}}.
\end{align}

This result matches the field found by L\'eaut\'e \cite{Leaute1977} and Linet \cite{Linet1979} for the choice $\epsilon_g=-1$.\footnote{We correct a small typo in Linet's Eq.~(33): the prefactor of his $A_l$ should contain $1/(r_0^2+a^2)$ rather than $1/(r^2+a^2)$.}

Following \cite{Leaute1977}, we expand the solution at large $r$.
Through order $r^{-2}$ we find
\begin{align}
    A={}&-\frac{\epsilon_gQ}{4\pi}\br{\frac{1}{r}+\frac{r_0\Delta(r_0)}{r_0^2+a^2}\frac{\cos{\theta}}{r^2}}\ed t\notag\\
    &+\frac{\epsilon_gaQ}{4\pi}\br{\pa{1-\frac{\Delta(r_0)}{r_0^2+a^2}}\frac{\sin^2{\theta}}{r}-\frac{3M\Delta(r_0)}{2\pa{r_0^2+a^2}}(1-\cos{\theta})\frac{\sin^2{\theta}}{r^2}}\ed\phi+\mathcal{O}\pa{r^{-3}}.
\end{align}
The time component $A_t$ contains the expected monopole term with total charge $Q$.
We also see electric and magnetic dipole terms with moments
\begin{align}
    p=\frac{Qr_0\Delta(r_0)}{r_0^2+a^2},\qquad
    \mu=aQ\pa{1-\frac{\Delta(r_0)}{r_0^2+a^2}}.
\end{align}
Interestingly, the two dipole moments obey the simple relation $\mu=a(Q-p/r_0)$.
As the charge approaches the horizon, its electric dipole moment vanishes, while its magnetic dipole moment approaches the Kerr--Newman value $aQ$.
The subleading $\mc{O}(r^{-2})$ term in $A_\phi$ contains both a magnetic-quadrupole contribution proportional to $\cos{\theta}\sin^2{\theta}$ and a curvature-induced subleading $\ell=1$ contribution proportional to $\sin^2{\theta}$.

More generally, as $r_0\to r_+$, the exact gauge field~\eqref{eq:ExactGaugeField} reduces to the Kerr--Newman field~\eqref{eq:CoulombModeGaugeField} of charge $Q$ throughout the exterior $r>r_+$.
This provides a simple test-field realization of the no-hair theorem.
The exterior electromagnetic field loses all information about the particle's location, and its surviving multipoles are determined entirely by $Q$ and $a$.

Projecting $F=\ed A$ onto the Kinnersley tetrad gives the same Maxwell scalars as combining the three Hertz-potential contributions in Eqs.~\eqref{eq:IRGPotentialNonVacuum}--\eqref{eq:FackerellIpserPotentialNonVacuum}.
We find
\begin{subequations}
    \begin{align}
        \phi_0&=\frac{Q\Delta(r_0)\sin{\theta}}{4\pi\sqrt{2}(r_0+ia)}\frac{1}{L^3},\qquad
        \zeta^2\phi_2=-\frac{\Delta(r)}{2}\phi_0,
    \end{align}
    and
    \begin{align}
        \zeta\phi_1=&-\frac{Q}{8\pi(r_0+ia)\zeta}\bigg[M+\frac{(r-M)(r_0-M)-\pa{M^2-a^2}\cos{\theta}}{L}\notag\\
        &+\frac{ia[r-M-(r_0-M)\cos{\theta}]}{L}-\frac{\zeta\Delta(r_0)[r_0-M-(r-M)\cos{\theta}]}{L^3}\bigg].
    \end{align}
\end{subequations}
The result for $\phi_0$ is consistent with that of Linet \cite{Linet1979} and corrects a missing factor of $\sin{\theta}$ in his Eq.~(31).
The results for $\phi_1$ and $\phi_2$ coincide with those of Misra \cite{Misra1977} up to an overall sign.\footnote{Even with the common signature $\epsilon_g=-1$, Maxwell's equations in \cite{Misra1977} have the opposite sign to our Eq.~\eqref{eq:Maxwell}, and thus the field-strength tensors and Maxwell scalars differ by a sign.}

\section{Derivation of results}
\label{sec:Derivation}

In this section, we derive in detail the results presented in the preceding sections.
We begin in Sec.~\ref{subsec:GHPreview} by recalling key results from the GHP formalism, specialized to the Kerr geometry and applicable in both vacuum and non-vacuum configurations.
A more detailed review of the GHP formalism is provided in App.~\ref{app:GHPelectrodynamics}.
In Sec.~\ref{subsec:DerivationVacuum}, we explicitly invert the Hertz relations for the single-mode Maxwell scalars of Sec.~\ref{subsec:MaxwellRelations}.
Substituting the resulting Hertz potentials into the reconstruction formulas yields the gauge fields of Sec.~\ref{subsec:GaugeFieldReconstruction}.
Finally, in Sec.~\ref{subsec:DerivationNonVacuum}, we derive the three-channel current decomposition presented in Sec.~\ref{sec:ResultsNonVacuum}, and we also complete the derivation of the point-charge example of Sec.~\ref{subsec:Example}.

\subsection{Review of results from the GHP formalism}
\label{subsec:GHPreview}

We begin by quoting key results from our review of the GHP formalism given in App.~\ref{app:GHPelectrodynamics}.
The general expressions presented in that appendix apply to any Ricci-flat, non-accelerating Petrov type D spacetime.
Their specialization to Kerr is given in App.~\ref{subsec:GHPelectrodynamics_Kerr}.
The reconstruction operators, which enter the formulas \eqref{eq:GFReconstructionIRG}, \eqref{eq:GFReconstructionORG}, and \eqref{eq:GFReconstructionFI}, take the following forms in Kerr:
\begin{subequations}
    \label{eq:SdaggerKerr}
    \begin{align}
        \label{eq:AdjointS0Kerr}
        \mc{S}_{0\mu}^\dagger\Phi_{\rm H}&=\frac{1}{2}\br{m_\mu\pa{l-\frac{1}{\zeta}}-l_\mu\frac{1}{\sqrt{2}\,\ol{\zeta}}\pa{\ol{\mc{L}}_1-\frac{ia\sin{\theta}}{\zeta}}}\Phi_{\rm H},\\
        \label{eq:AdjointS1Kerr}
        \mc{S}_{1\mu}^\dagger\Phi_{\rm H}^{\rm FI}&=\frac{1}{2}\pa{n_\mu l_\nu-\ol{m}_\mu m_\nu}\nabla^\nu\Phi_{\rm H}^{\rm FI},\\
        \label{eq:AdjointS1PrimeKerr}
        \mc{S}_{1\mu}'^\dagger\Phi_{\rm H}^{\rm FI}&=\frac{1}{2}\pa{l_\mu n_\nu-m_\mu\ol{m}_\nu}\nabla^\nu\Phi_{\rm H}^{\rm FI},\\
        \label{eq:AdjointS2Kerr}
        \mc{S}_{2\mu}^\dagger\Phi_{\rm H}'&=\frac{1}{2}\zeta\br{-\ol{m}_\mu\frac{1}{\ol{\zeta}}\pa{\frac{\Sigma}{\Delta}n+\frac{1}{2\zeta}}+n_\mu\frac{1}{\sqrt{2}\Delta}\pa{\mc{L}_1-\frac{ia\sin{\theta}}{\zeta}}}\frac{\Delta\Phi_{\rm H}'}{\zeta^2}.
    \end{align}
\end{subequations}
The decoupling operators quoted in Eqs.~\eqref{eq:TMESources} and \eqref{eq:FISource} are
\begin{subequations}
    \label{eq:DecouplingS}
    \begin{align}
        \label{eq:DecouplingS0}
        \mc{S}_0J&=\frac{1}{2\zeta^2}\pa{l^\mu m^\nu-l^\nu m^\mu}\nabla_\nu\pa{\zeta^2J_\mu},\\
        \label{eq:DecouplingS1}
        \mc{S}_1J&=\frac{1}{2\Sigma}\br{\frac{1}{\sqrt{2}}\ol{\mathcal{L}}_1\pa{\zeta J_{\ol{m}}}-l\pa{\Sigma J_n}},\\
        \mc{S}_1'J&=\frac{1}{2\Sigma}\br{\frac{1}{\sqrt{2}}\mc{L}_1\pa{\ol\zeta J_m}-\frac{\Sigma}{\Delta}n\pa{\Delta J_l}},\\
        \label{eq:DecouplingS2}
        \mc{S}_2J&=\frac{1}{2\zeta^2}\pa{\ol{m}^\mu n^\nu-\ol{m}^\nu n^\mu}\nabla_\nu\pa{\zeta^2J_\mu}.
    \end{align}
\end{subequations}
The reconstruction operators are the formal adjoints of the decoupling operators in the sense of Eq.~\eqref{eq:Adjoint}.

The adjoint projection operators quoted in Eq.~\eqref{eq:TdaggerEtaKerr} are
\begin{subequations}
    \label{eq:AdjointProjectionOperators}
    \begin{align}
        \label{eq:T0dagger}
        \mc{T}_{0\mu}^\dagger\eta^{\rm IRG}&=\frac{\epsilon_g}{\zeta}\pa{\frac{l_\mu}{\sqrt{2}\,\ol{\zeta}}\ol{\mc{L}}_1-m_\mu l}\pa{\zeta\eta^{\rm IRG}},\\
        \label{eq:T1dagger}
        \mc{T}_{1\mu}^\dagger\eta^{\rm FI}&=\frac{\epsilon_g}{2\zeta^2}\pa{l_\mu n^\nu-n_\mu l^\nu-m_\mu\ol{m}^\nu+\ol{m}_\mu m^\nu}\pd_\nu\pa{\zeta^2\eta^{\rm FI}},\\
        \label{eq:T2dagger}
        \mc{T}_{2\mu}^\dagger\eta^{\rm ORG}&=\epsilon_g\frac{\zeta}{\Delta}\pa{-\frac{n_\mu}{\sqrt{2}\zeta}\mc{L}_1+\ol{m}_\mu n}\pa{\frac{\Delta\eta^{\rm ORG}}{\zeta}}.
    \end{align}
\end{subequations}
They satisfy Eq.~\eqref{eq:DivergenceOfMathcalTdagger} identically and are the formal adjoints of the projection operators
\begin{subequations}
    \label{eq:ProjectionOperatorsAtoPhiKerr}
    \begin{align}
        \mc{T}_0A&=\epsilon_g\br{\pa{l+\frac{1}{\ol\zeta}}A_{m}-mA_l},\\
        \mc{T}_1A&=\frac{\epsilon_g}{2}\bigg[
        \begin{aligned}[t]
            \bigg(l&-\frac{1}{\zeta}+\frac{1}{\ol\zeta}\bigg)A_n-\pa{\frac{\Sigma}{\Delta}n+\frac{1}{2\zeta}-\frac{1}{2\ol\zeta}}\frac{\Delta}{\Sigma}A_l\\
            &+\frac{1}{\sqrt{2}\zeta}\pa{\mc{L}_1-ia\sin{\theta}\pa{\frac{2}{\zeta}+\frac{1}{\ol\zeta}}}A_m-\frac{1}{\sqrt{2}\,\ol\zeta}\pa{\ol{\mc{L}}_1-\frac{ia\sin{\theta}}{\zeta}}A_{\ol m}\bigg],
        \end{aligned}\\
        \mc{T}_2A&=\epsilon_g\br{-\pa{n-\frac{\Delta}{2\zeta\Sigma}}A_{\ol m}+\pa{\ol{m}+\frac{ia\sin{\theta}}{\sqrt{2}\zeta}\pa{\frac{1}{\zeta}-\frac{1}{\ol\zeta}}}A_n},
    \end{align}
\end{subequations}
in terms of which the Maxwell scalars \eqref{eq:MaxwellScalars} can be written as
\begin{align}
    \label{eq:MaxwellScalarsAsProjectionsofAKerr}
    \phi_0=-\mc{T}_0A,\qquad
    \phi_1=-\mc{T}_1A,\qquad
    \phi_2=-\mc{T}_2A.
\end{align}

Each reconstructed field generates a triplet of Maxwell scalars $(\phi_0,\phi_1,\phi_2)$ that consistently solves Maxwell's equations \eqref{eq:NonVacuumMaxwell} for the physical current $J^\mu$, provided that the current is compatible with the respective reconstruction channel.
The triplet associated with $A^{\rm IRG}$ is
\begin{subequations}
    \label{eq:IRGPotentialNonVacuum}
    \begin{align}
        \phi_0&=-\frac{1}{2}l^2\ol{\Phi}_{\rm H},\\
        \label{eq:IRGPotentialNonVacuum1}
        \zeta\phi_1&=-\frac{1}{2\sqrt{2}}\br{\pa{l-\frac{1}{\zeta}}\mc{L}_1-\frac{ia\sin{\theta}}{\zeta}l}\ol{\Phi}_{\rm H},\\
        \zeta^2\phi_2&=-\frac{1}{2}\pa{\frac{1}{2}\mc{L}_{0}\mc{L}_1\ol{\Phi}_{\rm H}-\epsilon_g\zeta^2\eta^{\rm IRG}}.
    \end{align}
\end{subequations}
The triplet associated with $A^{\rm ORG}$ takes the form
\begin{subequations}
    \label{eq:ORGPotentialNonVacuum}
    \begin{align}
        \phi_0&=-\frac{1}{2}\pa{\frac{1}{2}\ol{\mc{L}}_0\ol{\mc{L}}_1\frac{\ol{\Phi}_{\rm H}'}{\ol{\zeta}^2}-\epsilon_g\eta^{\rm ORG}},\\
        \label{eq:ORGPotentialNonVacuum1}
        \zeta\phi_1&=-\frac{1}{2\sqrt{2}}\frac{\zeta\Sigma}{\Delta}\pa{n\frac{1}{\zeta}\ol{\mc{L}}_1-\frac{ia\sin{\theta}}{\zeta^2}n}\frac{\Delta\ol{\Phi}_{\rm H}'}{\ol{\zeta}^2},\\
        \zeta^2\phi_2&=-\frac{1}{2}\Delta\pa{\frac{\Sigma}{\Delta}n}^2\Delta\frac{\ol{\Phi}_{\rm H}'}{\ol\zeta^2}.
    \end{align}
\end{subequations}
Finally, the scalars of either $A^{\rm FI\text{-}IRG}$ or $A^{\rm FI\text{-}ORG}$ take the form
\begin{subequations}
    \label{eq:FackerellIpserPotentialNonVacuum}
    \begin{align}
        \phi_0&=-\frac{1}{2\sqrt{2}}\frac{1}{\ol{\zeta}}\ol{\mc{L}}_0l\ol{\Phi}_{\rm H}^{\rm FI},\\
        \zeta\phi_1&=-\frac{1}{4}\zeta\left\{\epsilon_g\eta^{\rm FI}+\br{\pa{\frac{\Sigma}{\Delta}n+\frac{ia\cos{\theta}}{\Sigma}}\frac{\Delta}{\Sigma}l+\frac{1}{2\Sigma}\pa{\ol{\mc{L}}_1-\frac{2ia\sin{\theta}}{\zeta}}\mc{L}_0}\ol{\Phi}_{\rm H}^{\rm FI}\right\},\\
        \zeta^2\phi_2&=-\frac{1}{2\sqrt{2}}\frac{\Delta}{\ol\zeta}\mc{L}_0\pa{\frac{\Sigma}{\Delta}n\ol{\Phi}_{\rm H}^{\rm FI}}.
    \end{align}
\end{subequations}
Setting $\eta^{\rm IRG}=\eta^{\rm ORG}=\eta^{\rm FI}=0$ recovers Eqs.~\eqref{eq:IngoingPotential}, \eqref{eq:OutgoingPotential}, and \eqref{eq:FackerellIpserPotential}.
Even in vacuum, however, $\eta^{\rm FI}$ can be nonzero [see Eqs.~\eqref{eq:SourceForCoulombMode} and \eqref{eq:CoulombKernel}].

\subsection{Derivation of results: vacuum}
\label{subsec:DerivationVacuum}

In this section, we derive the Hertz potentials $\Phi_{\rm H}$, $\Phi_{\rm H}^{\rm FI}$, and $\Phi_{\rm H}'$ associated with the single mode of $\phi_0$ given in Eq.~\eqref{eq:SingleModePhi0}.
This requires inverting the relations \eqref{eq:IngoingPotential}, \eqref{eq:OutgoingPotential}, and \eqref{eq:FackerellIpserPotential}, which involve the complex conjugates of the Hertz potentials.
We initially perform this calculation away from the simple poles \eqref{eq:Poles} of the hatted radial modes.
As discussed in Sec.~\ref{subsec:MaxwellRelations}, the complete triplet may be rescaled according to Eqs.~\eqref{eq:Rescaling} and \eqref{eq:RescalingPoles}, rendering such poles removable.
We also prove that the electric and magnetic charges of the reconstructed field vanish.

\subsubsection{Mode inversion}

To exploit the symmetry properties \eqref{eq:AngularSymmetries} and \eqref{eq:RadialSymmetries} of the angular and radial modes, we consider a single mode of each Hertz potential with quantum numbers $(-\ol\omega,\ell,-m)$,
\begin{subequations}
    \label{eq:SingleModeHertzPotentials}
    \begin{align}
        \Phi_{\rm H}&=\mc{H}^{\rm IRG}e^{i\ol{\omega}t-im\phi}\hat{R}_{-\ol{\omega},\ell,-m}^{(-1)}(r)\hat{S}_{-\ol{\omega},\ell,-m}^{(-1)}(\theta),\\
        \zeta^{-2}\Phi_{\rm H}'&=\mc{H}^{\rm ORG}e^{i\ol{\omega}t-im\phi}\hat{R}_{-\ol{\omega},\ell,-m}^{(+1)}(r)\hat{S}_{-\ol{\omega},\ell,-m}^{(+1)}(\theta),\\
        \zeta^{-1}\Phi_{\rm H}^{\rm FI}&=\mc{H}^{\rm FI}e^{i\ol{\omega}t-im\phi}\hat{f}_{-\ol{\omega},\ell,-m}^{\rm FI}(r,\theta).
    \end{align}
\end{subequations}
Here the quantities $\mc{H}^{\rm IRG}$, $\mc{H}^{\rm ORG}$, and $\mc{H}^{\rm FI}$ are undetermined constants, and
\begin{align}
    \hat{f}_{-\ol\omega,\ell,-m}^{\rm FI}(r,\theta)&=\pa{\frac{\sqrt{2}}{\hat{\msc{C}}_{-\ol{\omega},\ell,-m}}}\br{\pa{\ol{\msc{D}}_0-\frac{1}{\zeta}}\ol{\msc{L}}_1^\dagger-\frac{ia\sin{\theta}}{\zeta}\ol{\msc{D}}_0}\hat{R}_{-\ol{\omega},\ell,-m}^{(-1)}(r)\hat{S}_{-\ol{\omega},\ell,-m}^{(+1)}(\theta)\\
    &=-\frac{1}{\sqrt{2}\hat{D}_{-\ol{\omega},\ell,-m}'}\br{\pa{\ol{\msc{D}}_0^\dagger-\frac{1}{\zeta}}\ol{\msc{L}}_1-\frac{ia\sin{\theta}}{\zeta}\ol{\msc{D}}_0^\dagger}\Delta\hat{R}_{-\ol{\omega},\ell,-m}^{(+1)}(r)\hat{S}_{-\ol{\omega},\ell,-m}^{(-1)}(\theta),\notag
\end{align}
which follows from Eq.~\eqref{eq:FIModeFunction} by sending $(\omega,m)\to(-\ol{\omega},-m)$.
Under this map, $(\msc{D}_n,\msc{L}_n)\to\pa{\ol{\msc{D}}_n,\ol{\msc{L}}_n^\dagger}$ by Eqs.~\eqref{eq:Dn} and \eqref{eq:Ln}.
The ans\"atze~\eqref{eq:SingleModeHertzPotentials} solve their respective equations: $\Phi_{\rm H}$ solves the $s=-1$ Teukolsky master equation~\eqref{eq:TME}; $\zeta^{-2}\Phi_{\rm H}'$ solves the $s=+1$ Teukolsky master equation; and $\zeta^{-1}\Phi_{\rm H}^{\rm FI}$ solves the Fackerell--Ipser equation~\eqref{eq:FackerellIpserEquationBox}.

To determine the unknown constants $\mc{H}^{\rm IRG}$, $\mc{H}^{\rm ORG}$, and $\mc{H}^{\rm FI}$, we compute $\phi_0$ for each of the Hertz potentials given in Eq.~\eqref{eq:SingleModeHertzPotentials} using Eqs.~\eqref{eq:IngoingPotential0}, \eqref{eq:OutgoingPotential0}, and \eqref{eq:FackerellIpserPotential0}.
Then, we equate the result to the single mode \eqref{eq:SingleModePhi0}.
This calculation requires the use of the Teukolsky--Starobinsky identities \eqref{eq:AngularTSI}, \eqref{eq:RadialTSI}, and \eqref{eq:MixedTSI}, and the properties of the angular and radial modes under complex conjugation, given in Eqs.~\eqref{eq:AngularSymmetries} and \eqref{eq:RadialSymmetries}.
For the ingoing potential, we have
\begin{subequations}
    \begin{align}
        \phi_0=\pa{-\frac{1}{4}\ol{\mc{H}}^{\rm IRG}\hat{\msc{C}}_{\omega\ell m}}e^{-i\omega t+im\phi}\hat{R}_{\omega\ell m}^{(+1)}(r)\hat{S}_{\omega\ell m}^{(+1)}(\theta),
    \end{align}
    while for the outgoing potential,
    \begin{align}
        \phi_0=\pa{-\frac{1}{4}\ol{\mc{H}}^{\rm ORG}\hat{D}_{\omega\ell m}'}e^{-i\omega t+im\phi}\hat{R}_{\omega\ell m}^{(+1)}(r)\hat{S}_{\omega\ell m}^{(+1)}(\theta),
    \end{align}
    and lastly, for the FI potential,
    \begin{align}
        \phi_0=\pa{-\frac{1}{4}\ol{\mc{H}}^{\rm FI}\hat{D}_{\omega\ell m}'}e^{-i\omega t+im\phi}\hat{R}_{\omega\ell m}^{(+1)}(r)\hat{S}_{\omega\ell m}^{(+1)}(\theta).
    \end{align}
\end{subequations}
Setting these three expressions equal to the single mode \eqref{eq:SingleModePhi0} determines the coefficients $\mc{H}^{\rm IRG}$, $\mc{H}^{\rm ORG}$, and $\mc{H}^{\rm FI}$.
These take the form
\begin{align}
    \mc{H}^{\rm IRG}=-\frac{4}{\hat{\msc{C}}_{-\ol{\omega},\ell,-m}},\qquad
    \mc{H}^{\rm ORG}=\mc{H}^{\rm FI}
    =-\frac{4}{\hat{D}_{-\ol{\omega},\ell,-m}}.
\end{align}

With the constants $\mc{H}^{\rm IRG}$, $\mc{H}^{\rm ORG}$, and $\mc{H}^{\rm FI}$ fixed, we may now reconstruct the gauge field in IRG using either of the formulas \eqref{eq:GFReconstructionIRG} or \eqref{eq:GFReconstructionFIIRG}, which employ the Hertz potentials $\Phi_{\rm H}$ and $\Phi_{\rm H}^{\rm FI}$, respectively.
Either of these formulas gives the same result, namely Eq.~\eqref{eq:GaugeFieldIRG}.
We may also reconstruct the gauge field in ORG using either of the formulas \eqref{eq:GFReconstructionORG} or \eqref{eq:GFReconstructionFIORG}, which employ the Hertz potentials $\Phi_{\rm H}'$ and $\Phi_{\rm H}^{\rm FI}$, respectively.
Either of these formulas gives the same result, namely Eq.~\eqref{eq:GaugeFieldORG}.

Having thus reconstructed the gauge field in IRG and ORG from a single mode of $\phi_0$, we may also compute the remaining Maxwell scalars $\phi_1$ and $\phi_2$.
This can be done in three different but equivalent ways: (i) one may compute the field-strength tensor $F_{\mu\nu}$ from either $A^{\rm IRG}$ or $A^{\rm ORG}$ and project it onto the tetrad according to Eq.~\eqref{eq:MaxwellScalars}, (ii) one may use the relations between the scalars and the Hertz potentials, namely Eqs.~\eqref{eq:IngoingPotential}, \eqref{eq:OutgoingPotential}, or \eqref{eq:FackerellIpserPotential}, or (iii) one may use the projection operators~\eqref{eq:ProjectionOperatorsAtoPhiKerr} and Eq.~\eqref{eq:MaxwellScalarsAsProjectionsofAKerr}.
Both $A_\mu^{\rm IRG}$ and $A_\mu^{\rm ORG}$ reproduce the scalars $\phi_1$ and $\phi_2$ of the triplet~\eqref{eq:SingleModeMaxwellscalars} as expected.

\subsubsection{Charges of the reconstructed field}
\label{subsec:Charge}

We now verify that the field-strength tensor $F_{\mu\nu}$ obtained from the gauge fields $A_\mu^{\rm IRG}$ or $A_\mu^{\rm ORG}$ has vanishing electric and magnetic charge.
Let $S$ denote a two-sphere of Boyer--Lindquist radius $r$.
The electric and magnetic charges enclosed by $S$ can be written as
\begin{align}
    \label{eq:Charges}
    Q_{\rm E}+iQ_{\rm B}&=\epsilon_g\int_S(\star F+iF),
\end{align}
where $\star F=\frac{1}{2}(\star F)_{\mu\nu}\ed x^\mu\wedge\ed x^\nu$ denotes the Hodge dual of $F$, with
\begin{align}
    \label{eq:HodgeDual}
    (\star F)_{\mu\nu}=-2i\epsilon_g\br{\phi_0\ol{m}_{[\mu}n_{\nu]}+\phi_1\pa{n_{[\mu}l_{\nu]}+m_{[\mu}\ol{m}_{\nu]}}+\phi_2l_{[\mu}m_{\nu]}}+\text{c.c.}
\end{align}
More explicitly, the integral \eqref{eq:Charges} can be written as
    \begin{align}
        Q_{\rm E}+iQ_{\rm B}&=\epsilon_g\int_0^{2\pi}\ed\phi\int_0^\pi\ed\theta\,\pa{\star F+iF}_{\theta\phi}\notag\\
        &=-2\int_0^{2\pi}\ed\phi\int_0^\pi\ed\theta\frac{\sin{\theta}}{\zeta}\br{\pa{r^2+a^2}(\zeta\phi_1)+\frac{ia\sin{\theta}}{\sqrt{2}}\pa{\frac{\Delta}{2}\phi_0-\zeta^2\phi_2}}.
    \end{align}
Now, substituting the triplet \eqref{eq:SingleModeMaxwellscalars}, we see that the integral over $\phi$ eliminates all the $m\neq0$ modes.
By combining the radial and angular ODEs \eqref{eq:RadialAndAngularEquations} and the Teukolsky--Starobinsky identities \eqref{eq:AngularTSI} and \eqref{eq:RadialTSI}, one may show that the remaining $m=0$ modes combine into a total derivative with respect to $\theta$:
\begin{align}
    Q_{\rm E}+iQ_{\rm B}&=\frac{4\pi\sqrt{2}e^{-i\omega t}}{\hat{\msc{C}}_{\omega\ell0}}\int_0^\pi\ed\theta\pd_\theta\br{\sin{\theta}\pa{1-\frac{r^2+a^2}{\zeta}\msc{D}_0}+\frac{ia\sin^2{\theta}}{\zeta}\msc{L}_1}\hat{R}_{\omega\ell0}^{(-1)}(r)\hat{S}_{\omega\ell0}^{(+1)}(\theta).
\end{align}
The angular modes $\hat{S}_{\omega\ell0}^{(+1)}(\theta)$ and their derivatives $\msc{L}_1\hat{S}_{\omega\ell0}^{(+1)}(\theta)$ are regular at both poles and thus the above integral vanishes, yielding $Q_{\rm E}=Q_{\rm B}=0$.\footnote{This result is analogous to that of Van de Meent in \cite{vandeMeent2017}, where he proved that the mass and angular momentum of linearized metric perturbations obtained from single-mode $s=\pm2$ Hertz potentials vanish.}

\subsection{Derivation of results: non-vacuum reconstruction}
\label{subsec:DerivationNonVacuum}

Here we derive the results of Sec.~\ref{sec:ResultsNonVacuum}.
We begin in Sec.~\ref{subsec:NecessaryAndSufficientConditions} by establishing necessary and sufficient conditions for the existence of auxiliary sources for the IRG and ORG reconstruction channels.
Then, in Secs.~\ref{subsec:ThreeChannelDecomposition_Radiation} and \ref{subsec:ThreeChannelDecomposition_FI}, we prove the two results in Secs.~\ref{subsec:RadiationGaugeSplitting} and \ref{subsec:ChargeAndPNMExtraction} leading to the three-channel decomposition \eqref{eq:ThreeChannelDecomposition}.
Finally, in Sec.~\ref{subsec:ExampleDerivation}, we complete the derivation of the point-charge example presented in Sec.~\ref{subsec:Example}.

\subsubsection{Necessary and sufficient conditions for the existence of auxiliary sources}
\label{subsec:NecessaryAndSufficientConditions}

In Sec.~\ref{subsec:ObstructionsTetradComponents}, we claimed that the conditions \eqref{eq:RadiationGaugeCurrentConstraints} are necessary and sufficient for the existence of the auxiliary sources $\eta^{\rm IRG}$ and $\eta^{\rm ORG}$, respectively.
This section provides the proof of this claim and also derives the explicit forms of the sources $\eta^{\rm IRG}$ and $\eta^{\rm ORG}$ in terms of outgoing and ingoing Kerr coordinates, respectively.

Let $J$ be a smooth, conserved current density of compact radial support.
Then:
\begin{enumerate}
    \begin{subequations}
        \label{eq:TdaggerTheorem}
        \item A smooth source $\eta^{\rm IRG}$ satisfying
        \begin{align}
            \label{eq:TdaggerIRG}
            2\re\pa{\mc{T}_{0\mu}^\dagger\eta^{\rm IRG}}=-J_\mu
        \end{align}
        exists if and only if $J_l=0$.
        \item A smooth source $\eta^{\rm ORG}$ satisfying
        \begin{align}
            \label{eq:TdaggerORG}
            2\re\pa{\mc{T}_{2\mu}^\dagger\eta^{\rm ORG}}=-J_\mu
        \end{align}
        exists if and only if $J_n=0$.
    \end{subequations}
\end{enumerate}

The necessity of $J_l=0$ and $J_n=0$ follows by contracting Eqs.~\eqref{eq:TdaggerIRG} and \eqref{eq:TdaggerORG} with $l^\mu$ and $n^\mu$, respectively.
We now prove sufficiency by explicitly solving Eq.~\eqref{eq:TdaggerTheorem}.
For the IRG channel, projecting Eq.~\eqref{eq:TdaggerIRG} onto the tetrad yields
\begin{subequations}
    \begin{align}
        J_l&=0,\\
        \label{eq:JnIRG}
        J_n&=\frac{1}{\sqrt{2}\Sigma}\br{\ol{\mc{L}}_1\pa{\zeta\eta^{\rm IRG}}+\mc{L}_1\pa{\ol{\zeta}\,\ol{\eta}^{\rm IRG}}},\\
        \label{eq:JmIRG}
        J_{m}&=\frac{1}{\ol\zeta}l\pa{\ol{\zeta}\,\ol{\eta}^{\rm IRG}},\\
        \label{eq:JmbarIRG}
        J_{\ol m}&=\frac{1}{\zeta}l\pa{\zeta\eta^{\rm IRG}},
    \end{align}
\end{subequations}
while for the ORG channel, projecting Eq.~\eqref{eq:TdaggerORG} onto the tetrad yields
\begin{subequations}
    \begin{align}
        \label{eq:JlORG}
        J_l&=-\frac{1}{\sqrt{2}}\br{\mc{L}_1\pa{\frac{\eta^{\rm ORG}}{\zeta}}+\ol{\mc{L}}_1\pa{\frac{\ol{\eta}^{\rm ORG}}{\ol{\zeta}}}},\\
        J_n&=0,\\
        \label{eq:JmORG}
        J_{m}&=-\frac{1}{\ol{\zeta}}\frac{\Sigma}{\Delta}n\pa{\frac{\Delta\eta^{\rm ORG}}{\zeta}},\\
        \label{eq:JmbarORG}
        J_{\ol{m}}&=-\frac{1}{\zeta}\frac{\Sigma}{\Delta}n\pa{\frac{\Delta\ol{\eta}^{\rm ORG}}{\ol{\zeta}}}.
    \end{align}
\end{subequations}
The tetrad vectors $l$ and $n$ take very simple forms in outgoing \eqref{eq:OutgoingKerr} and ingoing \eqref{eq:IngoingKerr} Kerr coordinates, respectively:
\begin{align}
    l=\pd_r|_{u,\theta,\phi_-},\qquad
    \frac{\Sigma}{\Delta}n=-\frac{1}{2}\pd_r|_{v,\theta,\phi_+}.
\end{align}
Therefore, in these coordinates, Eqs.~\eqref{eq:JmbarIRG} and \eqref{eq:JmORG} can be integrated immediately, yielding
\begin{subequations}
    \label{eq:EtaIntegralSolution}
    \begin{align}
        \label{eq:EtaIRGIntegralSolution}
        \zeta\eta^{\rm IRG}&=\int_{r_b}^{r}\ed r'\zeta(r',\theta)J_{\ol m}\pa{u+r_*',r',\theta,\phi_-+r_\sharp'},\\
        \label{eq:EtaORGIntegralSolution}
        \frac{\eta^{\rm ORG}}{\zeta}&=\frac{2}{\Delta(r)}\int_{r_b}^r\ed r'\ol{\zeta}(r',\theta)J_{m}\pa{v-r_*',r',\theta,\phi_+-r_\sharp'},
    \end{align}
\end{subequations}
where $r_*'=r_*(r')$ and $r_\sharp'=r_\sharp(r')$.
Since $J$ is of compact radial support, it is nonzero only within a region $r_1<r<r_2$, with $r_1>r_+$.
We thus choose $r_b$ so that $r_+<r_b<r_1$.
It follows that the integrals \eqref{eq:EtaIntegralSolution} remain finite for every $r>r_+$.

The solutions \eqref{eq:EtaIntegralSolution} satisfy Eqs.~\eqref{eq:JmIRG} and \eqref{eq:JmbarORG} by complex conjugation.
To see that these solutions also satisfy Eqs.~\eqref{eq:JnIRG} and \eqref{eq:JlORG}, write the conservation equation $\nabla_\mu J^\mu=0$ in terms of the tetrad components of $J$:
\begin{align}
    \nabla_\mu J^\mu=-\frac{\epsilon_g}{\Sigma}\br{l(\Sigma J_n)+\frac{\Sigma}{\Delta}n\pa{\Delta J_l}-\frac{\ol{\mc{L}}_1\pa{\zeta J_{\ol m}}+\mc{L}_1\pa{\ol{\zeta}J_m}}{\sqrt{2}}}
    =0.
\end{align}
Now, set $J_l=0$ and insert Eqs.~\eqref{eq:JmIRG} and \eqref{eq:JmbarIRG}.
Since the directional derivative along $l$ commutes with the operator $\mc{L}_1$ and its complex conjugate, we obtain
\begin{align}
    0=l\br{\Sigma J_n-\frac{1}{\sqrt{2}}\pa{\ol{\mc{L}}_1\pa{\zeta\eta^{\rm IRG}}+\mc{L}_1\pa{\ol{\zeta}\,\ol{\eta}^{\rm IRG}}}}.
\end{align}
The expression in brackets is therefore a constant along $l$.
Furthermore, this constant vanishes because both $\eta^{\rm IRG}$ and $J_n$ vanish inside the region $r_+<r<r_1$.
Thus, $\eta^{\rm IRG}$ does solve Eq.~\eqref{eq:JnIRG}.
The verification that $\eta^{\rm ORG}$ satisfies Eq.~\eqref{eq:JlORG} is analogous.

\subsubsection{Three-channel current decomposition: radiation-gauge channels}
\label{subsec:ThreeChannelDecomposition_Radiation}

In this section we complete the proof of the result of Sec.~\ref{subsec:RadiationGaugeSplitting}, namely that every smooth, conserved current $J$ of compact radial support with $P^{(0)}[J]=0$ admits a decomposition into two individually conserved pieces, each compatible with one of the radiation-gauge channels.
The remaining steps in the derivation are (i) finding the solutions of Eq.~\eqref{eq:SphericalLaplacianEquation} for the ``splitter" $\psi$ and (ii) proving that $q[J]=0$ implies $q\br{J^{\rm IRG}}=q\br{J^{\rm ORG}}=0$.

First, since the operator acting on $\psi$ in Eq.~\eqref{eq:SphericalLaplacianEquation} contains the Laplacian on the two-sphere, we expand both $\psi$ and the source term in spherical harmonics
\begin{align}
    \psi&=\sum_{\ell=0}^\infty\sum_{m=-\ell}^\ell\psi_{\ell m}(t,r)Y_{\ell m}(\theta,\phi),\\
    \label{eq:SphericalHarmonicsSourceTerm}
    l\pa{\Sigma J_n}-\frac{\Sigma}{\Delta}n\pa{\Delta J_l}&=\sum_{\ell=0}^\infty\sum_{m=-\ell}^\ell\mc{J}_{\ell m}(t,r)Y_{\ell m}(\theta,\phi).
\end{align}
Thus, Eq.~\eqref{eq:SphericalLaplacianEquation} becomes
\begin{align}
    \label{eq:SphericalLaplacianModeEquation}
    iam\pd_t\psi_{\ell m}(t,r)-\ell(\ell+1)\psi_{\ell m}(t,r)=\frac{1}{2\sqrt{2}}\mc{J}_{\ell m}(t,r).
\end{align}
Note that the $\ell=0$ mode in Eq.~\eqref{eq:SphericalHarmonicsSourceTerm} is the principal null monopole of $J$, namely,
\begin{align}
    P^{(0)}[J](t,r)=\frac{1}{2\pi}\int_{S^2}\ed\Omega\br{l\pa{\Sigma J_n}-\frac{\Sigma}{\Delta}n\pa{\Delta J_l}}
    =\frac{1}{\sqrt{\pi}}\mc{J}_{00}(t,r).
\end{align}
We thus see that if $\ell=0$, then $m=0$ and the left-hand side of Eq.~\eqref{eq:SphericalLaplacianModeEquation} vanishes, which in turn forces $P^{(0)}[J](t,r)=0$.
We now find the solutions of Eq.~\eqref{eq:SphericalLaplacianModeEquation} assuming that $P^{(0)}[J](t,r)=0$.
We proceed mode by mode.
For $\ell=0$, both sides vanish, so we may set $\psi_{00}=0$.
For $\ell\geq1$ and $m=0$, Eq.~\eqref{eq:SphericalLaplacianModeEquation} gives
    \begin{align}
        \psi_{\ell0}(t,r)=-\frac{\mc{J}_{\ell0}(t,r)}{2\sqrt{2}\ell(\ell+1)}.
    \end{align}
For $\ell\geq1$ and $m\neq0$,
    \begin{align}
        \psi_{\ell m}(t,r)=-\frac{1}{2\sqrt{2}\ell(\ell+1)}\br{\mc{J}_{\ell m}(t,r)-\int_{t_0}^t\ed t'\exp\pa{-\frac{i\ell(\ell+1)(t-t')}{am}}\pd_{t'}\mc{J}_{\ell m}(t',r)}
    \end{align}
is a solution of Eq.~\eqref{eq:SphericalLaplacianModeEquation}. 
Here $t_0$ is an arbitrary reference time.
By the Riemann--Lebesgue lemma, the integral term goes to zero as $a\to0$.
Since $J$ is smooth, the coefficients $\mc{J}_{\ell m}$ and their derivatives fall off faster than any power of $\ell$.
The same holds for $\psi_{\ell m}$, so $\psi$ is smooth.
Like $J$, it vanishes outside $r_1<r<r_2$.

We now turn to proving Eq.~\eqref{eq:VanishingChargeIRGandORGcurrents}.
The charges of the two currents inside a sphere of radius $r$ are
\begin{align}
    q\br{J^{\rm IRG}}(t,r)=\int_{r_+}^r\ed r'\int_{S^2}\ed\Omega\,\Sigma J_{\rm IRG}^t,\qquad
    q\br{J^{\rm ORG}}(t,r)=\int_{r_+}^r\ed r'\int_{S^2}\ed\Omega\,\Sigma J_{\rm ORG}^t.
\end{align}
Now, the time components of $J^{\rm IRG}$ and $J^{\rm ORG}$ can be obtained from Eq.~\eqref{eq:RadiationGaugeCurrents}, where we also use $X=(\pd_\theta-i\csc{\theta}\pd_\phi)\psi$:
\begin{subequations}
    \begin{align}
        \Sigma J_{\rm IRG}^t&=\frac{1}{2}\Sigma J^t+\frac{r^2+a^2}{2\Delta(r)}\Sigma J^r+\epsilon_g\sqrt{2}a\pd_\phi\psi,\\
        \Sigma J_{\rm ORG}^t&=\frac{1}{2}\Sigma J^t-\frac{r^2+a^2}{2\Delta(r)}\Sigma J^r-\epsilon_g\sqrt{2}a\pd_\phi\psi.
    \end{align}
\end{subequations}
Integrating these expressions over the region $r_+<r'<r$ eliminates the third terms proportional to $\pd_\phi\psi$ because $\psi$ is assumed to be smooth, and yields
\begin{subequations}
    \label{eq:RadiationGaugeCharges}
    \begin{align}
        q\br{J^{\rm IRG}}(t,r)&=\frac{1}{2}q[J](t,r)+\frac{1}{2}\int_{r_+}^r\ed r'\,\frac{r'^2+a^2}{\Delta(r')}\int_{S^2}\ed\Omega\,\Sigma J^r,\\
        q\br{J^{\rm ORG}}(t,r)&=\frac{1}{2}q[J](t,r)-\frac{1}{2}\int_{r_+}^r\ed r'\,\frac{r'^2+a^2}{\Delta(r')}\int_{S^2}\ed\Omega\,\Sigma J^r.
    \end{align}
\end{subequations}
Now, integrating $\nabla_\mu J^\mu=0$ over the region $r_+<r'<r$ yields
\begin{align}
    \pd_tq[J](t,r)+\int_{S^2}\ed\Omega\,\Sigma J^r=0.
\end{align}
If $q[J](t,r)=0$ for all $t$ and $r$, then both terms in each of the expressions in Eq.~\eqref{eq:RadiationGaugeCharges} vanish, and thus $q\br{J^{\rm IRG}}(t,r)=q\br{J^{\rm ORG}}(t,r)=0$.

\subsubsection{Three-channel current decomposition: Fackerell--Ipser channel}
\label{subsec:ThreeChannelDecomposition_FI}

In the previous section we showed that we can always decompose a current into IRG- and ORG-compatible components provided that both its charge and principal null monopole vanish.
We now turn to the FI sector of the three-channel decomposition \eqref{eq:ThreeChannelDecomposition}, whose role is to absorb both the charge and the principal null monopole of the current $J$.
Since we do not impose any other requirements on the piece $J^{\rm FI}$, the task reduces to engineering an auxiliary source $\eta^{\rm FI}$ such that its current $J^{\rm FI}$, given in Eq.~\eqref{eq:CurrentMonopoleCarrier}, satisfies
\begin{align}
    \label{eq:FIChannelRequirements}
    q\br{J^{\rm FI}}(t,r)=q[J](t,r),\qquad
    P^{(0)}\br{J^{\rm FI}}(t,r)=P^{(0)}[J](t,r).
\end{align}

In Sec.~\ref{subsec:ObstructionsMonopoleMode}, we reconstructed the Coulomb field for $r>r_2$ using the auxiliary source~\eqref{eq:SourceForCoulombMode}.
We replace the total charge $Q[J]$ by the enclosed charge $q[J](t,r)$ and add a correction $E$ to match the principal null monopole.
This suggests the ansatz
\begin{align}
    \label{eq:MonopoleCarrierAnsatz}
    \eta^{\rm FI}=\frac{\epsilon_gq[J](t,r)}{4\pi\zeta^2}+E(t,r,\theta),
\end{align}
for some scalar function $E(t,r,\theta)=E_R(t,r,\theta)+iE_I(t,r,\theta)$.
The time component of $J^{\rm FI}$ takes the form
\begin{align}
    \Sigma J_{\rm FI}^t=\re\pa{\frac{r^2+a^2}{4\pi\zeta^2}}\pd_rq[J](t,r)&+\epsilon_g\pd_r\br{\pa{r^2+a^2}E_R(t,r,\theta)}\notag\\
    &-\frac{\epsilon_ga}{\sin{\theta}}\pd_\theta\pa{\sin^2{\theta}\,E_I(t,r,\theta)}.
\end{align}
To ensure that $q\br{J^{\rm FI}}(t,r)=q[J](t,r)$, it suffices to impose
\begin{align}
    \label{eq:ConditionOneR}
    \int_{S^2}\ed\Omega\,E_R(t,r,\theta)=0.
\end{align}

We now impose $P^{(0)}\br{J^{\rm FI}}(t,r)=P^{(0)}[J](t,r)$.
In App.~\ref{app:IdentityPNMandCharge}, we derive the identity \eqref{eq:IdentityPNMandCharge}, which relates the charge $q[J](t,r)$ of a current to its principal null monopole $P^{(0)}[J](t,r)$.
Since the charges of the currents $J^{\rm FI}$ and $J$ are already equal, by Eq.~\eqref{eq:IdentityPNMandCharge}, the principal null monopoles differ only by
\begin{align}
    P^{(0)}[J]-P^{(0)}\br{J^{\rm FI}}=\frac{a}{\sqrt{2}\pi}\pd_r\br{\frac{\Delta(r)}{r^2+a^2}\int_{S^2}\ed\Omega\sin{\theta}\im\pa{\ol{\zeta}J_m-\ol{\zeta}J_m^{\rm FI}}}.
\end{align}
Setting $E_R=0$ satisfies Eq.~\eqref{eq:ConditionOneR}.
To match the principal null monopoles, it then suffices to impose
\begin{align}
    \int_{S^2}\ed\Omega\,\frac{\cos{\theta}\,E_I(t,r,\theta)}{\Sigma}=\frac{1}{\sqrt{2}\pa{r^2+a^2}}\int_{S^2}\ed\Omega\sin{\theta}\im\pa{\ol{\zeta}J_m}.
\end{align}
We can satisfy this condition by setting
\begin{align}
    E_I(t,r,\theta)=\frac{3}{4\pi\sqrt{2}}\frac{\Sigma\cos{\theta}}{r^2+a^2}\int_{S^2}\ed\Omega\sin{\theta}\im\pa{\ol{\zeta}J_m}.
\end{align}
This choice recovers the auxiliary source presented in Eq.~\eqref{eq:MonopoleCarrier}.

\subsubsection{Example: derivation}
\label{subsec:ExampleDerivation}

In this section we complete the derivation of the results quoted in Sec.~\ref{subsec:Example}, where we applied the three-channel decomposition \eqref{eq:ThreeChannelDecomposition} to the current density \eqref{eq:CurrentExample} of a point charge held fixed on the symmetry axis of the black hole.

The first missing step in the derivation is the splitting of the current $J^{\rm rad}$ given in Eq.~\eqref{eq:Jrad} into IRG- and ORG-compatible pieces as in Eq.~\eqref{eq:DualRadiationSplitting}.
The tetrad components of $J^{\rm rad}$ are
\begin{subequations}
    \label{eq:TetradComponentsofJrad}
    \begin{align}
        J_l^{\rm rad}&=-\frac{\epsilon_gQ}{2\pi}\delta(r-r_0)\br{\frac{2\pi\delta_N}{r_0^2+a^2}-\frac{1}{2}\re\pa{\frac{1}{\zeta^2}}},\\
        \Sigma J_n^{\rm rad}&=\frac{\Delta}{2}J_l^{\rm rad},\qquad
        J_{m}^{\rm rad}=J_{\ol m}^{\rm rad}
        =0.
    \end{align}
\end{subequations}
In order to split $J^{\rm rad}$ according to Eq.~\eqref{eq:DualRadiationSplitting}, we need to find a scalar field $X=(\pd_\theta-i\csc{\theta}\pd_\phi)\psi$ such that the currents $J^{\rm IRG}$ and $J^{\rm ORG}$ are conserved, which will be the case if $\psi$ obeys Eq.~\eqref{eq:SphericalLaplacianEquation}.
In terms of the tetrad components \eqref{eq:TetradComponentsofJrad} and assuming that $\psi$ only depends on $r$ and $\theta$, this equation becomes
\begin{align}
    \frac{1}{\sin{\theta}}\pd_\theta(\sin{\theta}\pd_\theta\psi)=-\frac{\epsilon_gQ}{4\pi\sqrt{2}}\Delta(r_0)\delta'(r-r_0)\br{\frac{2\pi\delta_N}{r_0^2+a^2}-\frac{1}{2}\re\pa{\frac{1}{(r_0-ia\cos{\theta})^2}}}.
\end{align}
One solution is
\begin{align}
    \psi(r,\theta)=-\frac{\epsilon_gQ\Delta(r_0)}{8\pi\sqrt{2}}\frac{\delta'(r-r_0)}{r_0^2+a^2}\log\br{\sqrt{\frac{r_0^2+a^2}{\Sigma(r_0,\theta)}}\sin^2{\frac{\theta}{2}}}.
\end{align}
The IRG and ORG pieces of $J^{\rm rad}$ are therefore
\begin{subequations}
    \label{eq:IRGandORGCurrentsExample}
    \begin{align}
        J_\mu^{\rm IRG}&=-\epsilon_g\br{J_n^{\rm rad}l_\mu-\pd_\theta\psi\pa{\frac{m_\mu}{\zeta}+\frac{\ol{m}_\mu}{\ol{\zeta}}}},\\
        J_\mu^{\rm ORG}&=-\epsilon_g\br{J_l^{\rm rad}n_\mu+\pd_\theta\psi\pa{\frac{m_\mu}{\zeta}+\frac{\ol{m}_\mu}{\ol{\zeta}}}},
    \end{align}
\end{subequations}
and their tetrad components are
\begin{subequations}
    \begin{gather}
        J_l^{\rm IRG}=J_n^{\rm ORG}
        =0,\qquad
        J_n^{\rm IRG}=J_n^{\rm rad},\qquad
        J_l^{\rm ORG}=J_l^{\rm rad},\\
        \ol{\zeta}J_m^{\rm IRG}=\zeta J_{\ol m}^{\rm IRG}
        =-\ol{\zeta}J_{m}^{\rm ORG}
        =-\zeta J_{\ol m}^{\rm ORG}
        =\pd_\theta\psi(r,\theta).
    \end{gather}
\end{subequations}
We now obtain the IRG and ORG auxiliary sources $\eta^{\rm IRG}$ and $\eta^{\rm ORG}$ by applying Eqs.~\eqref{eq:EtaIRGIntegralSolution} and \eqref{eq:EtaORGIntegralSolution} to the IRG and ORG currents in Eq.~\eqref{eq:IRGandORGCurrentsExample}.
The results are given in Eq.~\eqref{eq:IRGandORGSourcesExample}.

We now compute the $s=\pm1$ Hertz potentials using the Green's function for the stationary and axisymmetric Teukolsky equation, given in Eq.~\eqref{eq:StataxiTMEGreen}:
\begin{subequations}
    \label{eq:RadiationGaugeSolutionsExample}
    \begin{align}
        \Phi_{\rm H}&=2\epsilon_g\int_{r_+}^\infty\ed r'\int_0^\pi\ed\theta'\,\Sigma(r',\theta')\sin{\theta'}G^{(-1)}(r,\theta;r',\theta')\,\eta^{\rm IRG}(r',\theta'),\\
        \zeta^{-2}\Phi_{\rm H}'&=2\epsilon_g\int_{r_+}^\infty\ed r'\int_0^\pi\ed\theta'\,\Sigma(r',\theta')\sin{\theta'}G^{(+1)}(r,\theta;r',\theta')\,\frac{\eta^{\rm ORG}(r',\theta')}{\zeta^2(r',\theta')}.
    \end{align}
\end{subequations}
Substituting Eq.~\eqref{eq:IRGandORGSourcesExample} into Eq.~\eqref{eq:RadiationGaugeSolutionsExample}, evaluating the radial integral and simplifying yields the results presented in Eqs.~\eqref{eq:TeukolskyHertzPotentialsExampleIRG} and \eqref{eq:TeukolskyHertzPotentialsExampleORG}.

Similarly, the potential $\Phi_{\rm H}^{\rm FI}$ can be found explicitly using the Green's function for the stationary and axisymmetric Fackerell--Ipser equation, given in Eq.~\eqref{eq:StataxiFIEGreen}:
\begin{align}
    \zeta^{-1}\Phi_{\rm H}^{\rm FI}(r,\theta)=2\epsilon_g\int_{r_+}^\infty\ed r'\int_0^\pi\ed\theta'\Sigma(r',\theta')\sin{\theta'}\,G^{\rm FI}(r,\theta;r',\theta')\,\frac{\eta^{\rm FI}(r',\theta')}{\zeta(r',\theta')}.
\end{align}
Substituting Eqs.~\eqref{eq:MonopoleCarrierExample} and \eqref{eq:StataxiFIEGreen} into this expression yields
\begin{align}
    \label{eq:FIpotentialIntermediate}
    \zeta^{-1}\Phi_{\rm H}^{\rm FI}(r,\theta)={}&-\frac{Q}{4\pi\zeta}\int_{r_0}^\infty\ed r'\int_{0}^\pi\ed\theta'\frac{\Sigma(r',\theta')\sin{\theta'}}{\br{\zeta(r',\theta')}^4}\br{r_*(r_>)-r_*(r')}\notag\\
    &+\frac{Q}{4\pi}\br{\pa{\pd_r-\frac{1}{\zeta}}\pa{\pd_\theta+\cot{\theta}}-\frac{ia\sin{\theta}}{\zeta}\pd_r}\mc{I}(r,\theta),
\end{align}
where $r_>=\max\{r,r'\}$ and
\begin{align}
    \label{eq:IntegralI}
    \mc{I}(r,\theta)=\int_{r_0}^\infty\ed r'\int_0^\pi\ed\theta'\frac{\Sigma(r',\theta')\sin{\theta'}}{[\zeta(r',\theta')]^4}\int_{r'}^\infty\ed\tilde{r}\int_0^\pi\ed\tilde{\theta}\,G^{(-1)}(r,\theta;\tilde{r},\tilde{\theta})f(\tilde{r},\tilde{\theta},\theta').
\end{align}
Here $G^{(-1)}(r,\theta;\tilde{r},\tilde{\theta})$ is the Green's function of the stationary and axisymmetric Teukolsky equation, given in Eq.~\eqref{eq:StataxiTMEGreen}, and
\begin{align}
    f(\tilde{r},\tilde{\theta},\theta')=
    \begin{cases}
        -(\tilde{r}+ia)(1-\cos{\tilde{\theta}}),\quad\tilde{\theta}<\theta',\\
        +(\tilde{r}-ia)(1+\cos{\tilde{\theta}}),\quad\tilde{\theta}>\theta'.
    \end{cases}
\end{align}
The expression \eqref{eq:IntegralI} for $\mc{I}(r,\theta)$ can be simplified if one swaps the radial integrations, which permits evaluating the integrals over $r'$ and $\theta'$ in elementary form.
This yields Eq.~\eqref{eq:IntegralIAlternativeForm}.
Evaluating the first integral in Eq.~\eqref{eq:FIpotentialIntermediate} and using Eq.~\eqref{eq:IntegralIAlternativeForm}, we obtain Eq.~\eqref{eq:FackerellIpserPotentialExample}.

With the Hertz potentials at hand, we now compute their contributions to the gauge field.
Since the $s=\pm1$ potentials are related by Eq.~\eqref{eq:TeukolskyHertzPotentialsExampleORG}, we write the contributions from the IRG and ORG channels in terms of $\Phi_{\rm H}$ alone.
Using the reconstruction formulas \eqref{eq:GFReconstructionIRG} and \eqref{eq:GFReconstructionORG} yields
\begin{align}
    A^{\rm IRG}+A^{\rm ORG}={}&\frac{\sqrt{2}\epsilon_g}{\Sigma}\big\{\pa{\ed t-a\sin^2{\theta}\ed\phi}\re\br{\pa{\zeta\mc{L}_1-ia\sin{\theta}}\Phi_{\rm H}}\notag\\
    &+\sin{\theta}\pa{a\ed t-\pa{r^2+a^2}\ed\phi}\im\br{\pa{\zeta\pd_r-1}\Phi_{\rm H}}\big\}.
\end{align}
The contribution from the FI channel takes the form (up to gauge)
\begin{align}
    A^{\rm FI}=-\frac{\epsilon_g}{2\Sigma}\br{\Delta(r)\pa{\pd_r\re\Phi_{\rm H}^{\rm FI}}\pa{\ed t-a\sin^2{\theta}\ed\phi}-\sin{\theta}\pa{\pd_\theta\im\Phi_{\rm H}^{\rm FI}}\pa{a\ed t-\pa{r^2+a^2}\ed\phi}}.
\end{align}
The derivatives of $\Phi_{\rm H}^{\rm FI}$ are
\begin{subequations}
    \begin{align}
        \pd_r\re\Phi_{\rm H}^{\rm FI}={}&\frac{Q\,\Theta(r-r_0)}{2\pi\Delta(r)}\br{r-\frac{r_0\pa{r^2+a^2}}{r_0^2+a^2}}+\frac{Q}{4\pi\Delta(r)}\re\br{\pa{\zeta\mc{L}_1-ia\sin{\theta}}\Delta(r)\pd_r^2\mc{I}(r,\theta)},\\
        \pd_\theta\im\Phi_{\rm H}^{\rm FI}={}&-\frac{aQr_0\sin{\theta}}{2\pi\pa{r_0^2+a^2}}\Theta(r-r_0)-\frac{Q}{4\pi}\im\br{\pa{\zeta\pd_r-1}\Delta(r)\pd_r^2\mc{I}(r,\theta)}.
    \end{align}
\end{subequations}
The quantity $\Delta\pd_r^2\mc{I}(r,\theta)$ can be evaluated using Eq.~\eqref{eq:IntegralIAlternativeForm} and the Teukolsky equation for the Green's function $G^{(-1)}(r,\theta;\tilde{r},\tilde{\theta})$.
The result is
\begin{align}
    \label{eq:SecondDerivativeI}
    \Delta(r)\pd_r^2\mc{I}(r,\theta)=\frac{2iar_0\Delta(r_0)}{r_0^2+a^2}\int_0^\pi\frac{\ed\theta'\sin^2{\theta'}}{r_0-ia\cos{\theta'}}G^{(-1)}(r,\theta;r_0,\theta').
\end{align}
The full gauge field then takes the form
\begin{align}
    \label{eq:FullGaugeFieldExamplePartialResult}
    A={}&\frac{\epsilon_gQ}{4\pi}\Theta(r-r_0)\br{\frac{r_0}{r_0^2+a^2}\ed t-\frac{r}{\Sigma}\pa{\ed t-a\sin^2{\theta}\ed\phi}}\notag\\
    &+\frac{\sqrt{2}\epsilon_g}{\Sigma}\bigg\{\pa{\ed t-a\sin^2{\theta}\ed\phi}\re\br{\pa{\zeta\mc{L}_1-ia\sin{\theta}}\pa{\Phi_{\rm H}-\frac{Q}{8\pi\sqrt{2}}\Delta(r)\pd_r^2\mc{I}(r,\theta)}}\notag\\
    &+\sin{\theta}\br{a\ed t-\pa{r^2+a^2}\ed\phi}\im\br{\pa{\zeta\pd_r-1}\pa{\Phi_{\rm H}-\frac{Q}{8\pi\sqrt{2}}\Delta(r)\pd_r^2\mc{I}(r,\theta)}}\bigg\}.
\end{align}
We can use Eq.~\eqref{eq:SecondDerivativeI} to write the common factor in the preceding expression as
\begin{align}
    \Phi_{\rm H}-\frac{Q}{8\pi\sqrt{2}}\Delta(r)\pd_r^2\mc{I}(r,\theta)=-\frac{Q\Delta(r_0)}{4\pi\sqrt{2}(r_0-ia)}\int_0^\pi\ed\theta'(1+\cos{\theta'})\,G^{(-1)}(r,\theta;r_0,\theta'),
\end{align}
which can be evaluated in elementary form:
\begin{align}
    \Phi_{\rm H}-\frac{Q}{8\pi\sqrt{2}}\Delta(r)\pd_r^2\mc{I}(r,\theta)=\frac{Q}{4\pi\sqrt{2}(r_0-ia)}\frac{r_>-M-(r_<-M)\cos{\theta}-L(r,r_0,\theta)}{\sin{\theta}},
\end{align}
where $r_>=\max\{r,r_0\}$, $r_<=\min\{r,r_0\}$, and $L(r,r_0,\theta)=\mc{R}(r,\theta,r_0,0;\alpha)$ is independent of $\alpha$ and is given in Eq.~\eqref{eq:LGaugeField}.
Putting it all together, Eq.~\eqref{eq:FullGaugeFieldExamplePartialResult} reduces to Eq.~\eqref{eq:ExactGaugeField} up to gauge.

\section*{Acknowledgments}

This work was supported in part by the NSF grant AST-2307888, the NSF CAREER award PHY-2340457, and the Simons Foundation award SFI-MPS-BH-00012593.

\subsubsection*{AI Use Disclosure}
We derived the main results by hand and wrote the original draft ourselves.
We asked OpenAI Codex (GPT-6) to check our calculations and edit the prose for clarity.

\appendix
\addtocontents{toc}{\protect\setcounter{tocdepth}{1}}

\section{Physical Weyl scalars and Maxwell scalars}
\label{app:PhysicalWeylAndMaxwell}

The Fackerell--Ipser equation~\eqref{eq:FackerellIpser} for the rescaled middle Maxwell scalar $\zeta\phi_1$ provides a reconstruction channel with no direct analogue in the metric reconstruction of \cite{Berens2024}.
To further explore this distinction, and following \cite{Aksteiner2011,Stewart1974}, we first specify what it means for a quantity to be physical in a perturbed spacetime.
Such a quantity must satisfy three conditions:
\begin{enumerate}
\item It must be invariant under infinitesimal diffeomorphisms, i.e., transformations of the form
\begin{align}
    h_{\mu\nu}\to h_{\mu\nu}+\nabla_\mu\xi_\nu+\nabla_\nu\xi_\mu,
\end{align}
for any vector $\xi^\mu$.
\item It must be invariant under $\mathsf{U}(1)$ gauge transformations, i.e., transformations of the form
\begin{align}
    A_{\mu}\to A_{\mu}+\nabla_\mu\Lambda,
\end{align}
for any scalar $\Lambda$.
\item If it is constructed from the Newman--Penrose tetrad vectors, it must also be invariant under infinitesimal null rotations of the tetrad, namely class I and class II rotations.
These take the form
\begin{subequations}
    \begin{gather}
        \text{class I:}\qquad l\to l,\quad m\to m+al,\quad\ol{m}\to\ol{m}+\ol{a}l,\quad n\to n+\ol{a}m+a\ol{m}+a\ol{a}l,\\
        \text{class II:}\qquad n\to n,\quad m\to m+bn,\quad\ol{m}\to\ol{m}+\ol{b}n,\quad l\to l+\ol{b}m+b\ol{m}+b\ol{b}n,
    \end{gather}
\end{subequations}
where $a$ and $b$ are complex functions.\footnote{Class III rotations, which rescale $l$ and $n$ by opposite amounts and rotate $m$ by a phase, change only the overall normalization and phase of a tetrad-dependent quantity.}
\end{enumerate}
We will now show that the three linearized Maxwell scalars $\phi_0$, $\phi_1$, and $\phi_2$ obey all three conditions, whereas among the five linearized Weyl scalars, only $\psi_0$ and $\psi_4$ do.
In this discussion, it will be important to distinguish generic, background, and first-order quantities.
We shall use $\Psi_i$ and $\Phi_i$ to denote the Weyl and Maxwell scalars of a generic spacetime.
Once a perturbation is introduced, we shall let $\Psi_i^{(0)}$ and $\Phi_i^{(0)}$ denote background Weyl and Maxwell scalars and continue to use $\psi_i$ and $\phi_i$ to denote linearized or first-order Weyl and Maxwell scalars.
In the Kinnersley tetrad on Kerr, all background Weyl and Maxwell scalars vanish except $\Psi_2^{(0)}$.

For the first condition, we find that the first-order pieces of the Weyl and Maxwell tensors transform under diffeomorphisms via
\begin{gather}
    C_{\mu\nu\rho\sigma}^{(1)}\to C_{\mu\nu\rho\sigma}^{(1)}+\mc{L}_\xi C_{\mu\nu\rho\sigma}^{(0)},\qquad F_{\mu\nu}^{(1)}\to F_{\mu\nu}^{(1)}+\mc{L}_\xi F_{\mu\nu}^{(0)},
\end{gather}
where $\mc{L}_\xi$ is the Lie derivative along the vector $\xi^\mu$.
If we carry the tetrad along with the diffeomorphism, each linearized Weyl scalar transforms as $\psi_i\to\psi_i+\mc{L}_\xi\Psi_i^{(0)}$.
In a principal null tetrad on a type D background, all the $\psi_i$ except possibly $\psi_2$ are therefore invariant.
On Kerr, $\Psi_2^{(0)}=-M/\zeta^3$ is nonconstant, so $\psi_2$ is not invariant.
Since $F_{\mu\nu}^{(0)}=0$ for Kerr, all three of the linearized Maxwell scalars are automatically diffeomorphism invariant.

For the second condition, we see that $F_{\mu\nu}$ itself is $\mathsf{U}(1)$ gauge invariant, and the Weyl tensor does not depend on the gauge field at all, so all of the linearized Maxwell and Weyl scalars are trivially $\mathsf{U}(1)$ gauge invariant.

For the third condition, we find that for a generic spacetime, the Weyl and Maxwell scalars transform under finite class I transformations as
\begin{subequations}
    \begin{align}
        \Psi_0&\to\Psi_0,\\
        \Psi_1&\to\Psi_1+\ol{a}\Psi_0,\\
        \Psi_2&\to\Psi_2+2\ol{a}\Psi_1+\ol{a}^2\Psi_0,\\
        \Psi_3&\to\Psi_3+3\ol{a}\Psi_2+3\ol{a}^2\Psi_1+\ol{a}^3\Psi_0,\\
        \Psi_4&\to\Psi_4+4\ol{a}\Psi_3+6\ol{a}^2\Psi_2+4\ol{a}^3\Psi_1+\ol{a}^4\Psi_0,
    \end{align}
\end{subequations}
and
\begin{subequations}
    \begin{align}
        \Phi_0&\to\Phi_0,\\
        \Phi_1&\to\Phi_1+\ol{a}\Phi_0,\\
        \Phi_2&\to\Phi_2+2\ol{a}\Phi_1+\ol{a}^2\Phi_0.
    \end{align}
\end{subequations}
They transform under finite class II transformations as
\begin{subequations}
    \begin{align}
        \Psi_0&\to\Psi_0+4b\Psi_1+6b^2\Psi_2+4b^3\Psi_3+b^4\Psi_4,\\
        \Psi_1&\to\Psi_1+3b\Psi_2+3b^2\Psi_3+b^3\Psi_4,\\
        \Psi_2&\to\Psi_2+2b\Psi_3+b^2\Psi_4,\\
        \Psi_3&\to\Psi_3+b\Psi_4,\\
        \Psi_4&\to\Psi_4,
    \end{align}
\end{subequations}
and
\begin{subequations}
    \begin{align}
        \Phi_0&\to\Phi_0+2b\Phi_1+b^2\Phi_2,\\
        \Phi_1&\to\Phi_1+b\Phi_2,\\
        \Phi_2&\to\Phi_2.
    \end{align}
\end{subequations}
(See Chapter 1, Sec.~8(g) of \cite{Chandrasekhar1983}.)
We then perturb the spacetime by taking
\begin{align}
    \Psi_i\to\Psi_i^{(0)}+\psi_i,\qquad\Phi_i\to\Phi_i^{(0)}+\phi_i.
\end{align}
We are only interested in infinitesimal rotations of the tetrad, so we take $a$ and $b$ to be first-order quantities.
We can then extract the first-order pieces to compute the transformation of the linearized Weyl and Maxwell scalars.

For class I transformations, we find
\begin{subequations}
    \begin{align}
        \psi_0&\to\psi_0,\\
        \psi_1&\to\psi_1+\ol{a}\Psi_0^{(0)},\\
        \psi_2&\to\psi_2+2\ol{a}\Psi_1^{(0)},\\
        \psi_3&\to\psi_3+3\ol{a}\Psi_2^{(0)},\\
        \psi_4&\to\psi_4+4\ol{a}\Psi_3^{(0)},
    \end{align}
\end{subequations}
and
\begin{subequations}
    \begin{align}
        \phi_0&\to\phi_0,\\
        \phi_1&\to\phi_1+\ol{a}\Phi_0^{(0)},\\
        \phi_2&\to\phi_2+2\ol{a}\Phi_1^{(0)}.
    \end{align}
\end{subequations}
For class II transformations, we find
\begin{subequations}
    \begin{align}
        \psi_0&\to\psi_0+4b\Psi_1^{(0)},\\
        \psi_1&\to\psi_1+3b\Psi_2^{(0)},\\
        \psi_2&\to\psi_2+2b\Psi_3^{(0)},\\
        \psi_3&\to\psi_3+b\Psi_4^{(0)},\\
        \psi_4&\to\psi_4,
    \end{align}
\end{subequations}
and
\begin{subequations}
    \begin{align}
        \phi_0&\to\phi_0+2b\Phi_1^{(0)},\\
        \phi_1&\to\phi_1+b\Phi_2^{(0)},\\
        \phi_2&\to\phi_2.
    \end{align}
\end{subequations}
Lastly, we restrict to Kerr, where all background Weyl and Maxwell scalars except $\Psi_2^{(0)}$ vanish.
We find that under a class I rotation, only the linearized Weyl scalar $\psi_3$ changes at first order:
\begin{align}
    \psi_3&\to\psi_3+3\ol{a}\Psi_2^{(0)},
\end{align}
and under a class II rotation, only $\psi_1$ changes at first order:
\begin{align}
    \psi_1&\to\psi_1+3b\Psi_2^{(0)}.
\end{align}
Thus, $\psi_0$, $\psi_2$, and $\psi_4$ are invariant under infinitesimal class I and class II transformations, while all three linearized Maxwell scalars are invariant under these transformations because all the $\Phi_i^{(0)}$ vanish.

The fact that all three Maxwell scalars are physical is a necessary, though not sufficient, condition for the existence of decoupled equations that are themselves invariant under infinitesimal diffeomorphisms, $\mathsf{U}(1)$ gauge transformations, and tetrad class I/II rotations.
The operator identities in Eq.~\eqref{eq:DecouplingIdentities} ensure this decoupling.
In particular, the second identity yields the Fackerell--Ipser equation~\eqref{eq:FackerellIpser} for $\zeta\phi_1$.
This third channel has no direct analogue in gravity, where only $\psi_0$ and $\psi_4$ satisfy all three criteria.\footnote{Aksteiner and Andersson show in \cite{Aksteiner2011} that the three remaining linearized Weyl scalars $\psi_1$, $\psi_2$, and $\psi_3$ also satisfy decoupled wave-type equations that do not involve the other linearized Weyl scalars, but with source terms that fail to satisfy our criteria.
The equations for $\psi_1$ and $\psi_3$ have tetrad-dependent source terms, while the equation for $\psi_2$ has a diffeomorphism-dependent source term.}

\section{GHP formulation of electromagnetic perturbations}
\label{app:GHPelectrodynamics}

In this appendix we review electromagnetic perturbations of a Ricci-flat non-accelerating Petrov type D spacetime in the Geroch--Held--Penrose (GHP) formalism \cite{Geroch1973}.
Our discussion largely follows the excellent review in Sec.~II of \cite{Wardell2021} and Price's thesis~\cite{PriceThesis}, but we adopt the conventions of~\cite{Berens2024}.
We begin in Sec.~\ref{subsec:GHPelectrodynamics_setup} by writing down Maxwell's equations in terms of GHP derivatives of the Maxwell scalars, which enables their decoupling as shown by Teukolsky and Fackerell \& Ipser \cite{Teukolsky1973,Fackerell1972}.
Then, in Sec.~\ref{subsec:WaldTheorem}, we introduce the Hertz potentials and review Wald's reconstruction theorem \cite{Wald1978}.
We also discuss in Sec.~\ref{subsec:TSI_GHP} the Teukolsky--Starobinsky identities both in vacuum and in the presence of sources.
We conclude our review in Sec.~\ref{subsec:GHPelectrodynamics_Kerr} by specializing our results to the Kerr spacetime and discussing how to recover the formulas quoted in the main body of the paper.

\subsection{Electromagnetic perturbations in the GHP formalism}
\label{subsec:GHPelectrodynamics_setup}

The basic object of the GHP formalism is a null tetrad $e_a{}^\mu\in\{l^\mu,n^\mu,m^\mu,\ol{m}^\mu\}$, with $a=1,2,3,4$.
Here $e_1{}^\mu=l^\mu$ and $e_2{}^\mu=n^\mu$ are real null vectors, while $e_3{}^\mu=m^\mu$ is a complex null vector and $e_4{}^\mu=\ol{m}^\mu$ is its complex conjugate.
The tetrad satisfies Eqs.~\eqref{eq:Tetrad} and \eqref{eq:MetricDecomposition}.

Let $z$ be a nonzero complex number and consider the transformation
\begin{align}
    \label{eq:ClassIIITransformation}
    l^\mu\to z\ol{z}l^\mu,\qquad n^\mu\to z^{-1}\ol{z}^{-1}n^\mu,\qquad m^\mu\to z\ol{z}^{-1}m^\mu,\qquad\ol{m}^\mu\to z^{-1}\ol{z}\,\ol{m}^\mu.
\end{align}
A scalar quantity $\chi$ is said to have GHP type $\{p,q\}$, written $\chi:\{p,q\}$, if it transforms as
\begin{align}
    \label{eq:TetradRotation}
    \chi\to z^p\ol{z}^q\chi,
\end{align}
under the transformation \eqref{eq:ClassIIITransformation}.
Its associated spin-weight and boost-weight are $s=(p-q)/2$ and $b=(p+q)/2$.
Consider also the discrete transformation
\begin{align}
    \label{eq:PrimeTransformation}
    (l^\mu)'=n^\mu,\qquad
    (n^\mu)'=l^\mu,\qquad
    (m^\mu)'=\ol{m}^\mu,\qquad
    (\ol{m}^\mu)'=m^\mu.
\end{align}
Under this transformation, an object $\chi:\{p,q\}$ is sent to $\chi':\{-p,-q\}$.
Complex conjugation sends $\chi:\{p,q\}$ to $\ol{\chi}:\{q,p\}$.
The tetrad-compatible spin coefficients are defined as $\gamma_{abc}=e_a{}^\mu e_b{}^\nu\nabla_\mu e_{c\nu}$.
Eight out of the 12 spin coefficients have a well-defined GHP type.
These are
\begin{subequations}
    \begin{alignat}{2}
        \kappa&=-\epsilon_gl^\mu m^\nu\nabla_\mu l_\nu&\quad&:\{3,1\},\\
        \sigma&=-\epsilon_gm^\mu m^\nu\nabla_\mu l_\nu&\quad&:\{3,-1\},\\
        \rho&=-\epsilon_g\ol{m}^\mu m^\nu\nabla_\mu l_\nu&\quad&:\{1,1\},\\
        \tau&=-\epsilon_gn^\mu m^\nu\nabla_\mu l_\nu&\quad&:\{1,-1\},
    \end{alignat}
\end{subequations}
along with their primed versions $\kappa'$, $\sigma'$, $\rho'$, and $\tau'$.
We now define the GHP derivatives (acting on an object of GHP type $\{p,q\}$) as
\begin{subequations}
    \begin{gather}
        \tho\equiv l^\mu\pd_\mu-p\epsilon-q\ol{\epsilon},\quad\tho'\equiv n^\mu\pd_\mu+p\epsilon'+q\ol{\epsilon}',\\
        \eth\equiv m^\mu\pd_\mu-p\beta+q\ol{\beta}',\quad\eth'\equiv\ol{m}^\mu\pd_\mu+p\beta'-q\ol{\beta},
    \end{gather}
\end{subequations}
where the spin coefficients $\epsilon$ and $\beta$ are defined by
\begin{align}
    \beta=\frac{\epsilon_g}{2}\pa{m^\mu\ol{m}^\nu\nabla_\mu m_\nu-m^\mu n^\nu\nabla_\mu l_\nu},\qquad
    \epsilon=\frac{\epsilon_g}{2}\pa{l^\mu\ol{m}^\nu\nabla_\mu m_\nu-l^\mu n^\nu\nabla_\mu l_\nu}.
\end{align}
Given a GHP scalar $\chi:\{p,q\}$, these GHP derivatives change the GHP type in the following way:
\begin{align}
    \tho\chi:\{p+1,q+1\},\quad\tho'\chi:\{p-1,q-1\},\quad\eth\chi:\{p+1,q-1\},\quad\eth'\chi:\{p-1,q+1\}.
\end{align}

In a Ricci-flat non-accelerating spacetime of Petrov type D, and in a principal null tetrad $\{l,n,m,\ol m\}$, most of the Weyl scalars vanish:
\begin{align}
    \Psi_0=\Psi_1
    =\Psi_3
    =\Psi_4
    =0,
\end{align}
and four of the spin coefficients vanish:
\begin{align}
    \kappa=\kappa'
    =\sigma
    =\sigma'
    =0.
\end{align}

Let $\mathcal{E}$ denote the differential operator appearing in Maxwell's equations~\eqref{eq:MaxwellGaugeField}, so that
\begin{align}
    \label{eq:MaxwellEquationsMathcalE}
    (\mc{E}A)_\mu=\nabla^\nu(\nabla_\nu A_\mu-\nabla_\mu A_\nu)
    =-\epsilon_gJ_\mu.
\end{align}
We work in the test-field approximation, neglecting the stress-energy of the electromagnetic field and the matter supporting the current $J^\mu$, so that the Ricci-flat background remains fixed.

Projecting onto the null tetrad and rewriting the covariant derivatives in GHP form yields
\begin{subequations}
    \label{eq:MaxwellOperatorComponents}
    \begin{align}
        (\mathcal{E}A)_l&=2\br{(\tho-2\rho)\mathcal{T}_1-(\eth'-\tau')\mathcal{T}_0}A
        =-\epsilon_gJ_l,\\
        (\mathcal{E}A)_{n}&=2\br{(\eth-\tau)\mathcal{T}_2-(\tho'-2\rho')\mathcal{T}_1}A
        =-\epsilon_gJ_n,\\
        (\mathcal{E}A)_m&=2\br{(\eth-2\tau)\mathcal{T}_1-(\tho'-\rho')\mathcal{T}_0}A
        =-\epsilon_gJ_m,\\
        (\mathcal{E}A)_{\ol{m}}&=2\br{(\tho-\rho)\mathcal{T}_2-(\eth'-2\tau')\mathcal{T}_1}A
        =-\epsilon_gJ_{\ol{m}},
    \end{align}
\end{subequations}
where
\begin{subequations}
    \begin{align}
        \mc{T}_0A&=\epsilon_g\br{\pa{\tho-\ol{\rho}}A_m-(\eth-\ol{\tau}')A_l},\\
        \mc{T}_1A&=\frac{\epsilon_g}{2}\br{\pa{\tho+\rho-\ol{\rho}}A_n-\pa{\tho'+\rho'-\ol{\rho}'}A_l+\pa{\eth'+\tau'-\ol{\tau}}A_m-\pa{\eth+\tau-\ol{\tau}'}A_{\ol{m}}},\\
        \mc{T}_2A&=\epsilon_g\br{-\pa{\tho'-\ol{\rho}'}A_{\ol{m}}+\pa{\eth'-\ol{\tau}}A_n}.
    \end{align}
\end{subequations}
The negatives of these projections of $A$ are precisely the Maxwell scalars already defined in Eq.~\eqref{eq:MaxwellScalars}:
\begin{align}
    \label{eq:MaxwellScalarsAsProjectionsofA}
    \phi_0=-\mc{T}_0A:\{2,0\},\qquad
    \phi_1=-\mc{T}_1A:\{0,0\},\qquad
    \phi_2=-\mc{T}_2A:\{-2,0\}.
\end{align}
Using these definitions, Maxwell's equations~\eqref{eq:MaxwellOperatorComponents} may be written as a first-order coupled system for the triplet $\phi_I$,\footnote{From here on, capital Latin indices $I,J,\dots=0,1,2$ label the triplet of Maxwell scalars and the associated operators.
Repeated capital Latin indices are not summed.}
\begin{subequations}
    \label{eq:MaxwellGHP}
    \begin{align}
        (\tho-2\rho)\phi_1-(\eth'-\tau')\phi_0&=\frac{\epsilon_g}{2}J_l,\\
        (\eth-\tau)\phi_2-(\tho'-2\rho')\phi_1&=\frac{\epsilon_g}{2}J_n,\\
        (\eth-2\tau)\phi_1-(\tho'-\rho')\phi_0&=\frac{\epsilon_g}{2}J_m,\\
        (\tho-\rho)\phi_2-(\eth'-2\tau')\phi_1&=\frac{\epsilon_g}{2}J_{\ol{m}}.
    \end{align}
\end{subequations}
These equations automatically enforce current conservation:
\begin{align}
    \nabla_\mu J^\mu=-\epsilon_g\br{\pa{\tho-\rho-\ol{\rho}}J_n+\pa{\tho'-\rho'-\ol{\rho}'}J_l-\pa{\eth-\tau-\ol{\tau}'}J_{\ol{m}}-\pa{\eth'-\tau'-\ol{\tau}}J_m}
    =0.
\end{align}
Also, the scalars $\phi_0$ and $\phi_2$ are exchanged up to an overall minus sign under the prime operation \eqref{eq:PrimeTransformation}, while the middle scalar $\phi_1$ simply changes sign:
\begin{align}
    \phi_0'=-\phi_2,\qquad
    \phi_1'=-\phi_1,\qquad
    \phi_2'=-\phi_0.
\end{align}

Teukolsky \cite{Teukolsky1973,Teukolsky1974} showed that the middle scalar $\phi_1$ can be eliminated from Eqs.~\eqref{eq:MaxwellGHP}, yielding two decoupled equations for $\phi_0$ and $\phi_2$.
These correspond to the Teukolsky master equation with spin $s=+1$ and $s=-1$, respectively.
Earlier work by Fackerell and Ipser \cite{Fackerell1972} showed that one may instead eliminate either $\phi_0$ or $\phi_2$; both routes lead to the same decoupled equation for $\phi_1$.
The source term in that equation admits two equivalent forms, and the resulting equation is known as the Fackerell--Ipser equation.
Altogether, the three decoupled equations may be written as
\begin{subequations}
    \label{eq:DecoupledEquations}
    \begin{align}
        \label{eq:DecoupledEquationPhi0}
        \mc{O}_0\phi_0&=\mc{S}_0(\epsilon_gJ),\\
        \label{eq:DecoupledEquationPhi1}
        \mc{O}_1\phi_1&=\mc{S}_1(\epsilon_gJ)
        =-\mc{S}_1'(\epsilon_gJ),\\
        \label{eq:DecoupledEquationPhi2}
        \mc{O}_2\phi_2&=\mc{S}_2(\epsilon_gJ),
    \end{align}
\end{subequations}
where the second-order operators $\mc{O}_I$ are given by
\begin{subequations}
    \begin{align}
        \mc{O}_0&=\pa{\tho-2\rho-\ol{\rho}}\pa{\tho'-\rho'}-\pa{\eth-2\tau-\ol{\tau}'}\pa{\eth'-\tau'},\\
        \mc{O}_1&=(\tho-\rho-\ol{\rho})(\tho'-2\rho')-(\eth-\tau-\ol{\tau}')(\eth'-2\tau'),\\
        \mc{O}_2&=(\tho'-2\rho'-\ol{\rho}')(\tho-\rho)-(\eth'-2\tau'-\ol{\tau})(\eth-\tau),
    \end{align}
\end{subequations}
and
\begin{subequations}
    \label{eq:CurrentProjectors}
    \begin{align}
        \mc{S}_0J&=\frac{1}{2}\br{\pa{\eth-2\tau-\ol{\tau}'}J_l-\pa{\tho-2\rho-\ol{\rho}}J_m},\\
        \mc{S}_1J&=-\frac{1}{2}\br{(\tho-\rho-\ol{\rho})J_n-(\eth-\tau-\ol{\tau}')J_{\ol{m}}},\\
        \mc{S}_1'J&=-\frac{1}{2}\br{(\tho'-\rho'-\ol{\rho}')J_l-(\eth'-\tau'-\ol{\tau})J_m},\\
        \mc{S}_2J&=-\frac{1}{2}\br{(\eth'-2\tau'-\ol{\tau})J_n-(\tho'-2\rho'-\ol{\rho}')J_{\ol{m}}}.
    \end{align}
\end{subequations}
The operators $\mc{S}_1$ and $\mc{S}_1'$ are related by the prime operation defined in Eq.~\eqref{eq:PrimeTransformation}.
The operators $\mc{S}_0$ and $\mc{S}_2$ are related in the same way and satisfy $\mc{S}_0'=-\mc{S}_2$, while the operators $\mc{O}_0$ and $\mc{O}_2$ obey $\mc{O}_0'=\mc{O}_2$.
The operator $\mc{O}_1$ is invariant under this transformation (when acting on objects of GHP type $\{0,0\}$).

The equality of the two source terms in Eq.~\eqref{eq:DecoupledEquationPhi1} follows from the operator identity
\begin{align}
    \label{eq:SumOfCurrentProjectors}
    \pa{\mc{S}_1+\mc{S}_1'}(\epsilon_gV)=\frac{1}{2}\nabla_\mu V^\mu,
\end{align}
valid for any vector field $V^\mu$.
For a divergence-free vector such as the conserved current $J^\mu$, the right-hand side vanishes, and the equality $\mc{S}_1(\epsilon_gJ)=-\mc{S}_1'(\epsilon_gJ)$ of Eq.~\eqref{eq:DecoupledEquationPhi1} follows.

\subsection{Wald's reconstruction theorem}
\label{subsec:WaldTheorem}

We now turn to gauge field reconstruction.
The reconstruction formulas~\eqref{eq:GFReconstructionIRG}, \eqref{eq:GFReconstructionORG}, and \eqref{eq:GFReconstructionFI} follow from Wald's reconstruction theorem \cite{Wald1978}.
The result rests on two key operator identities.
The first is the relation
\begin{align}
    \label{eq:AdjointRelatedtoPrime}
    \mc{O}_I^\dagger=\Psi_2^{-2/3}\mc{O}_I'\Psi_2^{2/3},
\end{align}
which expresses the adjoint\footnote{Let $\mc{L}$ be any differential operator.
The adjoint of $\mc{L}$ is defined via
\begin{align}
    \label{eq:Adjoint}
    \alpha^{\mu_1\dots\mu_n}(\mc{L}\beta)_{\mu_1\dots\mu_n}&=\pa{\mc{L}^\dagger\alpha}^{\mu_1\dots\mu_{n'}}\beta_{\mu_1\dots\mu_{n'}}+\nabla_\mu s^\mu,\qquad\text{for some }s^\mu.
\end{align}
The adjoint of a product of two operators obeys $(\mathcal{U}\mathcal{V})^\dagger=\mathcal{V}^\dagger\mathcal{U}^\dagger$.
We emphasize that, under this definition, taking the adjoint does not introduce complex conjugation.}
of $\mc{O}_I$ in terms of its primed counterpart.
This identity allows us to rewrite the decoupled equations~\eqref{eq:DecoupledEquations} as
\begin{subequations}
    \begin{align}
        \mc{O}_2^\dagger\pa{\Psi_2^{-2/3}\phi_0}&=\Psi_2^{-2/3}\mc{S}_0(\epsilon_gJ),\\
        \mc{O}_1^\dagger\pa{\Psi_2^{-2/3}\phi_1}&=\Psi_2^{-2/3}\mc{S}_1(\epsilon_gJ),\\
        \mc{O}_0^\dagger\pa{\Psi_2^{-2/3}\phi_2}&=\Psi_2^{-2/3}\mc{S}_2(\epsilon_gJ),
    \end{align}
\end{subequations}
    where $\Psi_2$ is the only nonvanishing Weyl scalar of the background spacetime, and
    \begin{subequations}
        \begin{align}
            \mc{O}_0^\dagger&=(\tho'-\ol{\rho}')(\tho+\rho)-(\eth'-\ol{\tau})(\eth+\tau),\\
            \mc{O}_1^\dagger&=(\tho'+\rho'-\ol{\rho}')\tho-(\eth'+\tau'-\ol{\tau})\eth,\\
            \mc{O}_2^\dagger&=(\tho-\ol{\rho})(\tho'+\rho')-(\eth-\ol{\tau}')(\eth'+\tau').
        \end{align}
    \end{subequations}

The second key ingredient is the set of operator identities
\begin{align}
    \label{eq:DecouplingIdentities}
    \mc{S}_0\mc{E}=\mc{O}_0\mc{T}_0,\qquad
    \mc{S}_1\mc{E}=\mc{O}_1\mc{T}_1,\qquad
    \mc{S}_2\mc{E}=\mc{O}_2\mc{T}_2,
\end{align}
which hold at the operator level.
These relations may be verified directly from Eq.~\eqref{eq:MaxwellOperatorComponents}; an elegant derivation is given in the discussion leading to Eq.~(39) of \cite{Wardell2021}.
By Eq.~\eqref{eq:SumOfCurrentProjectors}, one also has
\begin{align}
    -\mc{S}_1'\mc{E}=\mc{O}_1\mc{T}_1.
\end{align}
Taking adjoints and using the self-adjointness of $\mc{E}$ gives
\begin{align}
    \label{eq:ESDaggerIdentities}
    \mc{E}\mc{S}_0^\dagger=\mc{T}_0^\dagger\mc{O}_0^\dagger,\qquad
    \mc{E}\mc{S}_1^\dagger=-\mc{E}\mc{S}_1'^\dagger
    =\mc{T}_1^\dagger\mc{O}_1^\dagger,\qquad
    \mc{E}\mc{S}_2^\dagger=\mc{T}_2^\dagger\mc{O}_2^\dagger,
\end{align}
where the vector-valued adjoint operators $\mc{S}_I^\dagger$ are given by
    \begin{subequations}
        \label{eq:AdjointDecouplingOperatorsGHP}
        \begin{align}
            \mc{S}_{0\mu}^\dagger&=\frac{1}{2}\br{m_\mu(\tho+\rho)-l_\mu(\eth+\tau)},\\
            \mc{S}_{1\mu}^\dagger&=\frac{1}{2}\pa{n_\mu\tho-\ol{m}_\mu\eth},\\
            \mc{S}_{1\mu}'^\dagger&=\frac{1}{2}\pa{l_\mu\tho'-m_\mu\eth'},\\
            \mc{S}_{2\mu}^\dagger&=-\frac{1}{2}\br{\ol{m}_\mu(\tho'+\rho')-n_\mu(\eth'+\tau')}.
        \end{align}
    \end{subequations}

Wald's theorem may now be stated as follows.
For fixed $I\in\{0,1,2\}$, let $\Phi_I:\{2I-2,0\}$ be a solution of
\begin{align}
    \label{eq:DecoupledHertzEquations}
    \mc{O}_I^\dagger\Phi_I=\epsilon_g\eta_I,
\end{align}
where $\eta_I:\{2I-2,0\}$ is some complex GHP scalar.
Then the one-form
\begin{align}
    \label{eq:GaugeFieldWaldTheorem}
    A_\mu=2\re\pa{\mc{S}_{I\mu}^\dagger\Phi_{I}}
\end{align}
satisfies Maxwell's equations \eqref{eq:MaxwellEquationsMathcalE} sourced by
\begin{align}
    \label{eq:TdaggerEta}
    J_\mu=-2\re\pa{\mc{T}_{I\mu}^\dagger\eta_I},
\end{align}
where
\begin{subequations}
    \label{eq:ProjectionOperatorsAtoPhi}
    \begin{align}
        \mc{T}_{0\mu}^\dagger&=\epsilon_g\br{l_\mu(\eth-\tau)-m_\mu(\tho-\rho)},\\
        \mc{T}_{1\mu}^\dagger&=\frac{\epsilon_g}{2}\br{l_\mu(\tho'-2\rho')-n_\mu(\tho-2\rho)-m_\mu(\eth'-2\tau')+\ol{m}_\mu(\eth-2\tau)},\\
        \mc{T}_{2\mu}^\dagger&=\epsilon_g\br{-n_\mu(\eth'-\tau')+\ol{m}_\mu(\tho'-\rho')}.
    \end{align}
\end{subequations}
Indeed, acting on Eq.~\eqref{eq:GaugeFieldWaldTheorem} with $\mc{E}$ and using Eqs.~\eqref{eq:ESDaggerIdentities}, \eqref{eq:DecoupledHertzEquations}, and \eqref{eq:TdaggerEta} yields Eq.~\eqref{eq:MaxwellEquationsMathcalE}.
Note also that, by Eq.~\eqref{eq:AdjointRelatedtoPrime}, Eq.~\eqref{eq:DecoupledHertzEquations} is equivalent to the $s=\pm1$ Teukolsky equations~\eqref{eq:DecoupledEquationPhi0} and \eqref{eq:DecoupledEquationPhi2}, or the Fackerell--Ipser equation \eqref{eq:DecoupledEquationPhi1} for appropriately weighted fields $\Psi_2^{2/3}\Phi_I$.
As in Sec.~\ref{sec:Introduction}, the fields $\Phi_I$ are called Hertz potentials and are denoted by
\begin{align}
    \Phi_0=\Phi_{\rm H},\qquad
    \Phi_1=\Phi_{\rm H}^{\rm FI},\qquad
    \Phi_2=\Phi_{\rm H}'.
\end{align}
We denote the auxiliary sources $\eta_I$ by
\begin{align}
    \eta_0=\eta^{\rm IRG},\qquad
    \eta_1=\eta^{\rm FI},\qquad
    \eta_2=\eta^{\rm ORG}.
\end{align}
For $I=0$ and $I=2$, the reconstruction formula~\eqref{eq:GaugeFieldWaldTheorem} yields the gauge fields $A_\mu^{\rm IRG}$ and $A_\mu^{\rm ORG}$ of Eqs.~\eqref{eq:GFReconstructionIRG} and \eqref{eq:GFReconstructionORG}, respectively.
For $I=1$, we may either use $\mc{S}_{1\mu}^\dagger$ or $-\mc{S}_{1\mu}'^\dagger$.
The former yields the gauge field $A_\mu^{\rm FI\text{-}ORG}$ of Eq.~\eqref{eq:GFReconstructionFIORG}, and the latter yields the gauge field $A_\mu^{\rm FI\text{-}IRG}$ of Eq.~\eqref{eq:GFReconstructionFIIRG}.
These two fields are gauge-equivalent because the adjoint of Eq.~\eqref{eq:SumOfCurrentProjectors} takes the form of a gradient when acting on scalar fields $f$ of GHP type $\{0,0\}$,
\begin{align}
    \pa{\mc{S}_{1\mu}^\dagger+\mc{S}_{1\mu}'^\dagger}f=-\frac{\epsilon_g}{2}\nabla_\mu f,
\end{align}
which in turn yields Eq.~\eqref{eq:ExplicitGaugeTransformationFIfields}.

The Maxwell scalars $\phi_I$ may be obtained by acting with the projectors $\mc{T}_I$ on the reconstructed gauge fields, according to Eq.~\eqref{eq:MaxwellScalarsAsProjectionsofA}.
For fixed $I$ and $J$, the Maxwell scalars take the form
\begin{align}
    \phi_I=-\mc{T}_I\pa{\mc{S}_{J}^\dagger\Phi_J+\ol{\mc{S}}_{J}^\dagger\ol\Phi_J}.
\end{align}
It is convenient to collect the operator products $\mc{T}_I\mc{S}_J^\dagger$ and $\mc{T}_I\ol{\mc{S}}_J^\dagger$ in matrix form, with $I=0,1,2$ labeling the rows and $J=0,1,2$ labeling the columns:
\begin{subequations}
    \begin{align}
        \mc{T}_I\mc{S}_J^\dagger=-\frac{1}{2}
        \begin{pmatrix}
            0&0&\mc{O}_2^\dagger\\
            0&-\frac{1}{2}\mc{O}_1^\dagger&0\\
            \mc{O}_0^\dagger&0&0
        \end{pmatrix},\quad
        \mc{T}_I\ol{\mc{S}}_J^\dagger=\frac{1}{2}
        \begin{pmatrix}
            \tho^2&(\eth-\ol\tau')\tho&\eth^2\\
            (\tho\eth'+\tau'\tho)&2\mc{T}_1\ol{\mc{S}}_1^\dagger&(\tho'\eth+\tau\tho')\\
            \eth'^2&(\eth'-\ol\tau)\tho'&\tho'^2
        \end{pmatrix},
    \end{align}
    where
    \begin{align}
        \mc{T}_1\ol{\mc{S}}_1^\dagger=\frac{1}{4}\br{(\tho'+\rho'-\ol{\rho}')\tho+(\eth+\tau-\ol\tau')\eth'}.
    \end{align}
\end{subequations}
The Maxwell scalars of the gauge field $A_\mu^\text{IRG}$ of Eq.~\eqref{eq:GFReconstructionIRG} are then given by
\begin{subequations}
    \label{eq:MaxwellScalarsFromHertzIRG}
    \begin{align}
        \phi_0&=-\frac{1}{2}\tho^2\ol{\Phi}_{\rm H},\\
        \phi_1&=-\frac{1}{2}\pa{\tho\eth'+\tau'\tho}\ol{\Phi}_{\rm H},\\
        \phi_2&=-\frac{1}{2}\pa{\eth'^2\ol{\Phi}_{\rm H}-\mc{O}_0^\dagger\Phi_{\rm H}},
    \end{align}
\end{subequations}
while the Maxwell scalars of the gauge field $A_\mu^\text{ORG}$ of Eq.~\eqref{eq:GFReconstructionORG} are
\begin{subequations}
    \label{eq:MaxwellScalarsFromHertzORG}
    \begin{align}
        \phi_0&=-\frac{1}{2}\pa{\eth^2\ol{\Phi}_{\rm H}'-\mc{O}_2^\dagger\Phi_{\rm H}'},\\
        \phi_1&=-\frac{1}{2}\pa{\tho'\eth+\tau\tho'}\ol{\Phi}_{\rm H}',\\
        \phi_2&=-\frac{1}{2}\tho'^2\ol{\Phi}_{\rm H}',
    \end{align}
\end{subequations}
and those of either $A_\mu^{\rm FI\text{-}IRG}$ or $A_\mu^{\rm FI\text{-}ORG}$, given in Eq.~\eqref{eq:GFReconstructionFI}, are
\begin{subequations}
    \label{eq:MaxwellScalarsFromHertzFI}
    \begin{align}
        \phi_0&=-\frac{1}{2}(\eth-\ol{\tau}')\tho\ol{\Phi}_{\rm H}^{\rm FI},\\
        \phi_1&=-\frac{1}{4}\left\{\mc{O}_1^\dagger\Phi_{\rm H}^{\rm FI}+\br{(\tho'+\rho'-\ol{\rho}')\tho+(\eth+\tau-\ol{\tau}')\eth'}\ol{\Phi}_{\rm H}^{\rm FI}\right\},\\
        \phi_2&=-\frac{1}{2}(\eth'-\ol{\tau})\tho'\ol{\Phi}_{\rm H}^{\rm FI}.
    \end{align}
\end{subequations}

\subsection{Teukolsky--Starobinsky identities}
\label{subsec:TSI_GHP}

We next discuss the Teukolsky--Starobinsky identities.
In vacuum---that is, when $J^\mu=0$---Maxwell's equations \eqref{eq:MaxwellGHP} may be combined to yield a set of relations between the scalars $\phi_0$ and $\phi_2$ known as the Teukolsky--Starobinsky identities (TSI).
Three of these identities are second-order differential relations, which we refer to as the TSI in first form:
\begin{subequations}
    \label{eq:TSIGHP}
    \begin{align}
        \label{eq:TSI1}
        \eth'^2\Psi_2^{-2/3}\phi_0&=\tho^2\Psi_2^{-2/3}\phi_2,\\
        \label{eq:TSI2}
        \tho'^2\Psi_2^{-2/3}\phi_0&=\eth^2\Psi_2^{-2/3}\phi_2,\\
        \label{eq:TSI3}
        (\tho'\eth'+\ol{\tau}\tho')\Psi_2^{-2/3}\phi_0&=(\tho\eth+\ol{\tau}'\tho)\Psi_2^{-2/3}\phi_2.
    \end{align}
\end{subequations}
In addition, there are two fourth-order relations, which we refer to as the TSI in second form:
\begin{subequations}
    \begin{align}
        \tho^2\ol{\Psi}_2^{-2/3}\tho'^2\Psi_2^{-2/3}\phi_0&=\eth^2\ol{\Psi}_2^{-2/3}\eth'^2\Psi_2^{-2/3}\phi_0,\\
        \tho'^2\ol{\Psi}_2^{-2/3}\tho^2\Psi_2^{-2/3}\phi_2&=\eth'^2\ol{\Psi}_2^{-2/3}\eth^2\Psi_2^{-2/3}\phi_2.
    \end{align}
\end{subequations}
There are also identities relating the middle scalar $\phi_1$ to $\phi_0$ and $\phi_2$; see, for example, Eq.~(5.62) of \cite{AksteinerThesis}.
Further second-order identities can be derived by acting on Maxwell's equations~\eqref{eq:MaxwellGHP} with GHP derivatives.
For example,
\begin{subequations}
    \label{eq:MixedTSIGHP}
    \begin{align}
        \tho^2\Psi_2^{-2/3}\phi_1&=\tho(\eth'+\tau')\Psi_2^{-2/3}\phi_0,\\
        \tho'^2\Psi_2^{-2/3}\phi_1&=\tho'(\eth+\tau)\Psi_2^{-2/3}\phi_2.
    \end{align}
\end{subequations}
In the presence of sources, the TSI acquire additional terms involving the tetrad components of the current.
In particular, Eqs.~\eqref{eq:TSI1} and \eqref{eq:TSI2} become
\begin{subequations}
    \label{eq:NonVacuumTSI}
    \begin{align}
        \label{eq:NonVacuumTSI1}
        \eth'^2\Psi_2^{-2/3}\phi_0+\frac{\epsilon_g}{2}\Psi_2^{1/3}\tho\pa{\frac{J_{\ol m}}{\Psi_2}}&=\tho^2\Psi_2^{-2/3}\phi_2-\frac{\epsilon_g}{2}\Psi_2^{1/3}\eth'\pa{\frac{J_l}{\Psi_2}},\\
        \label{eq:NonVacuumTSI2}
        \tho'^2\Psi_2^{-2/3}\phi_0+\frac{\epsilon_g}{2}\Psi_2^{1/3}\tho'\pa{\frac{J_m}{\Psi_2}}&=\eth^2\Psi_2^{-2/3}\phi_2-\frac{\epsilon_g}{2}\Psi_2^{1/3}\eth\pa{\frac{J_n}{\Psi_2}},
    \end{align}
    while Eq.~\eqref{eq:TSI3} takes the form
    \begin{align}
        (\tho'\eth'+\ol\tau\tho')\Psi_2^{-2/3}\phi_0-(\tho\eth+\ol\tau'\tho)\Psi_2^{-2/3}\phi_2=\,&-\frac{\epsilon_g}{2}\big[\tho'\pa{\Psi_2^{-2/3}J_l}+\tho\pa{\Psi_2^{-2/3}J_n}\notag\\
        &-(\tau'-\ol\tau)\Psi_2^{-2/3}J_m-(\tau-\ol\tau')\Psi_2^{-2/3}J_{\ol m}\big].
    \end{align}
\end{subequations}
Similarly, the second-order relations connecting $\phi_1$ with $\phi_0$ and $\phi_2$ become
\begin{subequations}
    \begin{align}
        \tho^2\Psi_2^{-2/3}\phi_1&=\tho(\eth'+\tau')\Psi_2^{-2/3}\phi_0+\frac{\epsilon_g}{2}\tho\pa{\Psi_2^{-2/3}J_l},\\
        \tho'^2\Psi_2^{-2/3}\phi_1&=\tho'(\eth+\tau)\Psi_2^{-2/3}\phi_2-\frac{\epsilon_g}{2}\tho'\pa{\Psi_2^{-2/3}J_n}.
    \end{align}
\end{subequations}
One may still obtain fourth-order non-vacuum identities by combining Eqs.~\eqref{eq:NonVacuumTSI1} and \eqref{eq:NonVacuumTSI2}.
We omit these here for the sake of brevity.

\subsection{Application to the Kerr black hole}
\label{subsec:GHPelectrodynamics_Kerr}

We now specialize the results of this appendix to the Kerr geometry in Boyer--Lindquist coordinates and relate them to the formulas quoted in the main text.
The spin coefficients of the Kinnersley tetrad \eqref{eq:KinnersleyTetrad} are
\begin{subequations}
    \begin{gather}
        \rho=-\frac{1}{\zeta},\qquad
        \rho'=\frac{\Delta}{2\zeta\Sigma},\qquad
        \tau=-\frac{ia\sin{\theta}}{\sqrt{2}\Sigma},\qquad
        \tau'=-\frac{ia\sin{\theta}}{\sqrt{2}\zeta^2},\\
        \beta=\frac{\cot{\theta}}{2\sqrt{2}\,\ol{\zeta}},\qquad
        \beta'=\frac{\cot{\theta}-\frac{2ia\sin{\theta}}{\zeta}}{2\sqrt{2}\zeta},\qquad
        \epsilon=0,\qquad
        \epsilon'=\frac{\frac{\Delta}{\zeta}-\pa{r-M}}{2\Sigma},
    \end{gather}
\end{subequations}
with all the other coefficients zero.
The only non-zero background Weyl scalar is
\begin{align}
    \Psi_2=-M\zeta^{-3}.
\end{align}
We also write the GHP derivatives acting on an object $f$ of GHP type $\{p,q\}$:
\begin{subequations}
    \begin{align}
        \tho f&=l^\mu\pd_\mu f,\\
        \tho'f&=A_{p,q}^{-1}n^\mu\pd_\mu\pa{A_{p,q}f},\quad
        A_{p,q}=(\Delta/\Sigma)^{(p+q)/2}(\bar{\zeta}/\zeta)^{(p-q)/2},\\
        \eth f&=\br{m^\mu\pd_\mu-\frac{1}{\sqrt{2}\,\ol{\zeta}}\pa{\frac{p-q}{2}\cot{\theta}+q\pd_\theta\log\ol{\zeta}}}f,\\
        \eth'f&=\br{\ol{m}^\mu\pd_\mu-\frac{1}{\sqrt{2}\zeta}\pa{-\frac{p-q}{2}\cot{\theta}+p\pd_\theta\log\zeta}}f.
    \end{align}
\end{subequations}

Substituting these expressions into the GHP formulas gives the following results:
\begin{itemize}
    \item Maxwell's equations in GHP form \eqref{eq:MaxwellGHP} reduce to Eq.~\eqref{eq:NonVacuumMaxwell}.
    \item The decoupled equations \eqref{eq:DecoupledEquations} reduce to the Teukolsky master equation \eqref{eq:TME} with $s=\pm1$ and the Fackerell--Ipser equation \eqref{eq:FackerellIpser}.
    The Kerr forms of the decoupling operators \eqref{eq:CurrentProjectors} are given in Eq.~\eqref{eq:DecouplingS}.
    \item The reconstruction operators \eqref{eq:AdjointDecouplingOperatorsGHP} take the Kerr forms given in Eq.~\eqref{eq:SdaggerKerr}.

    \item Specializing Eqs.~\eqref{eq:MaxwellScalarsFromHertzIRG}, \eqref{eq:MaxwellScalarsFromHertzORG}, and \eqref{eq:MaxwellScalarsFromHertzFI} to Kerr and using Eq.~\eqref{eq:DecoupledHertzEquations} yields the relations \eqref{eq:IRGPotentialNonVacuum}, \eqref{eq:ORGPotentialNonVacuum}, and \eqref{eq:FackerellIpserPotentialNonVacuum} between the Maxwell scalars and the Hertz potentials.
    Setting $\eta^{\rm IRG}=\eta^{\rm ORG}=\eta^{\rm FI}=0$ then gives the vacuum relations \eqref{eq:IngoingPotential}, \eqref{eq:OutgoingPotential}, and \eqref{eq:FackerellIpserPotential}.

    \item The vacuum Teukolsky--Starobinsky identities \eqref{eq:TSIGHP} and \eqref{eq:MixedTSIGHP} reduce to Eqs.~\eqref{eq:TeukolskyStarobinskyIdentities} and \eqref{eq:TSIKerr102}, respectively.
    In the presence of sources, the identities \eqref{eq:NonVacuumTSI} relating $\phi_0$ and $\phi_2$ take the explicit form
    \begin{subequations}
        \begin{align}
            l^2\pa{\zeta^2\phi_2}-\frac{1}{2}\mc{L}_0\mc{L}_1\phi_0&=\frac{\epsilon_g}{2\zeta}\br{l\pa{\zeta^3J_{\ol m}}+\frac{1}{\sqrt{2}}\mc{L}_0\pa{\zeta^2J_l}},\\
            \frac{1}{2}\ol{\mc{L}}_0\ol{\mc{L}}_1\pa{\zeta^2\phi_2}-\Delta\pa{\frac{\Sigma}{\Delta}n}^2\Delta\phi_0&=\frac{\epsilon_g}{2\zeta}\br{\Sigma n(\zeta\Sigma J_m)+\frac{1}{\sqrt{2}}\ol{\mc{L}}_0\pa{\Sigma\zeta^2J_n}},
        \end{align}
        \begin{align}
            \frac{1}{\sqrt{2}}\bigg[\frac{\Sigma}{\Delta}\bigg(n\frac{1}{\ol\zeta}\mc{L}_1&+\frac{ia\sin{\theta}}{\ol\zeta^2}n\bigg)\Delta\phi_0-\pa{l\frac{1}{\ol\zeta}\ol{\mc{L}}_1+\frac{ia\sin{\theta}}{\ol\zeta^2}l}\zeta^2\phi_2\bigg]\\
            &=-\frac{\epsilon_g}{2}\br{\frac{\Sigma}{\Delta}n\pa{\frac{\Delta\zeta^2}{\Sigma}J_l}+l\pa{\zeta^2J_n}+\frac{2iar\sin{\theta}}{\sqrt{2}\Sigma}\zeta^2\pa{\frac{J_m}{\zeta}+\frac{J_{\ol{m}}}{\ol{\zeta}}}}.\notag
        \end{align}
    \end{subequations}

    \item The adjoint projection operators \eqref{eq:ProjectionOperatorsAtoPhi} take the Kerr forms given in \eqref{eq:AdjointProjectionOperators}.
    \item The source terms for the Hertz potentials in Table~\ref{tab:SourceTermsHertzPotentials} follow from specializing Eq.~\eqref{eq:DecoupledHertzEquations} to Kerr.
\end{itemize}

\section{Identity relating the principal null monopole and the charge of a current}
\label{app:IdentityPNMandCharge}

In this appendix, we derive the following identity relating the principal null monopole of a current $J$ of compact radial support to its electric charge:
\begin{align}
    \label{eq:IdentityPNMandCharge}
    P^{(0)}[J](t,r)&=\frac{\epsilon_g}{2\pi}\bigg[\frac{r^2+a^2}{\Delta(r)}\pd_t^2q[J](t,r)-\pd_r\pa{\frac{\Delta(r)\pd_rq[J](t,r)}{r^2+a^2}}\bigg]\notag\\
    &\quad+\frac{a}{\sqrt{2}\pi}\pd_r\br{\frac{\Delta(r)}{r^2+a^2}\int_{S^2}\ed\Omega\,\sin{\theta}\im\pa{\ol{\zeta}J_m}}.
\end{align}
This identity shows that on Kerr ($a\neq0$), the vanishing of the charge $q[J](t,r)$ does not necessarily imply the vanishing of the principal null monopole.
In Schwarzschild or flat spacetime ($a=0$), however, $P^{(0)}[J](t,r)=0$ if and only if $q[J](t,r)=0$.\footnote{Indeed, necessity follows trivially from Eq.~\eqref{eq:IdentityPNMandCharge}.
To prove sufficiency, note that if $P^{(0)}[J](t,r)=0$, then Eq.~\eqref{eq:IdentityPNMandCharge} becomes the wave equation
\begin{align}
    \pa{-\pd_t^2+\pd_{r_*}^2}q[J](t,r)=0.
\end{align}
The general solution is $q[J](t,r)=q_1(t-r_*)+q_2(t+r_*)$, where $q_1$ and $q_2$ are any smooth functions.
Since $J$ vanishes outside $r_1<r<r_2$ for $r_1>r_+$, we have $q[J](t,r)=0$ for $r_+<r<r_1$.
Therefore, $q_1(t-r_*)+q_2(t+r_*)=0$ in the same interval.
We can differentiate this equation with respect to $t$ and $r_*$, which yields two equations written compactly as $q_1'(t-r_*)\pm q_2'(t+r_*)=0$.
Adding and subtracting these equations yields $q_1'=q_2'=0$ for every argument and thus $q_1$ and $q_2$ are constant.
Therefore $q[J](t,r)=0$ for all $r>r_+$ and for all $t$.}

We begin the derivation by rewriting the definition of the principal null monopole \eqref{eq:PrincipalNullMonopole} in the following form
\begin{align}
    P^{(0)}[J](t,r)&=\frac{1}{2\pi}\int_{S^2}\ed\Omega\br{l(\Sigma J_n)-\frac{\Sigma}{\Delta}n(\Delta J_l)}\notag\\
    \label{eq:PNMAppC}
    &=\frac{1}{2\pi}\br{\frac{r^2+a^2}{\Delta}\pd_t\int_{S^2}\ed\Omega\pa{\Sigma J_n-\frac{1}{2}\Delta J_l}+\pd_r\int_{S^2}\ed\Omega\pa{\Sigma J_n+\frac{1}{2}\Delta J_l}}.
\end{align}
Now, identically,
\begin{subequations}
    \begin{align}
        \label{eq:JrAppC}
        \Sigma J_n-\frac{1}{2}\Delta J_l&=-\epsilon_g\Sigma J^r,\\
        \label{eq:PlusCombinationAppC}
        \Sigma J_n+\frac{1}{2}\Delta J_l&=\epsilon_g\Delta\pa{-J^t+a\sin^2{\theta} J^\phi}
        =-\frac{\epsilon_g\Delta}{r^2+a^2}\Sigma J^t+\frac{\sqrt{2}a\Delta}{r^2+a^2}\sin{\theta}\im\pa{\ol{\zeta}J_m}.
    \end{align}
\end{subequations}
Integrating the conservation equation $\nabla_\mu J^\mu=0$ over the region $r_+<r'<r$ gives
\begin{align}
    \int_{S^2}\ed\Omega\,\Sigma J^r=-\pd_tq[J](t,r),
\end{align}
and thus the integral of Eq.~\eqref{eq:JrAppC} is
\begin{align}
    \label{eq:IntAppC}
    \int_{S^2}\ed\Omega\pa{\Sigma J_n-\frac{1}{2}\Delta J_l}=\epsilon_g\pd_tq[J](t,r).
\end{align}
Inserting Eqs.~\eqref{eq:PlusCombinationAppC} and \eqref{eq:IntAppC} into Eq.~\eqref{eq:PNMAppC} and using
\begin{align}
    \pd_rq[J](t,r)=\int_{S^2}\ed\Omega\,\Sigma J^t,
\end{align}
we finally obtain Eq.~\eqref{eq:IdentityPNMandCharge}.

\section{Compatibility conditions of the FI channel}
\label{app:ExistenceCondition}

In this appendix we show that not every conserved current $J$ admits an FI auxiliary source, i.e., a complex scalar $\eta^{\rm FI}$ that reproduces $J$ through the action of the adjoint projection operator $\mc{T}_{1\mu}^\dagger$, as in the middle equation of Eq.~\eqref{eq:TdaggerEtaKerr}.
To this end, we derive a set of necessary compatibility conditions on $J$ that do not follow from current conservation alone.
These conditions suffice to establish the obstruction of interest here, and we leave open the question of finding necessary and sufficient conditions for a current $J$ to admit an FI auxiliary source.

Unlike the adjoint projection operators of the IRG and ORG channels, $\mc{T}_{1\mu}^\dagger$ has no identically vanishing tetrad components; see Eq.~\eqref{eq:T1dagger}.
Its components therefore do not impose algebraic restrictions on $J$ analogous to those in the IRG and ORG channels, given in Eq.~\eqref{eq:RadiationGaugeCurrentConstraints}.
To determine the FI compatibility conditions, we expand the source $\eta^{\rm FI}$ and the components of the current $J$ in Fourier modes and explore the first-order system.

Let $J$ be a smooth current, and suppose that it admits an auxiliary source $\eta^{\rm FI}$.
The Fourier expansions of the tetrad components of $J$ and of $\eta^{\rm FI}$ are
\begin{subequations}
    \begin{align}
        \label{eq:TetradComponentsFourier}
        J_a(t,r,\theta,\phi)&=\sum_{m=-\infty}^\infty\int_{\mathbb{R}}\frac{\ed\omega}{2\pi}J_{a,\omega m}(r,\theta)e^{-i\omega t+im\phi},\\
        \eta^{\rm FI}(t,r,\theta,\phi)&=\sum_{m=-\infty}^\infty\int_{\mathbb{R}}\frac{\ed\omega}{2\pi}\eta_{\omega m}(r,\theta)e^{-i\omega t+im\phi},
    \end{align}
\end{subequations}
where $a\in\{l,n,m,\ol{m}\}$.
Current conservation, $\nabla_\mu J^\mu=0$, implies that each mode in Eq.~\eqref{eq:TetradComponentsFourier} obeys
\begin{align}
    \label{eq:CurrentConservationModeLevel}
    \msc{D}_0^\dagger\pa{\Delta J_{l,\omega m}}-2\msc{D}_0\pa{\Sigma J_{n,\omega m}}+\sqrt{2}\msc{L}_1^\dagger\pa{\zeta J_{\ol{m},\omega m}}+\sqrt{2}\msc{L}_1\pa{\ol{\zeta}J_{m,\omega m}}=0.
\end{align}

The map from $\eta^{\rm FI}$ to $J$, namely the middle equation in Eq.~\eqref{eq:TdaggerEtaKerr}, implies a set of four coupled first-order equations for the mode $\eta_{\omega m}$ and the complex conjugate of the opposite mode, $\ol{\eta}_{\omega m}$:
\begin{subequations}
    \label{eq:EtaFIModeEquations}
    \begin{align}
        J_{l,\omega m}&=-\frac{1}{2}\br{\frac{\msc{D}_0\pa{\zeta^2\eta_{\omega m}}}{\zeta^2}+\frac{\msc{D}_0\pa{\ol{\zeta}^2\ol{\eta}_{\omega m}}}{\ol{\zeta}^2}},\\
        \frac{\Sigma}{\Delta}J_{n,\omega m}&=-\frac{1}{4}\br{\frac{\msc{D}_0^\dagger\pa{\zeta^2\eta_{\omega m}}}{\zeta^2}+\frac{\msc{D}_0^\dagger\pa{\ol{\zeta}^2\ol{\eta}_{\omega m}}}{\ol{\zeta}^2}},\\
        \ol{\zeta}J_{m,\omega m}&=-\frac{1}{2\sqrt{2}}\br{\frac{\msc{L}_0^\dagger\pa{\zeta^2\eta_{\omega m}}}{\zeta^2}-\frac{\msc{L}_0^\dagger\pa{\ol{\zeta}^2\ol{\eta}_{\omega m}}}{\ol{\zeta}^2}},\\
        \zeta J_{\ol{m},\omega m}&=+\frac{1}{2\sqrt{2}}\br{\frac{\msc{L}_0\pa{\zeta^2\eta_{\omega m}}}{\zeta^2}-\frac{\msc{L}_0\pa{\ol{\zeta}^2\ol{\eta}_{\omega m}}}{\ol{\zeta}^2}}.
    \end{align}
\end{subequations}
The operators $\msc{D}_0$ and $\msc{L}_0$ were defined in Eqs.~\eqref{eq:Dn} and \eqref{eq:Ln}, respectively.
The first two equations may be combined to eliminate the radial derivatives, while the last two equations may be combined to eliminate the angular derivatives.
This gives
\begin{subequations}
    \label{eq:EtaFICombinedSystem}
    \begin{align}
        \Delta J_{l,\omega m}-2\Sigma J_{n,\omega m}&=iK\pa{\eta_{\omega m}+\ol{\eta}_{\omega m}},\\
        \sqrt{2}\pa{\zeta J_{\ol{m},\omega m}+\ol{\zeta}J_{m,\omega m}}&=Q\pa{\eta_{\omega m}-\ol{\eta}_{\omega m}},
    \end{align}
\end{subequations}
where the potentials $K$ and $Q$ were defined in
Eqs.~\eqref{eq:Potentials} and \eqref{eq:Ln}, respectively.
We immediately see that for the stationary, axisymmetric mode $(\omega=m=0)$, which has $K=Q=0$, both right-hand sides vanish.
In this case, Eq.~\eqref{eq:EtaFICombinedSystem} implies
\begin{align}
    \frac{1}{2}J_{l,00}=\frac{\Sigma}{\Delta}J_{n,00},\qquad
    \zeta J_{\ol{m},00}=-\ol{\zeta}J_{m,00}.
\end{align}
In terms of the Boyer--Lindquist components of $J$, these conditions become exactly
\begin{align}
    J_{00}^r=J_{00}^{\theta}
    =0.
\end{align}
This means that a stationary and axisymmetric current (or the $\omega=m=0$ mode thereof) with a nonzero radial or polar component does not admit an FI auxiliary source.\footnote{Here we have assumed that $\eta^{\rm FI}$ is bounded in time.
Otherwise, a source $\eta^{\rm FI}$ proportional to $t$ could recover a stationary current $J^\mu$ through the middle equation in Eq.~\eqref{eq:TdaggerEtaKerr}.
Indeed, the Fourier transform of $t$ is $-2\pi i\delta'(\omega)$, which, upon multiplication by $\omega$ in Eq.~\eqref{eq:EtaFICombinedSystem}, yields a stationary contribution by virtue of $\omega\delta'(\omega)=-\delta(\omega)$.}

We now focus on modes for which $K\neq0$ and $Q\neq0$.
We combine the two relations in Eq.~\eqref{eq:EtaFICombinedSystem} to solve for $\eta_{\omega m}$ algebraically:
\begin{align}
    \eta_{\omega m}=-\frac{i}{2K}\pa{\Delta J_{l,\omega m}-2\Sigma J_{n,\omega m}}+\frac{1}{\sqrt{2}Q}\pa{\zeta J_{\ol{m},\omega m}+\ol{\zeta}J_{m,\omega m}}.
\end{align}
Substituting this result back into the first-order system \eqref{eq:EtaFIModeEquations} yields two independent differential compatibility conditions on the modes of the current:
\begin{subequations}
    \begin{align}
        \msc{D}_0\br{\frac{\Sigma}{K}\pa{\frac{\Delta}{2}J_{l,\omega m}-\Sigma J_{n,\omega m}}}-\frac{\sqrt{2}a\cos{\theta}}{Q}\pa{\zeta J_{\ol{m},\omega m}+\ol{\zeta}J_{m,\omega m}}+i\Sigma J_{l,\omega m}&=0,\\
        \msc{L}_0^\dagger\br{\frac{\Sigma}{2Q}\pa{\zeta J_{\ol{m},\omega m}+\ol{\zeta}J_{m,\omega m}}}+\frac{\sqrt{2}ar\sin{\theta}}{K}\pa{\frac{\Delta}{2}J_{l,\omega m}-\Sigma J_{n,\omega m}}+\Sigma\ol{\zeta}J_{m,\omega m}&=0.
    \end{align}
\end{subequations}
These mode-by-mode conditions are therefore necessary for a current $J$ to admit an auxiliary source $\eta^{\rm FI}$.
One can combine these conditions to recover the mode form of current conservation \eqref{eq:CurrentConservationModeLevel}.
Indeed, multiplying the first equation by $K$ and the second by $\sqrt{2}Q$ and adding them yields Eq.~\eqref{eq:CurrentConservationModeLevel}.

\section{Green's functions of the Teukolsky and Fackerell--Ipser equations}
\label{app:GreensFunctions}

In this appendix we study the Green's functions of the Teukolsky and Fackerell--Ipser equations.
We review the known results for the Teukolsky equation in Sec.~\ref{subsec:GreenTeukolsky}.
Our review follows Sec.~II of \cite{Casals2016} but uses our conventions and those of \cite{Berens2024}.
Then, in Sec.~\ref{subsec:FackerellIpserGreen}, we present, for the first time, a Green's function for the stationary and axisymmetric Fackerell--Ipser equation.

\subsection{Green's function for the Teukolsky equation}
\label{subsec:GreenTeukolsky}

A Green's function $G^{(s)}(x,x')$ for the spin-$s$ Teukolsky equation is a solution of Eq.~\eqref{eq:TME} sourced by
\begin{align}
    T^{(s)}=\frac{\delta(t-t')\delta(r-r')\delta(\cos{\theta}-\cos{\theta'})\delta(\phi-\phi')}{4\pi\Sigma(r,\theta)}.
\end{align}
The \textit{retarded} Green's function describes the response to this source in the absence of radiation incident from either past null infinity $\msc{I}^-$ or the past event horizon $\msc{H}^-$.
Accordingly, we require purely ingoing waves at the horizon and purely outgoing waves at infinity.

These boundary conditions dictate the choice of homogeneous radial solutions entering the Green's function.
Recall that the ``in" and ``out" modes introduced in Eq.~\eqref{eq:RadialModes} are characterized by their asymptotic behavior at the horizon, where they are purely ingoing and purely outgoing, respectively; see Eq.~\eqref{eq:HorizonBehavior}.
Similarly, the ``up" and ``down" modes are characterized by their asymptotic behavior at infinity, where they are purely outgoing and purely ingoing, respectively; see Eq.~(G.14) of \cite{Berens2024}.\footnote{Unlike the ``in" and ``out" modes, the ``up" and ``down" modes are not known to admit explicit representations in terms of $\HeunC$.
They do, however, admit analytic representations in terms of MST series \cite{Mano1996,Berens2026pending}.}
The boundary behavior of all four modes is illustrated in Fig.~1 of \cite{Pound2022}.

Thus, the boundary conditions for a retarded Green's function select the ``in" mode for $r<r'$ and the ``up" mode for $r>r'$.
Matching these modes across the source yields the familiar factorized form of the retarded Green's function,
\begin{align}
    \label{eq:TMEGreensFunction}
    G^{(s)}(x,x')=-\frac{\Delta^s(r')}{4\pi^2}\sum_{\ell=|s|}^\infty\sum_{m=-\ell}^\ell\int_{-\infty+i0}^{\infty+i0}\ed\omega\,e^{-i\omega(t-t')+im(\phi-\phi')}g_{\omega\ell m}(r,\theta,r',\theta'),
\end{align}
where
\begin{align}
    g_{\omega\ell m}(r,\theta,r',\theta')=\frac{\hat{R}_{\omega\ell m}^{(s)\,\rm{in}}(r_<)\hat{R}_{\omega\ell m}^{(s)\,\rm{up}}(r_>)}{W_{\omega\ell m}^{(s)}}\frac{\hat{S}_{\omega\ell m}^{(s)}(\theta)\hat{S}_{\omega\ell m}^{(s)}(\theta')}{I_{\omega\ell m}^{(s)}}.
\end{align}
Here $r_<=\min\{r,r'\}$ and $r_>=\max\{r,r'\}$, while
\begin{align}
    I_{\omega\ell m}^{(s)}=\int_0^\pi\ed\theta\sin{\theta}\,\br{\hat{S}_{\omega\ell m}^{(s)}(\theta)}^2,\qquad
    W_{\omega\ell m}^{(s)}=\Delta^{s+1}\br{\hat{R}_{\omega\ell m}^{(s)\,\rm{in}}\pd_r\hat{R}_{\omega\ell m}^{(s)\,\rm{up}}-\hat{R}_{\omega\ell m}^{(s)\,\rm{up}}\pd_r\hat{R}_{\omega\ell m}^{(s)\,\rm{in}}}
\end{align}
are the angular normalization constant and the weighted radial Wronskian, respectively.
The latter is independent of $r$.

A remarkable simplification occurs for stationary and axisymmetric sources.
In this case, the Teukolsky master equation \eqref{eq:TME} reduces to
\begin{align}
    \label{eq:StataxiTME}
    \mc{T}^{(s)}\Psi^{(s)}=\br{-\Delta^{-s}\pd_r\pa{\Delta^{s+1}\pd_r}-\frac{1}{\sin{\theta}}\pd_\theta\pa{\sin{\theta}\pd_\theta}+\pa{\frac{s^2}{\tan^2{\theta}}-s}}\Psi^{(s)}(r,\theta)
    =4\pi\Sigma T^{(s)}(r,\theta).
\end{align}
Linet \cite{Linet1979New} showed that the Green's function of this equation admits a remarkably simple representation as a single integral of elementary functions.
In our conventions, the Green's function that is regular at the horizon and vanishes at infinity is given by
\begin{align}
    \label{eq:StataxiTMEGreen}
    G^{(s)}(r,\theta,r',\theta')&=\frac{\Delta(r)^{\frac{|s|-s}{2}}\Delta(r')^{\frac{|s|+s}{2}}}{2\pi}\pa{\sin{\theta}\sin{\theta'}}^{|s|}\int_0^\pi\ed\alpha\frac{\sin^{2|s|}{\alpha}}{\br{\mc{R}(r,\theta,r',\theta';\alpha)}^{2|s|+1}},
\end{align}
where
\begin{align}
    \mc{R}^2(r,\theta,r',\theta';\alpha)=(r-M)^2&+(r'-M)^2-2(r-M)(r'-M)\cos{\theta}\cos{\theta'}\notag\\
    &-\pa{M^2-a^2}\pa{\sin^2{\theta}+\sin^2{\theta'}}-2\sqrt{\Delta(r)\Delta(r')}\sin{\theta}\sin{\theta'}\cos{\alpha}.
\end{align}
Equation \eqref{eq:StataxiTMEGreen} is equivalent to Eqs.~(10) and (11) of \cite{Linet1979New}, and the function $G^{(s)}(r,\theta,r',\theta')$ solves the stationary and axisymmetric Teukolsky equation \eqref{eq:StataxiTME} sourced by
\begin{align}
    T^{(s)}(r,\theta)=\frac{\delta(r-r')\delta(\cos{\theta}-\cos{\theta'})}{4\pi\Sigma(r,\theta)}.
\end{align}
As we show next, Linet's result for $s=-1$ also provides the key to constructing the Green's function for the stationary and axisymmetric Fackerell--Ipser equation.

\subsection{Green's function for the stationary and axisymmetric Fackerell--Ipser equation}
\label{subsec:FackerellIpserGreen}

The mode expansion \eqref{eq:TMEGreensFunction} of the Teukolsky Green's function relies crucially on the separability of the Teukolsky master equation \eqref{eq:TME}.
No analogous separation is known for the Fackerell--Ipser equation \eqref{eq:FackerellIpser}.
However, recall that in vacuum gauge field reconstruction, the middle scalar $\phi_1$ can be obtained from the $s=-1$ Hertz potential $\Phi_{\rm H}$ via Eq.~\eqref{eq:IngoingPotential1}.
The key observation is that this formula defines a differential map from solutions of the homogeneous $s=-1$ Teukolsky equation \eqref{eq:TME} to solutions of the homogeneous Fackerell--Ipser equation \eqref{eq:FackerellIpser}.
As we show below for stationary and axisymmetric sources, this map allows us to construct a Green's function for the Fackerell--Ipser equation directly from Linet's Green's function for the $s=-1$ Teukolsky equation.
To our knowledge, this result is new.

In the stationary and axisymmetric case, the Fackerell--Ipser equation \eqref{eq:FackerellIpser} reduces to
\begin{align}
    \label{eq:StataxiFIE}
    \mc{F}^{\rm FI}\Phi^{\rm FI}\equiv\br{-\pd_r\pa{\Delta\pd_r}-\frac{1}{\sin{\theta}}\pd_\theta\pa{\sin{\theta}\pd_\theta}-\frac{2M\Sigma}{\zeta^3}}\Phi^{\rm FI}(r,\theta)=4\pi\Sigma T^{\rm FI}(r,\theta).
\end{align}
A Green's function for this equation is
\begin{align}
    \label{eq:StataxiFIEGreen}
    G^{\rm FI}(r,\theta,r',\theta')={}&-\frac{(r_*-r_*')\Theta(r-r')}{2\zeta\zeta'}+\br{\pa{\pd_r-\frac{1}{\zeta}}(\pd_\theta+\cot{\theta})-\frac{ia\sin{\theta}}{\zeta}\pd_r}\Psi^{(-1)}(r,\theta;r',\theta'),
\end{align}
where $r_*$ is the tortoise coordinate \eqref{eq:TortoiseCoordinate}, and
\begin{align}
    \label{eq:TeukolskyFieldforFIGreen}
    \Psi^{(-1)}(r,\theta;r',\theta')=\int_{r'}^\infty\ed\tilde{r}\int_0^\pi\ed\tilde{\theta}\,\frac{G^{(-1)}(r,\theta,\tilde{r},\tilde{\theta})}{2\zeta'}
    \begin{cases}
        -(\tilde{r}+ia)(1-\cos{\tilde{\theta}}),\quad 0\leq\tilde{\theta}<\theta',\\
        +(\tilde{r}-ia)(1+\cos{\tilde{\theta}}),\quad\theta'<\tilde{\theta}\leq\pi.
    \end{cases}
\end{align}
Here $G^{(-1)}(r,\theta,\tilde{r},\tilde{\theta})$ is the Green's function of the $s=-1$ Teukolsky equation \eqref{eq:StataxiTME}, given explicitly in Eq.~\eqref{eq:StataxiTMEGreen}.
Indeed, one can directly check that
\begin{align}
    \label{eq:FIEPointSource}
    \br{-\pd_r\pa{\Delta\pd_r}-\frac{1}{\sin{\theta}}\pd_\theta\pa{\sin{\theta}\pd_\theta}-\frac{2M\Sigma}{\zeta^3}}G^{\rm FI}(r,\theta,r',\theta')=\delta(r-r')\delta(\cos{\theta}-\cos{\theta'}).
\end{align}
This Green's function is smooth at the horizon and approaches the constant $-1/(2\zeta')$ at spatial infinity.

We now derive this result.
Recall that Eq.~\eqref{eq:IngoingPotential1} gives the Maxwell scalar $\zeta\phi_1$ of a gauge field $A_\mu^{\rm IRG}$ reconstructed via the Hertz potential $\Phi_{\rm H}$, which itself is a homogeneous solution of the $s=-1$ Teukolsky equation \eqref{eq:TME}.
Outside of the context of the gauge field reconstruction problem, this equation can be regarded as a map from solutions of the $s=-1$ Teukolsky equation \eqref{eq:TME} to solutions of the Fackerell--Ipser equation \eqref{eq:FackerellIpser}.
In stationarity and axisymmetry, this map takes the form
\begin{align}
    \label{eq:FImap}
    \Psi^{\rm FI}(r,\theta)=\br{\pa{\pd_r-\frac{1}{\zeta}}(\pd_\theta+\cot{\theta})-\frac{ia\sin{\theta}}{\zeta}\pd_r}\Psi^{(-1)}(r,\theta).
\end{align}
Indeed, inserting Eq.~\eqref{eq:FImap} into Eq.~\eqref{eq:StataxiFIE} gives
\begin{align}
    \label{eq:FIETMEIdentity}
    \frac{\mc{F}^{\rm FI}{\Psi^{\rm FI}(r,\theta)}}{\zeta}=\frac{1}{\sin{\theta}}\pd_\theta\br{\sin{\theta}\pd_r\pa{\frac{\mc{T}^{(-1)}\Psi^{(-1)}(r,\theta)}{\zeta}}}.
\end{align}
We thus see that if $\Psi^{(-1)}$ solves the vacuum $s=-1$ Teukolsky equation \eqref{eq:StataxiTME}---that is, if $\mc{T}^{(-1)}\Psi^{(-1)}=0$---then $\Psi^{\rm FI}$ solves the vacuum Fackerell--Ipser equation, $\mc{F}^{\rm FI}\Psi^{\rm FI}=0$.
If instead $\Psi^{(-1)}$ is a non-vacuum solution sourced by $T^{(-1)}$ as in Eq.~\eqref{eq:StataxiTME}, then $\Psi^{\rm FI}$ solves the inhomogeneous Fackerell--Ipser equation \eqref{eq:StataxiFIE} with source
\begin{align}
    \label{eq:SourceMap}
    T^{\rm FI}=\frac{\zeta}{\Sigma}\frac{1}{\sin{\theta}}\pd_\theta\br{\sin{\theta}\pd_r\pa{\frac{\Sigma T^{(-1)}}{\zeta}}}.
\end{align}
It is therefore natural to ask whether we can choose $T^{(-1)}$ so that Eq.~\eqref{eq:SourceMap} gives the point source
\begin{align}
    \label{eq:PointSourceFI}
    T^{\rm FI}=\frac{\delta(r-r')\delta(\cos{\theta}-\cos{\theta'})}{4\pi\Sigma}.
\end{align}
If such a source existed, we could obtain the Fackerell--Ipser Green's function simply by solving the Teukolsky equation with this source $T^{(-1)}$ and applying Eq.~\eqref{eq:FImap}.
However, we can easily show that such a source $T^{(-1)}$ does not exist.
Note that the angular integral of $\Sigma T^{\rm FI}/\zeta$ given by Eq.~\eqref{eq:SourceMap} vanishes identically:
\begin{align}
    \int_0^\pi\ed\theta\sin{\theta}\,\frac{\Sigma T^{\rm FI}}{\zeta}=0.
\end{align}
On the other hand, the angular integral of the point source \eqref{eq:PointSourceFI} is
\begin{align}
    \int_0^\pi\ed\theta\sin{\theta}\,\frac{\delta(r-r')\delta(\cos{\theta}-\cos{\theta'})}{4\pi\zeta}=\frac{\delta(r-r')}{4\pi\zeta'}\neq0.
\end{align}
This is, essentially, another manifestation of the monopole obstruction we encountered in Sec.~\ref{subsec:ObstructionsMonopoleMode}: regular solutions of the $s=\pm1$ Teukolsky equation have no $\ell=0$ mode.
It follows that no choice of the source $T^{(-1)}$ can yield the Green's function of the Fackerell--Ipser equation \eqref{eq:StataxiFIE} via Eq.~\eqref{eq:FImap} alone.
To supply the missing monopole contribution, we supplement Eq.~\eqref{eq:FImap} with a term analogous to the Coulomb mode \eqref{eq:CoulombMode} and adopt the ansatz
\begin{align}
    \label{eq:GreenAnsatz}
    G^{\rm FI}(r,\theta,r',\theta')=\frac{q(r,r',\theta')}{\zeta}+\br{\pa{\pd_r-\frac{1}{\zeta}}(\pd_\theta+\cot{\theta})-\frac{ia\sin{\theta}}{\zeta}\pd_r}\Psi^{(-1)}(r,\theta;r',\theta'),
\end{align}
where $q(r,r',\theta')$ does not depend on $\theta$.
Inserting this ansatz into Eq.~\eqref{eq:FIEPointSource} and integrating over $\theta\in[0,\pi]$ yields
\begin{align}
    \int_{0}^\pi\ed\theta\sin{\theta}\,\frac{1}{\zeta}\mc{F}^{\rm FI}\pa{\frac{q(r)}{\zeta}}=-\pd_r\br{\frac{2\Delta(r)\pd_rq(r)}{r^2+a^2}}
    =\frac{\delta(r-r')}{r'-ia\cos{\theta'}}.
\end{align}
Solving this equation for $q(r,r',\theta')$ regular at $r=r_+$ yields
\begin{align}
    \label{eq:MonopoleGreen}
    q(r,r',\theta')=-\frac{(r_*-r_*')\Theta(r-r')}{2\zeta'}+q_0(r',\theta'),
\end{align}
where $q_0(r',\theta')$ is an integration constant.
Setting $q_0(r',\theta')=0$ recovers the first term in Eq.~\eqref{eq:StataxiFIEGreen}.
It remains to find the $s=-1$ field $\Psi^{(-1)}$, whose source $T^{(-1)}$ we must first determine.
Substituting Eqs.~\eqref{eq:GreenAnsatz} and \eqref{eq:MonopoleGreen} into the Green's function equation \eqref{eq:FIEPointSource} and using Eqs.~\eqref{eq:FIETMEIdentity} and \eqref{eq:StataxiTME}, we obtain
\begin{align}
    \label{eq:EqforTFI}
    \frac{1}{\sin{\theta}}\pd_\theta\br{\sin{\theta}\pd_r\pa{\frac{\Sigma T^{(-1)}}{\zeta}}}=\pd_r\bigg\{\frac{\Theta(r-r')}{4\pi\zeta'}\br{\delta(\cos{\theta}-\cos{\theta'})-\frac{r^2+a^2}{2\zeta^2}}\bigg\}.
\end{align}
Integrating over both $r$ and $\theta$ yields
\begin{align}
    \label{eq:TeukolskySourceforFIGreen}
    T^{(-1)}(r,\theta,r',\theta')=\frac{\Theta(r-r')}{8\pi\Sigma(r,\theta)\zeta'}
    \begin{cases}
        -(r+ia)\tan{\!(\theta/2)},\quad 0\leq\theta<\theta',\\
        +(r-ia)\cot{\!(\theta/2)},\quad\theta'<\theta\leq\pi.
    \end{cases}
\end{align}
This solution is regular at the axis $\theta=0,\pi$ for all $0<\theta'<\pi$.
The discontinuity at $\theta=\theta'$ produces the Dirac delta in Eq.~\eqref{eq:EqforTFI}.
Finally, we solve the $s=-1$ Teukolsky equation with source \eqref{eq:TeukolskySourceforFIGreen} using the Green's function \eqref{eq:StataxiTMEGreen}.
This gives the field $\Psi^{(-1)}$ quoted above in Eq.~\eqref{eq:TeukolskyFieldforFIGreen} and completes the derivation of Eq.~\eqref{eq:StataxiFIEGreen}.

\bibliographystyle{utphys}
\begingroup
\let\originalthebibliography\thebibliography
\renewcommand{\thebibliography}[1]{\originalthebibliography{MRI}}
\let\originalbibitem\bibitem
\renewcommand{\bibitem}[1]{
    \ifstrequal{#1}{Berens2024}
        {\originalbibitem[MRI]{#1}}
        {\originalbibitem{#1}}
}
\bibliography{BLL1}
\endgroup

\end{document}